\documentclass[11pt,a4paper,reqno]{amsart}

\usepackage[T1]{fontenc}
\usepackage{lmodern}
\usepackage{amsmath,amssymb,amsthm,mathrsfs,mathtools}
\usepackage{array,booktabs,tabularx,enumitem}
\usepackage[
  margin=27mm,includeheadfoot,headheight=14pt,headsep=13pt
]{geometry}
\usepackage{microtype}
\usepackage{xcolor}
\usepackage{tikz}
\usetikzlibrary{arrows.meta,calc,positioning,decorations.pathreplacing}
\definecolor{figprimary}{RGB}{40,78,53}
\definecolor{figaccent}{RGB}{154,83,31}
\definecolor{figgray}{RGB}{97,94,86}
\definecolor{figink}{RGB}{48,46,42}
\tikzset{>={Latex}}
\usepackage[nospace,nocompress,noadjust]{cite}

\usepackage{needspace}
\usepackage[hidelinks,bookmarksnumbered]{hyperref}
\usepackage{bookmark}
\hypersetup{
  pdftitle={Counting BKL bounces in vacuum Gowdy spacetimes},
  pdfauthor={DALIANG ZHAO},
  pdfkeywords={BKL bounces, Gowdy spacetimes, Kasner asymptotics, Bianchi II, Bianchi VII0},
  pdflang={en}
}
\numberwithin{equation}{section}
\theoremstyle{plain}
\newtheorem{theorem}{Theorem}[section]
\newtheorem{lemma}[theorem]{Lemma}
\newtheorem{proposition}[theorem]{Proposition}
\newtheorem{corollary}[theorem]{Corollary}

\newtheorem{mainresult}{Theorem}

\theoremstyle{definition}
\newtheorem{definition}[theorem]{Definition}
\theoremstyle{remark}
\newtheorem{remark}[theorem]{Remark}

\newcommand{\R}{\mathbb{R}}
\newcommand{\T}{\mathbb{T}}

\newcommand{\bibdoi}[1]{\textsc{doi}: \href{https://doi.org/#1}{\nolinkurl{#1}}}
\newcommand{\bibarxiv}[1]{arXiv: \href{https://arxiv.org/abs/#1}{\nolinkurl{#1}}}
\allowdisplaybreaks[1]

\newcommand{\CF}{\mathrm{CF}}
\newcommand{\orb}{\mathrm{orb}}
\title[Counting BKL bounces in Gowdy spacetimes]{Counting BKL bounces in vacuum Gowdy spacetimes}
\author{DALIANG ZHAO}
\date{}
\begin{document}
\begin{abstract}
Given a positive integer $N$ and a regular areal slice, we construct
a relatively open set of constrained vacuum Gowdy data on the three-torus
for which every normal on a common connected arc encounters exactly
$N$ BKL bounces after that slice. The arc can have length arbitrarily
close to $2\pi$. We count disjoint tubes by comparing their geometry
with a vacuum Bianchi~II solution. Iterated Gowdy--Ernst transforms of
a Taub solution produce the transitions. The two principal expansion rates in
the orbit plane exclude centers in the gaps. A disjoint family can
use each curvature peak at most once.

Circular-loop data give at least $N$ bounces on every normal of the
circle, with a common finite upper bound. Both counts fix the first
Killing direction at the center of each tube. If we allow one free
rotation of the orbit axes per tube, a further construction gives
exactly $N$ bounces on the whole circle for every sufficiently late
prescribed counting slice. In each case the selected normals approach
a nonflat Kasner singularity.
\end{abstract}
\maketitle
\markboth{DALIANG ZHAO}{\MakeUppercase{Counting BKL bounces in Gowdy spacetimes}}

\section{Introduction}\label{s:intro}
How many times can spatial curvature change the Kasner regime along
one observer's worldline? In a vacuum Gowdy spacetime on the three-torus,
the orbits of two commuting Killing fields are spacelike two-tori
\cite{gowdy1974}. We use their area, normalized to $e^{-\tau}$, as a
clock. Each integral curve of the unit normal to the areal slices has a
fixed transverse coordinate $\theta\in\T^1=\R/(2\pi\mathbb Z)$. We
follow these normals towards the singularity as $\tau$ increases.

Between transitions, the local model is a Kasner spacetime
\cite{kasner1921},
\begin{equation}\label{e:kasner}
  g_{\mathrm K}=-du^2+\sum_{i=1}^{3}u^{2p_i}(dx^i)^2,\qquad
  \sum_{i=1}^{3}p_i=1,\qquad \sum_{i=1}^{3}p_i^2=1,
\end{equation}
where $u$ is the remaining proper time. In the picture proposed by
Belinski, Khalatnikov and Lifshitz \cite{bkl1970}, spatial curvature
drives a transition between two sets of Kasner exponents. Taub's
vacuum Bianchi~II solution \cite{taub1951} models one such BKL bounce.
Its spatial scalar curvature is strictly negative at the center of the
transition and tends to zero in Hubble units at both Kasner ends.

Li asked whether open sets of Gowdy data can exhibit any prescribed
finite number of bounces \cite[Conjecture~1.3]{li2024}. We fix a slice
from which to count and ask how many normals in the same spacetime
can share the prescribed count. The answer on the whole circle depends
on how we identify the two orbit directions in the comparison with Taub's
solution.

\subsection{What is counted}\label{s:overvw}
A rotating frame can change the components of the second fundamental
form even in an exact Kasner spacetime. The spatial slices remain flat.
To distinguish a curvature bounce from a change of frame, we compare
the Hubble-normalized geometry with that of a Taub solution on a tube
around the normal. At equal central Hubble time the comparison covers
the transition and a Kasner interval of length $L$ on either side.
We fix the derivative order $q$, transverse radius $\rho$, tail length
$L$ and tolerance $\varepsilon$. Each tube has its own reference
parameter $W$ and core half-width $S$ (Definition~\ref{t:bounce}).

Initialize orthonormal frames on a marking slice $\tau_{\rm mark}$
and transport them along the normals by Fermi--Walker transport. In
the \emph{center-fixed} (CF) comparison we align the normalized first
Killing generators at the two centers. In the
\emph{orbit-plane-unmarked} comparison we may choose any rotation of
the orbit plane there. In either case the identification fixes the
transverse direction and stays constant in the transported frames
throughout the tube. Write
\[
 B_\CF(b;D,\theta),\qquad B_\orb(b;D,\theta)
\]
for the two counts in the development of the datum $D$. Each is the
supremum of the numbers of tubes whose closed time intervals on the
normal at $\theta$ are pairwise disjoint and lie in $\{\tau>b\}$.
Varying the counting slice $b$ leaves the marking slice fixed. Since
every CF comparison is allowed in the unmarked test,
$B_\CF\le B_\orb$. We use the CF convention unless otherwise stated.

\subsection{One normal and a common arc}
Fix $N$ and a time $T_0$. We first construct a single normal on which
$N$ disjoint curvature transitions occur after $T_0$, followed by a
nonflat Kasner end.
\Needspace{6\baselineskip}
\begin{mainresult}[Finite bounce sequences on one normal]\label{t:main}
\bookmark[level=3,dest=mainresult.1]{Theorem A. Finite bounce sequences on one normal}
For
\begin{equation}\label{e:mainpar}
 N,q\in\mathbb N,\qquad N\ge1,\quad q\ge4,\quad
 \rho,L>0,\quad T_0\in\mathbb R,\quad 0<\varepsilon<1,
\end{equation}
there are smooth toroidal vacuum Gowdy data $D_N$ and a normal worldline
$\gamma_N$ in their maximal globally hyperbolic development with the
following properties.
\begin{enumerate}[label=\textup{(\roman*)}]
\item Along $\gamma_N$ there are $N$ tubes in $\{\tau>T_0\}$ satisfying
Definition~\ref{t:bounce} with parameters $W_j\ne0$ and $S_j>0$.
\item Their closed Hubble-time intervals $[a_j,b_j]$ on $\gamma_N$
satisfy $b_j<a_{j+1}$ for $1\le j<N$. In each tube the eigenvalue
triples of the normalized second fundamental form, arranged in
increasing order, stay a positive distance apart on opposite Kasner tails.
\item As $\tau\to\infty$, the solution along $\gamma_N$ approaches a
nonflat Kasner singularity with $R_{abcd}R^{abcd}\to+\infty$.
The remaining proper time from the first selected center is finite.
\end{enumerate}
\end{mainresult}

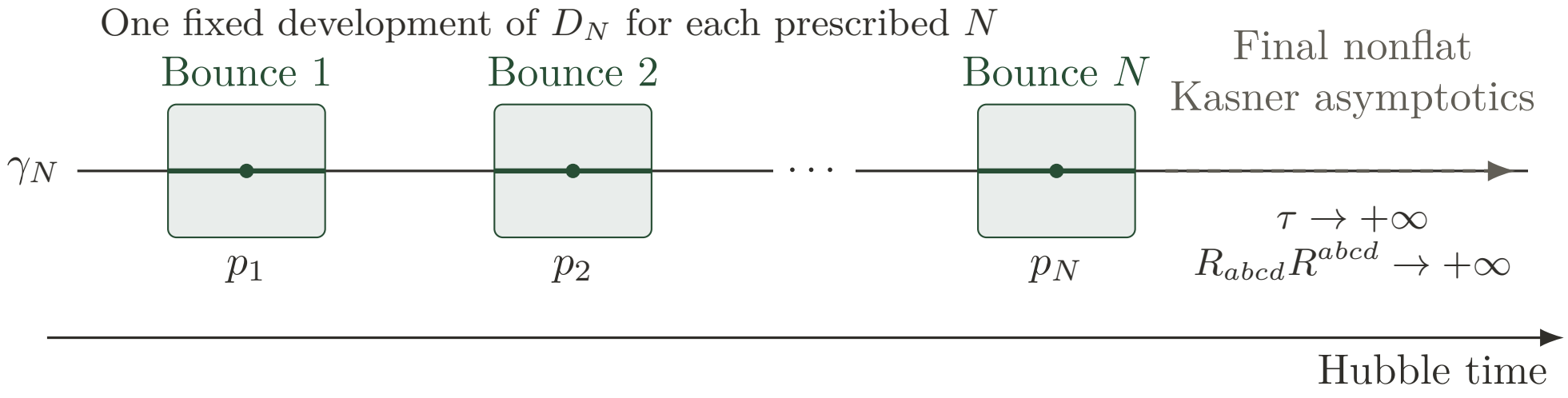
\begin{figure}[htbp]
\centering
\begin{tikzpicture}[color=figink,x=1cm,y=1cm,font=\small,>=Latex]
  \draw[->,semithick] (-.25,-.38)--(12.3,-.38) node[below left]{Hubble time};
  \draw[semithick,figink] (0,1.0)--(12.0,1.0);
  \node[anchor=east,text=figink] at (0,1.0) {$\gamma_N$};
  \foreach \x/\j in {1.4/1,4.1/2,8.1/N}{
    \filldraw[fill=figprimary!10,draw=figprimary,rounded corners=2pt]
      (\x-.65,.45) rectangle (\x+.65,1.55);
    \draw[figprimary,very thick] (\x-.65,1)--(\x+.65,1);
    \fill[figprimary] (\x,1) circle (1.7pt);
    \node[above,text=figprimary] at (\x,1.57) {Bounce $\j$};
    \node[below] at (\x,.43) {$p_{\j}$};
  }
  \node[fill=white,inner sep=3pt] at (6.1,1) {$\cdots$};
  \draw[->,densely dashed,figgray,thick] (9.0,1)--(11.9,1);
  \node[align=center,text=figgray] at (10.55,1.8) {Final nonflat\\Kasner asymptotics};
  \node[align=center,anchor=north,font=\footnotesize] at (10.55,.85)
      {$\tau\to+\infty$\\$R_{abcd}R^{abcd}\to+\infty$};
  \node[anchor=west,align=left,font=\footnotesize] at (.05,2.2)
      {One fixed development of $D_N$ for each prescribed $N$};
\end{tikzpicture}
\caption{The $N$ selected tubes along $\gamma_N$ in Theorem~\ref{t:main}
for $N\ge3$. Each interval includes both Kasner tails.}\label{fig:main-schematic}
\end{figure}

We next vary the initial data and the normal simultaneously. On the
slice $\tau=\tau_0$, write $P_D,Q_D$ for the Gowdy potentials and
$V_P,V_Q$ for their $\tau$-derivatives. For an integer $m\ge1$ set
\begin{equation*}
 \begin{aligned}
 \mathcal X^m&=(H^{m+1}(\mathbb T^1))^2\times(H^m(\mathbb T^1))^2,\\
 \mathcal X^m_{\rm vac}&=\left\{D=(P_D,Q_D,V_P,V_Q)\in\mathcal X^m:
 \int_{\mathbb T^1}(V_PP_{D,\theta}+e^{2P_D}V_Q Q_{D,\theta})\,d\theta=0\right\}.
 \end{aligned}
\end{equation*}
The integral condition makes the metric coefficient $\lambda$ periodic
and leaves its additive constant free. We use the Sobolev norm topology
on $\mathcal X^m$ and the induced topology on $\mathcal X^m_{\rm vac}$.

The strict inequalities in the tube comparison allow us to keep the same
reference solutions as both the initial data and $\theta$ vary. We
choose a common marking slice for the family. On the selected windows
we also track Li's two signed variables along causal curves.
\Needspace{6\baselineskip}
\begin{mainresult}[Stability on a common arc]\label{t:stable}
\bookmark[level=3,dest=mainresult.2]{Theorem B. Stability on a common arc}
Fix \(\tau_0\in\mathbb R\), the comparison parameters
\((q,\rho,L,\varepsilon,T_0)\) of Theorem~\ref{t:main}, an integer
\(N\ge1\), an integer \(m\ge q+2\), and a tolerance \(\epsilon_{\rm L}>0\).
There exist smooth constrained
seed data \(D_N\) on \(\tau=\tau_0\), a nonempty open neighborhood
\(\mathcal U_N\subset\mathcal X^m\) of \(D_N\), and a nonempty open arc
\(I_N\subset\mathbb T^1\) with the following properties.
\begin{enumerate}[label=\textup{(\roman*)}]
\item For every $D\in\mathcal U_N\cap\mathcal X^m_{\rm vac}$, the periodic
vacuum development satisfies Theorem~\ref{t:main}(i)--(iii) along every
normal with $\theta\in I_N$. The selected bounces lie entirely after
$\max\{\tau_0,T_0\}$. Their reference parameters, core widths and
central areal times are common to all these data and normals.
The signed velocity $P_\tau$ converges strongly to $v_\infty$ in
$H^m(I_N)$. The map $D\mapsto v_\infty$ is locally Lipschitz into
$H^m(I_N)$, and the convergence in $H^{m-1}(I_N)$ is uniformly exponential.
\item For every $D\in\mathcal U_N$, the reduced solution satisfies (i)
with the vacuum metric reconstructed on the lift of the transverse circle.
\item There is a finite constant $C$ such that
\[
 N\le B_\CF(\max\{\tau_0,T_0\};D,\theta)\le C
 \qquad ((D,\theta)\in\mathcal U_N\times I_N).
\]
\item Let $\tau_j$ be the selected center times. There is an $A>0$,
common to all data and curves, for which the windows
$[\tau_j-A,\tau_j+A]$ are disjoint and the following estimates hold
for Li's bounce equations \cite[Theorem~2.2]{li2024}.
Let $\gamma(\tau)=(\tau,\theta(\tau))$ be the projection of a future
causal curve defined on $[\tau_0,\infty)$ with terminal transverse
coordinate in $I_N$. Set
  \(\mathscr P_\gamma=P_\tau\circ\gamma\),
  \(\mathscr Q_\gamma=(e^{P-\tau}Q_\theta)\circ\gamma\). For
  \(\sigma=\tau-\tau_j\) in the \(j\)th window,
  \begin{align*}
   &|\mathscr P_\gamma-(1-W_j\tanh(W_j\sigma))|
    +|\mathscr Q_\gamma-W_j\operatorname{sech}(W_j\sigma)|
    <\epsilon_{\rm L},\\
   &\left|\frac{d\mathscr P_\gamma}{d\tau}+\mathscr Q_\gamma^2\right|
    +\left|\frac{d\mathscr Q_\gamma}{d\tau}
             -(\mathscr P_\gamma-1)\mathscr Q_\gamma\right|
    <\epsilon_{\rm L}.
  \end{align*}
  The derivative inequalities hold almost everywhere for absolutely
  continuous causal curves. At the two ends of each window,
  \begin{equation*}
   |\mathscr P_\gamma(\tau_j\pm A)-(1\mp|W_j|)|
   +|\mathscr Q_\gamma(\tau_j\pm A)|<\epsilon_{\rm L}.
  \end{equation*}
\end{enumerate}
For fixed comparison parameters, regularity and initial slice, the
finite counts on $\bigcup_{N\ge1}\mathcal U_N$ are unbounded with
one common marking slice. The same holds on the relatively open
intersection with $\mathcal X^m_{\rm vac}$.
\end{mainresult}

\begin{figure}[htbp]
\centering
\resizebox{.96\textwidth}{!}{%
\begin{tikzpicture}[color=figink,font=\small,>=Latex,every node/.style={text=figink}]

\begin{scope}[x=1cm,y=1cm]
  \node[font=\small\bfseries] at (3,4.02) {Initial-data space $\mathcal X^m$ (schematic)};
  \draw[figprimary!60,rounded corners] (0,-.2) rectangle (6,3.55);
  \foreach \x/\y/\r/\n in {1.25/1.8/.72/1,3.6/2.15/.54/2,4.83/.95/.43/3,2.35/.65/.28/{100}}{
    \filldraw[draw=figprimary,fill=figprimary!9] (\x,\y) circle (\r);
    \fill[figprimary] (\x,\y) circle (1.5pt);
    \ifnum\n=100\relax
      \node[right,font=\footnotesize] at (\x+\r,\y) {$D_{\n}$};
    \else
      \node[above,font=\footnotesize] at (\x,\y) {$D_{\n}$};
    \fi
    \node[below,font=\footnotesize] at (\x,\y-\r) {$\mathcal U_{\n}$};
  }
  \node[font=\footnotesize] at (3,3.23) {$\mathcal U=\bigcup_{N\ge1}\mathcal U_N$};
\end{scope}
\begin{scope}[xshift=7.0cm,x=1cm,y=1cm]
  \tikzset{stage/.style={draw=figprimary!70,fill=figprimary!5,rounded corners=2pt,text width=5.25cm,align=center,inner sep=3pt,font=\footnotesize}}
  \node[stage] (a) at (2.8,3.50) {Explicit finite chain: $\mathcal G_{f_j}$};
  \node[stage] (b) at (2.8,2.40) {Strict tube margins\\Finite-slab dependence};
  \node[stage] (c) at (2.8,1.25) {Late-time stability\\$0<v_\infty<1$};
  \node[stage] (d) at (2.8,.10) {Open data classes\\Unbounded finite counts};
  \foreach \i/\j in {a/b,b/c,c/d}{\draw[->,figprimary] (\i.south)--(\j.north);}
\end{scope}
\end{tikzpicture}}
\caption{Each seed $D_N$ lies in an open neighborhood $\mathcal U_N$
in the reduced data space. Intersecting with the constraint gives the
relatively open class of vacuum data in Theorem~\ref{t:stable}.}\label{f:opens}
\end{figure}
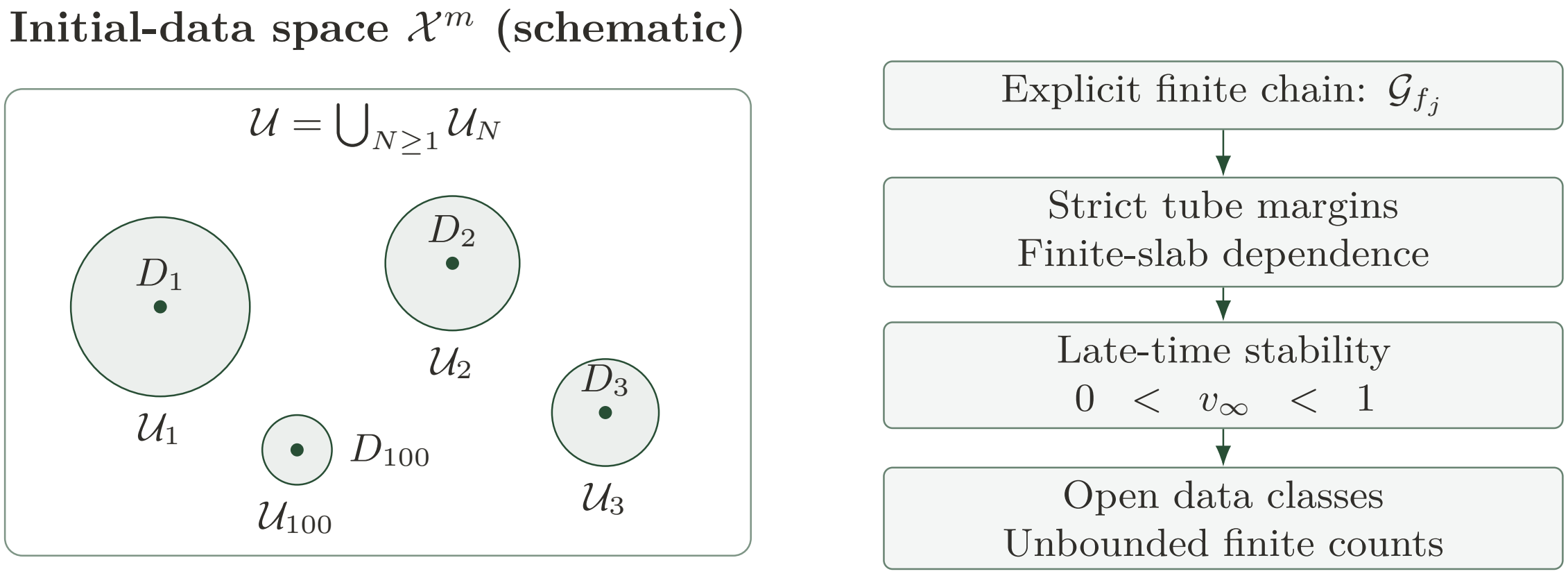

\subsection{A connected arc of almost full length}
How long can the common arc be? We extend the data to the circle
on a late slice, when the characteristic speed is small. This leaves
room for a connected arc of length arbitrarily close to $2\pi$ in
the angular coordinate $\theta$.
\Needspace{6\baselineskip}
\begin{mainresult}[Stable bounces on a large connected arc]\label{t:cover}
\bookmark[level=3,dest=mainresult.3]{Theorem C. Stable bounces on a large connected arc}
Fix $\tau_0$, the parameters $(q,\rho,L,\varepsilon,T_0)$ of
Theorem~\ref{t:main}, $m\ge q+2$, $N\ge1$ and $0<\delta<1$.
There exist a smooth constrained datum on $\tau=\tau_0$, a nonempty
open neighborhood $\mathcal U\subset\mathcal X^m$ of this datum,
and {a connected open arc $G\subset\mathbb T^1$} with
\[
                    |G|>2\pi(1-\delta),
\]
such that every $D\in\mathcal U\cap\mathcal X^m_{\rm vac}$ has the
following properties.
\begin{enumerate}[label=\textup{(\roman*)}]
\item Every normal with transverse coordinate in $G$ undergoes at least
$N$ ordered, disjoint geometric BKL bounces entirely after
$\max\{\tau_0,T_0\}$. The center times, core widths and reference
parameters are common to all data and normals in the arc. The spectra
on opposite Kasner tails are separated as in Theorem~\ref{t:main}(ii).
\item On the entire transverse circle the final state has low terminal
velocity $0<v_\infty<1$ uniformly separated from both endpoints.
The conclusions of Theorem~\ref{t:stable} concerning strong $H^m$
velocity convergence, its Lipschitz dependence, the uniform lower-order
exponential rate, and the nonflat Kasner geometry hold on the whole circle.
\item The maximum number of disjoint geometric bounce tubes entirely
after $\max\{\tau_0,T_0\}$ is bounded uniformly for all data in the
neighborhood and all normals on the circle.
\end{enumerate}
The same statements hold for $D\in\mathcal U$ with the metric
reconstructed locally on the lift when the constraint is not satisfied.
\end{mainresult}

For an exact count we must also exclude extra tubes, whatever their
reference parameter. We choose the extension slice in an incoming
Kasner interval. After the counting slice $b$, each admissible center
then lies near one of $N$ curvature peaks. Two disjoint tubes cannot
use the same peak.
\Needspace{6\baselineskip}
\begin{mainresult}[Exact counts after a prescribed slice]\label{t:fixedct}
\bookmark[level=3,dest=mainresult.4]{Theorem D. Exact counts after a prescribed slice}
Fix the initial slice $\tau_0$, the comparison parameters
$(q,\rho,L,\varepsilon,T_0)$ of Theorem~\ref{t:main}, $m\ge q+2$,
and a prescribed counting time $b\ge\max\{\tau_0,T_0\}$. For every
$N\ge1$ and $0<\delta<1$ there are smooth constrained data on
$\tau_0$, an open neighborhood $\mathcal V\subset\mathcal X^m$ of
these data, and {a connected open transverse arc $G$} with
$|G|>2\pi(1-\delta)$ such that the following hold for every
$D\in\mathcal V\cap\mathcal X^m_{\rm vac}$.
\begin{enumerate}[label=\textup{(\roman*)}]
\item With $\tau_{\rm mark}=\tau_0$,
\[
 B_\CF(b;D,\theta)=N\qquad(\theta\in G).
\]
The $N$ selected tubes have common center times, core widths and
reference parameters. Their Kasner tails have the spectral separation
of Theorem~\ref{t:main}(ii).
\item All these normals approach a nonflat low-velocity Kasner end,
with the velocity convergence and its dependence on the data as in
Theorem~\ref{t:stable}(i). The lower-order bounds and convergence are
uniform up to the endpoints of $G$.
\end{enumerate}
For all $D\in\mathcal V$ the same conclusions hold with the metric
reconstructed locally on the lift.
\end{mainresult}

The incoming Kasner interval can contain a whole prescribed range of
starting slices.
\begin{corollary}[A common count for an interval of starting slices]\label{t:latecnt}
{Given any finite interval $[b_-,b_+]$ with
$b_-\ge\max\{\tau_0,T_0\}$, the same data neighborhood and connected
arc in Theorem~\ref{t:fixedct} can be chosen for every
$b\in[b_-,b_+]$ simultaneously.}
\end{corollary}

\subsection{Counts on the entire circle}
The extension in Theorem~\ref{t:fixedct} joins the two ends of the local
solution across a short arc. Normals there need not follow the selected
chain. To control every normal we start with a periodic circular loop.
Its two curvature terms alternate, and their principal directions turn
with $\theta$. For the lower bound we construct $2N$ alternating
transitions. At each $\theta$ the first Killing generator detects all
$N$ transitions of at least one sign.

\Needspace{6\baselineskip}
\begin{mainresult}[A stable lower bound on the whole circle]\label{th:circle-lower}
\bookmark[level=3,dest=mainresult.5]{Theorem E. A stable lower bound on the whole circle}
Fix an integer $q\ge4$, $\rho,L>0$, $0<\varepsilon<1$, an integer
$m\ge q+2$, and an initial and marking slice $\tau_0$. For each
integer $N\ge1$ and each $b\ge\tau_0$, there is a nonempty relatively
open set of data in $\mathcal X^m_{\rm vac}$, containing a smooth seed,
and a finite constant $C_N$ such that for every datum $D$ in the set,
\[
 N\le B_\CF(b;D,\theta)\le C_N\qquad(\theta\in\T^1).
\]
The selected tubes have different unordered Kasner spectra on their
two tails. Every normal approaches a nonflat Kasner end. The conclusions
persist under general constrained Gowdy perturbations in the stated topology.
\end{mainresult}

For an exact count we start with a new chain of $N$ transitions.
At each center we align the reference axes with the active direction
and keep this choice throughout the tube.

\Needspace{6\baselineskip}
\begin{mainresult}[An exact unmarked count on the whole circle]\label{th:circle-exact}
\bookmark[level=3,dest=mainresult.6]{Theorem F. An exact unmarked count on the whole circle}
Fix $q,\rho,L,\varepsilon,m,\tau_0$ as in Theorem~\ref{th:circle-lower}
and an integer $N\ge1$. For every sufficiently large prescribed
$b\ge\tau_0$, there is a nonempty relatively open set of data in
$\mathcal X^m_{\rm vac}$, containing a smooth seed, such that
\[
 B_\orb(b;D,\theta)=N\qquad(\theta\in\T^1)
\]
for every datum $D$ in the set. Every normal approaches a nonflat
Kasner end, stable under general constrained Gowdy perturbations.
\end{mainresult}

How does the count change if we fix the first Killing direction on
these same data? The sign of the spatial Ricci curvature in that
direction singles out one of the two families near each coordinate axis.
\begin{corollary}[The count with the first Killing axis fixed]\label{th:gap}
{Fix $0<d<1/\sqrt2$ and let
$G_d=\{\theta:|\cos\theta|\ge d,\ |\sin\theta|\ge d\}$.
For each sufficiently late prescribed $b$ there is a neighborhood as
in Theorem~\ref{th:circle-exact} and there are disjoint open arcs
$J_0\ni0$ and $J_{\pi/2}\ni\pi/2$ outside $G_d$ such that every
datum in the neighborhood satisfies
\[
 B_\CF(b;D,\theta)=
 \begin{cases}
 N,&\theta\in G_d,\\
 \lceil N/2\rceil,&\theta\in J_0,\\
 \lfloor N/2\rfloor,&\theta\in J_{\pi/2}.
 \end{cases}
\]
The arcs may depend on the seed. On the whole circle one has
$\lfloor N/2\rfloor\le B_\CF\le N$. The length of $G_d$ is
$2\pi-8\arcsin d$.}
\end{corollary}

\subsection{Relation to earlier work}\label{s:prior}
The velocity-dominated description goes back to work of Eardley, Liang
and Sachs on irrotational dust \cite{eardleyliangsachs1972}.
For polarized Gowdy spacetimes Isenberg and Moncrief proved
velocity-dominated asymptotics \cite{isenbergmoncrief1990}.
Chru\'sciel, Isenberg and Moncrief used these asymptotics to prove
curvature blow-up along causal curves for an open dense set of polarized
toroidal data \cite{cim1990}. For the unpolarized equations,
Grubi\v{s}i\'c and Moncrief developed a formal expansion about geodesics
in the hyperbolic target \cite{grubisicmoncrief1993}. Low-velocity
solutions with prescribed analytic or smooth asymptotic data were
constructed by Fuchsian methods
\cite{kichenassamyrendall1998,rendall2000,beyerlefloch2010}.
Starting from a regular slice, Ringstr\"om gave sufficient conditions
for low-velocity expansions and established pointwise existence of the
asymptotic velocity \cite{ringstrom2004expansions,ringstromvelocity}.
Ringstr\"om also proved generic curvature blow-up results and strong
cosmic censorship for toroidal Gowdy spacetimes
\cite{ringstrom2005dense,ringstrom2009}.
Chae and Chru\'sciel proved velocity-dominated asymptotics near an open
dense set of spatial boundary points \cite{chaechrusciel2004}.
We use the low-velocity regime to control the part of the evolution
after the last selected transition.

Two different reflections of the signed velocity $P_\tau$ already
appear in the numerical work of Berger and Moncrief, Berger and
Garfinkle, and Garfinkle and Weaver
\cite{bergermoncrief1993,bergergarfinkle1998,garfinkleweaver2003}.
Andersson, van Elst and Uggla distinguished curvature and frame
transitions in Hubble-normalized variables \cite{andersson2004}.
Solution-generating transformations for metrics with two commuting Killing
fields go back to Geroch \cite{geroch1972}. For expanding Gowdy solutions
LeFloch and Smulevici combined the energies of a solution and its
Gowdy--Ernst transform to estimate decay \cite{leflochsmulevici2016}.
Rendall and Weaver used hyperbolic inversion and the Gowdy--Ernst map
to generate spikes from regular solutions \cite{rendallweaver2001}.
Lim obtained explicit Taub-seeded iterates and exhibited finite chains
of curvature and frame transitions \cite{lim2008}.
For instance, one of his chains starts at signed velocity $4.2$ and
passes successively through $-2.2,2.2,-0.2,0.2$. The reflections
$V\mapsto2-V$ and $V\mapsto -V$ alternate in this example.
For related work on chains and spikes in spatially homogeneous and
$G_2$ models see \cite{liebscher2011,lim2009,heinzle2012}.

The BKL map acts on unordered Kasner spectra
\cite{bkl1970,damourlecian2011}. The selected reference
parameters in our constructions avoid equality of these spectra on the
two sides of a bounce. A related curvature diagnostic is the Weyl
speciality index of Baker and Campanelli \cite{bakercampanelli2000}.
On a nonflat Kasner epoch it is $-27p_1p_2p_3/4$
\cite{cherubini2005}. Since the exponents are the roots of
$z^3-z^2-p_1p_2p_3$, this single product determines their unordered
triple.

Rendall's survey records the expectation that the bounces at a fixed
Gowdy spatial point eventually cease \cite[\S8.3]{rendall2002review}.
Li proved a bounce for perturbations of polarized vacuum Gowdy data
\cite{li2024} and a Maxwell-driven bounce in surface symmetry
\cite{li2024surface}. His two-variable description follows the signed
velocity and an active curvature variable along causal curves.
Theorem~\ref{t:stable}(iv) compares these variables with the curvature
profiles. Proposition~\ref{t:chain} follows the intervening frame
transitions as well and estimates the forcing up to the singular end.

\subsection{Outline of the proof}\label{s:outline}
Both constructions use the comparison in Sections~\ref{s:gowdy}
and~\ref{s:geom}. To prove a lower bound we compare the full tensor
fields on each tube. To prove an upper bound we use scalar inequalities
that every admissible tube must satisfy, whatever the reference solution.

For Theorems~\ref{t:main}--\ref{t:fixedct} we choose the integration
constants in successive Gowdy--Ernst transforms of a Taub solution to
separate the curvature windows on a transverse line
(Sections~\ref{s:constr} and~\ref{s:bounces}). Section~\ref{s:recover}
passes from the reduced variables to the geometry in transported frames.
We extend the data to the torus and identify the terminal Kasner state
in Sections~\ref{s:period} and~\ref{s:asympt}. The estimates in
Section~\ref{s:stabil} give stability on a common arc. In
Section~\ref{s:large-arcs} we choose the extension slice to control
the length of the arc and the number of bounces.

For Theorems~\ref{th:circle-lower} and~\ref{th:circle-exact}, the
circular-loop equation determines the times of the transitions.
Section~\ref{sec:walls} tracks their directions relative to the first
Killing generator and proves stability under Gowdy perturbations.
Section~\ref{sec:counts} uses the determinant of the orbit block of the
normalized second fundamental form and the spatial curvature to bound
the number of disjoint tubes.

\section{The Gowdy equations and geometric conventions}\label{s:gowdy}

The two potentials $P,Q$ determine the metric on each symmetry orbit.
The remaining coefficient $\lambda$ is obtained by integration. On the
torus this raises a question of periodicity, which we settle using the
energy identities along the two families of characteristics.

\subsection{Areal coordinates and the vacuum equations}\label{s:areal}
In Moncrief's global areal coordinates \cite{moncrief1981}, a toroidal
vacuum Gowdy metric \cite{gowdy1974} takes the form
\begin{equation}\label{e:metric}
 g=e^{(\lambda-3\tau)/2}\bigl(-d\tau^2+e^{2\tau}dx^2\bigr)
   +e^{-\tau}\bigl[e^P(dy+Q\,dz)^2+e^{-P}dz^2\bigr].
\end{equation}
The coefficients depend only on $(\tau,x)$. The Killing fields
$\partial_y,\partial_z$ span orbits of area density $e^{-\tau}$.
We use $x\in\mathbb R$ on the cover and $\theta=x\bmod 2\pi$ on
the quotient. Both $y$ and $z$ have period $2\pi$.
The vacuum equations reduce to
\begin{align}
 P_{\tau\tau}-e^{-2\tau}P_{xx}
    &=e^{2P}\bigl(Q_\tau^2-e^{-2\tau}Q_x^2\bigr),\label{e:peq}\\
 Q_{\tau\tau}-e^{-2\tau}Q_{xx}
    &=-2\bigl(P_\tau Q_\tau-e^{-2\tau}P_xQ_x\bigr),\label{e:qeq}
\end{align}
together with the constraints
\begin{align}
 \lambda_\tau
    &=-P_\tau^2-e^{-2\tau}P_x^2-e^{2P}\bigl(Q_\tau^2+e^{-2\tau}Q_x^2\bigr),\label{e:lamtau}\\
 \lambda_x&=-2\bigl(P_\tau P_x+e^{2P}Q_\tau Q_x\bigr).\label{e:lamx}
\end{align}
In Li's area variable $t_{\rm L}=e^{-\tau}$ these are
equations~(1.3)--(1.6) of \cite{li2024}, since
$t_{\rm L}\partial_{t_{\rm L}}=-\partial_\tau$.
Write the constraints as
$d\lambda=-\mathcal E\,d\tau-2\mathcal M\,dx$, where
\[
 \mathcal E=P_\tau^2+e^{-2\tau}P_x^2+e^{2P}(Q_\tau^2+e^{-2\tau}Q_x^2),\qquad
 \mathcal M=P_\tau P_x+e^{2P}Q_\tau Q_x.
\]
To check that this one-form is closed, put $a=e^{-\tau}$ and regard
$\Phi=(P,Q)$ as a map into the hyperbolic plane with metric
$dP^2+e^{2P}dQ^2$ \cite[\S2]{rendallweaver2001}. Denote its pullback
connection by $D$. The nonzero target
Christoffel symbols $\Gamma^P_{QQ}=-e^{2P}$ and
$\Gamma^Q_{PQ}=\Gamma^Q_{QP}=1$ give
$D_\tau\Phi_\tau=a^2D_x\Phi_x$ by \eqref{e:peq}--\eqref{e:qeq}.
For $\sigma=\pm1$, set
$V_\sigma=\Phi_\tau+\sigma a\Phi_x$ and
$B_\sigma=|V_\sigma|^2=\mathcal E+2\sigma a\mathcal M$.
Since $a'=-a$ and $D_\tau\Phi_x=D_x\Phi_\tau$, we obtain
\begin{equation}\label{e:nullbalance}
 \begin{aligned}
 (D_\tau-\sigma aD_x)V_\sigma&=-\sigma a\Phi_x
       =(V_{-\sigma}-V_\sigma)/2,\\
 (\partial_\tau-\sigma a\partial_x)B_\sigma
       &=\tfrac12(B_{-\sigma}-B_\sigma)-2a^2|\Phi_x|^2 .
 \end{aligned}
\end{equation}
The second line follows by taking the inner product of the first with
$2V_\sigma$ and using $|V_+-V_-|^2=4a^2|\Phi_x|^2$. This is
Ringstr\"om's characteristic identity with
$B_\sigma=2e^{-\tau}\mathcal A_\sigma$
\cite[\S2.2, Eqs.~(27),(30)]{ringstrom2009}.
Subtract the equation for $B_-$ from that for $B_+$. The common term
$-2a^2|\Phi_x|^2$ cancels, leaving
\[
 \partial_\tau(4a\mathcal M)-2a\partial_x\mathcal E=-4a\mathcal M,
 \qquad 2\partial_\tau\mathcal M=\partial_x\mathcal E .
\]
Thus the constraint one-form is closed, so on a simply connected
chart it determines $\lambda$ up to a constant. On the circle,
integrating the last identity in $x$ shows that the spatial period
$-2\int_{\mathbb T^1}\mathcal M\,dx$ is conserved. Hence $\lambda$
is periodic precisely when the data at $\tau=\tau_0$ satisfy
\[
 \int_{\mathbb T^1}
  \bigl(P_\theta P_\tau+e^{2P}Q_\theta Q_\tau\bigr)\,d\theta=0 .
\]
This is the constraint defining $\mathcal X^m_{\rm vac}$ for
$(P,Q)\in H^{m+1}(\mathbb T^1)^2$ and
$(P_\tau,Q_\tau)\in H^m(\mathbb T^1)^2$.
Smooth periodic data have a global areal evolution \cite{moncrief1981}.

\subsection{Reduced variables}\label{s:reduced}
We use the areal conventions of \cite{lim2008}, with the correction
in \cite[Appendix~A]{lim2009} for the explicit iterate. In the aligned
frame the solution-generating transformation acts on Lim's four
variables normalized by the orbit-area expansion rate
\cite[eqs.~(10)--(13)]{lim2008},
\begin{equation}\label{e:state}
 Z[P,Q]:=(\Sigma_-,N_\times,\Sigma_\times,N_-)=
 \frac{1}{\sqrt3}\bigl(-P_\tau,-e^{-\tau}P_x,-e^P Q_\tau,e^{P-\tau}Q_x\bigr).
\end{equation}
For energy estimates we use the same derivatives in the form
\begin{equation}\label{e:stateU}
 \begin{aligned}
 U&=(P_\tau,e^{-\tau}P_x,e^P Q_\tau,e^{P-\tau}Q_x)\\
  &=\sqrt3\,(-\Sigma_-,-N_\times,-\Sigma_\times,N_-).
 \end{aligned}
\end{equation}
Then $\lambda_\tau=-\mathcal E=-|U|^2$. To pass from the orbit-area
scale to the Hubble scale, set
\begin{equation}\label{e:chi}
 \Sigma_+=\tfrac12(1-|Z|^2),\qquad
 \chi:=1-\Sigma_+=\tfrac12(1+|Z|^2)\ge\tfrac12.
\end{equation}

\subsection{Frame and curvature conventions}\label{s:frames}
At each point the ordered Killing fields determine an orthonormal
basis of the orbit plane by Gram--Schmidt. We compute curvature in
this aligned frame. Since the aligned axes can rotate along a normal,
we compare tensors in a frame transported from a fixed marking slice.

Latin indices run from $0$ to $3$ and Greek indices from $1$ to $3$.
We sum over repeated indices and use the conventions
\begin{equation}\label{e:riemdef}
 \begin{gathered}
 R(U,V)T=\nabla_U\nabla_V T-\nabla_V\nabla_U T-\nabla_{[U,V]}T,\\
 R(e_a,e_b)e_c=R_{abc}{}^d e_d,\qquad
 \eta_{ab}=\operatorname{diag}(-1,1,1,1),\qquad \epsilon_{123}=1.
 \end{gathered}
\end{equation}
We orient time so that $\tau$ increases toward the future. With
lapse $\mathcal L=e^{(\lambda-3\tau)/4}$ the metric
\eqref{e:metric} has orthonormal coframe
\begin{equation}\label{e:coframe}
 \begin{aligned}
 \theta^0&=\mathcal L\,d\tau, & \theta^1&=\mathcal L e^\tau\,dx,\\
 \theta^2&=e^{(P-\tau)/2}(dy+Q\,dz),\qquad&
 \theta^3&=e^{-(P+\tau)/2}\,dz,
 \end{aligned}
\end{equation}
with dual frame
\begin{equation}\label{e:frame}
 \begin{aligned}
 e_0&=\mathcal L^{-1}\partial_\tau=n_\uparrow, & e_1&=\mathcal L^{-1} e^{-\tau}\partial_x,\\
 e_2&=e^{(\tau-P)/2}\partial_y,\qquad&
 e_3&=e^{(P+\tau)/2}(\partial_z-Q\partial_y).
 \end{aligned}
\end{equation}
Here $(e_2,e_3)$ is the aligned basis of the orbit plane, and
$(e_1,e_2,e_3)$ gives the spatial orientation in \eqref{e:riemdef}.

\section{A geometric definition of a BKL bounce}\label{s:geom}\label{sec:definition}

The signed velocity $P_\tau$ can change even when the spacetime
is Kasner and its principal directions are fixed. In a Bianchi~II
bounce the central areal slice has negative scalar curvature, and
the Kasner states on the two sides have different transverse
contraction rates. To detect both features we compare an entire
tube with a Bianchi~II solution, using the Hubble time of the
central normal to match slices.

\subsection{Hubble time and Fermi--Walker frames}\label{s:hubble}
The shift in \eqref{e:metric} vanishes, so $(x,y,z)$ are constant
along each normal. The lapse and future unit normal are
\begin{equation}\label{e:lapse}
 \mathcal L=e^{(\lambda-3\tau)/4},\qquad n_{\uparrow}=\mathcal L^{-1}\partial_\tau .
\end{equation}
For the induced metric $h=g+n_\uparrow^\flat\otimes n_\uparrow^\flat$
we take the second fundamental form to be
\begin{equation}\label{e:sndform}
 k_{ab}=-h_a{}^c h_b{}^d\nabla_c(n_{\uparrow})_d .
\end{equation}
The transverse length factor $\mathcal L e^\tau$ and the orbit area
density $e^{-\tau}$ give $\sqrt{\det h}=\mathcal L$. Taking the trace of
$k_{ij}=-(2\mathcal L)^{-1}\partial_\tau h_{ij}$ in spatial coordinates
and using \eqref{e:lamtau} and \eqref{e:state}, we find
\[
 \operatorname{tr}_h k
 =-\mathcal L^{-1}\partial_\tau\log\sqrt{\det h}
 =\frac{3-\lambda_\tau}{4\mathcal L}
 =\frac{3(1+|Z|^2)}{4\mathcal L}.
\]
The Hubble scalar is therefore
\begin{equation}\label{e:hubble}
 H=\frac{|\operatorname{tr}_h k|}{3}=\frac{\chi}{2\mathcal L}>0 .
\end{equation}
In terms of Lim's signed orbit-area expansion rate
$\beta=-1/(2\mathcal L)$ \cite[eq.~(9)]{lim2008}, we have $H=-\chi\beta$.
Along a normal $dt_{\rm prop}=\mathcal L\,d\tau$, so Hubble time
$ds=H\,dt_{\rm prop}$ satisfies
\begin{equation}\label{e:clock}
 \frac{ds}{d\tau}=H\mathcal L
 ={-\tfrac13\partial_\tau\log\mathcal L}
 =\frac{\chi}{2}\ge\frac14,\qquad
 \frac{d}{ds}=H^{-1}n_{\uparrow}=\frac{2}{\chi}\partial_\tau .
\end{equation}

On the marking slice $\tau=\tau_{\rm mark}$, set $E_i=e_i$ for $i=1,2,3$.
In particular, the two orbit axes are obtained from the ordered
generators $(K_2,K_3)=(\partial_y,\partial_z)$ and $E_1$ points in
the direction of increasing $x$. Transport this triad in both time
directions along each normal by the Fermi--Walker equation
\cite[eq.~(3)]{fermi1922}, \cite[\S2, eqs.~(2)--(3)]{walker1935},
\begin{equation}\label{e:fwtrans}
  \nabla_{n_{\uparrow}}E_i=g(a,E_i)n_{\uparrow},\qquad a=\nabla_{n_{\uparrow}}n_{\uparrow}.
\end{equation}
Metric compatibility gives
$\partial_\tau g(E_i,n_\uparrow)=0$ and then
$\partial_\tau g(E_i,E_j)=0$. The block form of \eqref{e:metric}
implies that $\nabla_{n_\uparrow}e_1$ has no orbit component.
Since $e_1$ is a unit vector, it satisfies \eqref{e:fwtrans} and
$E_1=e_1$. The two orbit bases therefore differ by a rotation,
\begin{equation}\label{e:fwrot}
 e_2=\cos\varphi\,E_2+\sin\varphi\,E_3,\qquad
 e_3=-\sin\varphi\,E_2+\cos\varphi\,E_3 .
\end{equation}
To compute the angle, differentiate $e_2$ along the normal and take
the inner product with $e_3$. The coordinate derivative of $e_2$ is
parallel to $e_2$, so the only contribution comes from the connection.
In zero shift this gives
\[
 \partial_\tau\varphi
 =g(\nabla_{\partial_\tau}e_2,e_3)
 =\tfrac12(\partial_\tau h_{ij})e_2^i e_3^j
 =\tfrac12 e^{\tau}\bigl(\partial_\tau h_{yz}-Q\partial_\tau h_{yy}\bigr).
\]
Substituting $h_{yz}=Qh_{yy}$ and $h_{yy}=e^{P-\tau}$ yields
\begin{equation}\label{e:phitau}
 \partial_\tau\varphi=-\tfrac{\sqrt3}{2}\Sigma_\times
 =\tfrac12 e^P Q_\tau,\qquad \varphi|_{\rm marking\ slice}=0 .
\end{equation}

\subsection{Normalized tensors and their norms}\label{s:tensors}
To compare geometry at different scales we measure lengths in units
of $H^{-1}$. Let $\Pi_{\mathbb T^2}$ denote orthogonal projection onto
the tangent plane of each symmetry orbit and set
\begin{equation}\label{e:normten}
  \mathsf K=H^{-1}k,\qquad \mathsf C=H^{-2}\operatorname{Riem}_g,\qquad
  \mathscr D=H^{-1}\nabla,\qquad \Sigma^H=\mathsf K-h.
\end{equation}
Each application of $\mathscr D$ differentiates all preceding factors,
including $H^{-1}$. The shear $\Sigma^H$ is trace-free since
$\operatorname{tr}_h\mathsf K=3$.

In vacuum the Weyl and Riemann tensors agree. The orientation in
\eqref{e:riemdef} fixes the sign of the magnetic part, and we write
\begin{equation}\label{e:weyl}
 (H^{-2}E)_{\alpha\beta}=\mathsf C_{\alpha 0\beta 0},\qquad
 (H^{-2}B)_{\alpha\beta}=\frac12\epsilon_{\alpha}{}^{\gamma\delta}
 \mathsf C_{\gamma\delta\beta 0}.
\end{equation}
For $q\ge4$ we compare the tensor arrays
\begin{equation}\label{e:jets}
 \mathfrak C_q(g)=
 \Bigl(\bigl(\mathscr D^j\mathsf K,\mathscr D^j\mathsf C,\mathscr D^j\Pi_{\mathbb{T}^2}\bigr)_{0\le j\le q};
 \Sigma^H,H^{-2}{}^{(3)}\!\operatorname{Riem},H^{-2}E,H^{-2}B\Bigr).
\end{equation}
Before differentiating a spatial covariant tensor we extend it to
spacetime by projecting each argument onto the slice. To measure
component errors we use the positive-definite metric
\begin{equation}\label{e:emetric}
g_E=g+2n_\uparrow^\flat\otimes n_\uparrow^\flat .
\end{equation}
In the orthonormal frame $(n_\uparrow,E_1,E_2,E_3)$ for $g_E$, let
$\|T\|_E$ be the Euclidean norm of all components of $T$. For a
collection set $|\mathbf T|_E=\max_\ell\|T_\ell\|_E$. Both norms
are invariant under a common orthogonal change of spatial axes.

\subsection{Reference orbits for curvature and frame transitions}\label{s:orbits}
In the variables \eqref{e:state}, Lim's Bianchi~II solution
and rotated Kasner solution trace the respective orbits
\cite[eqs.~(27) and (23)]{lim2008}
\begin{align}
 C_W(t)&=\left(\frac{W\tanh(Wt)-1}{\sqrt3},0,0,
                    \frac{W\operatorname{sech}(Wt)}{\sqrt3}\right),\label{e:corbit}\\
 F_W(t)&=\left(-\frac{W\tanh(Wt)}{\sqrt3},0,
                    \frac{W\operatorname{sech}(Wt)}{\sqrt3},0\right).\label{e:forbit}
\end{align}
Here $W\ne0$. We center the reference chart by taking
$t=\tau-\tau_c$ and $x'=e^{\tau_c}(x-X)$, so that
$e^{-\tau}\partial_x=e^{-t}\partial_{x'}$. In this chart we write
$x$ for $x'$.

To derive $C_W$, impose $P_x=Q_t=0$. Then \eqref{e:qeq} gives
$Q_{xx}=0$. For $A=1-P_t$ and $B=e^{P-t}Q_x$, equation
\eqref{e:peq} and the product rule give
\[
 A'=B^2,\qquad B'=-AB,\qquad (A^2+B^2)'=2AB^2-2AB^2=0 .
\]
Write $A^2+B^2=w^2$, $w\ge0$. If $B$ vanishes at one time, it
vanishes identically and the state is constant. Otherwise $B$ has
fixed sign and $|A|<w$. The variable $r=B/(w+A)$ linearizes the
system, since
\[
 \frac{r'}r=\frac{B'}B-\frac{A'}{w+A}
 =-A-\frac{B^2}{w+A}=-A-(w-A)=-w .
\]
Solving for $A$ and $B$ gives
\begin{equation}\label{e:halfangle}
 \frac{A}{w}=\frac{1-r^2}{1+r^2},\qquad
 \frac{B}{w}=\frac{2r}{1+r^2},\qquad r'=-wr .
\end{equation}
At the maximum of $|B|$ one has $A=0$ and $|r|=1$. Taking this
as $t=0$ gives $r=\operatorname{sgn}(B)e^{-wt}$. Thus
$A=W\tanh(Wt)$ and $B=W\operatorname{sech}(Wt)$ with
$W=\operatorname{sgn}(B)w$.

The resulting state $(A-1,0,0,B)/\sqrt3$ is $C_W$. The Gowdy--Ernst
involution in Lim's convention \cite[Eq.~(16)]{lim2008} sends it to
$(-A,0,B,0)/\sqrt3=F_W$. Hence the signed velocity $P_t$ changes
from $1+w$ to $1-w$ on $C_W$ and from $-w$ to $w$ on $F_W$.

On $C_W$ choose $Q=kx$ with $k=2Q_*W$, $Q_*>0$. Integrating
$P_t=1-A$ and the constraints gives
\[
 P=t+\log\operatorname{sech}(Wt)-\log(2Q_*),\qquad
 \lambda=-(W^2+1)t+2\log\cosh(Wt)+\lambda_* .
\]
The Kasner ends are $Z_\pm=(-v_\pm/\sqrt3,0,0,0)$ with
$v_\pm=1\mp |W|$. In the variables of \eqref{e:stateU} the
reference profile is
\[
   U_W(t)=(1-w\tanh(wt),0,0,W\operatorname{sech}(wt)).
\]

For a constant Kasner state $(-v/\sqrt3,0,0,0)$,
\eqref{e:state} and the constraints give $P=vt+P_0$, $Q=Q_0$,
$\lambda=-v^2t+\lambda_0$. Choose the representative with all
three constants zero. With $u=4e^{-(v^2+3)t/4}/(v^2+3)$ and
constant rescalings of $(x,y,z)$, \eqref{e:metric} becomes
\begin{equation}\label{e:kasnerpowers}
 g=-du^2+u^{2p_1}dx^2+u^{2p_2}dy^2+u^{2p_3}dz^2,\qquad
 (p_1,p_2,p_3)=\frac{(v^2-1,\ 2(1-v),\ 2(1+v))}{v^2+3}.
\end{equation}
Here $\sum p_i=\sum p_i^2=1$ as in the vacuum power-law metric
\cite[\S3, eq.~(9)]{kasner1921}, with the Gowdy parametrization of
\cite[eq.~(1.14)]{li2024}.

Write $p_i^\pm=p_i(v_\pm)$. The incoming negative
exponent is $p_2^-$, and $1+2p_2^-=(v_+^2+3)/(v_-^2+3)>0$.
Substituting $v_+=2-v_-$ in the Kasner exponents gives the Bianchi~II
transition law in the same ordered frame,
\begin{equation}\label{e:epochaxes}
 p_2^+=\frac{-p_2^-}{1+2p_2^-},\qquad
 p_j^+=\frac{p_j^-+2p_2^-}{1+2p_2^-}\quad(j=1,3).
\end{equation}
The negative incoming direction corresponds to the orbit one-form
$\vartheta=dy+kx\,dz$. On an areal slice,
$\vartheta\wedge d\vartheta=-k\,dx\wedge dy\wedge dz\ne0$.
Thus \eqref{e:epochaxes} realizes the BKL law \cite{bkl1970} in
Li's ordering of the Gowdy axes \cite[eq.~(1.18)]{li2024}. We write
$\mathcal B_W$ for this Bianchi~II metric.

\begin{figure}[htbp]
\centering
\begin{tikzpicture}[color=figink,font=\small,x=2.35cm,y=2.35cm,>=Latex]
  \begin{scope}
    \node[font=\small\bfseries,text=figprimary] at (0,1.57) {Curvature transition $C_W$};
    \draw[->,figgray] (-1.31,0)--(1.4,0);
    \draw[->,figgray] (0,-.12)--(0,1.3);
    \node[anchor=west,font=\footnotesize] at (.08,1.26) {$\sqrt3 N_-/W$};
    \node[below,font=\footnotesize] at (0,-.20) {$(\sqrt3\Sigma_-+1)/W$};
    \draw[figprimary,very thick,domain=180:0,samples=80] plot ({cos(\x)},{sin(\x)});
    \draw[->,figprimary,very thick] ({cos(115)},{sin(115)}) arc (115:74:1);
    \foreach \x/\lab in {-1/{-1},1/{1}} {
      \fill[figprimary] (\x,0) circle (.7pt);
      \node[below] at (\x,0) {$\lab$};}
    \fill[figprimary] (0,1) circle (.7pt);
    \node[below right,font=\footnotesize] at (0,1) {$t=0$};
    \node[anchor=east,font=\footnotesize] at (-1,.13) {$t\to-\infty$};
    \node[anchor=west,font=\footnotesize] at (1,.13) {$t\to+\infty$};
    \node[align=center,font=\footnotesize,text=figprimary] at (0,-.68)
        {Bianchi II: nonzero spatial curvature\\at the transition center};
  \end{scope}
  \begin{scope}[xshift=8.0cm]
    \node[font=\small\bfseries,text=figaccent] at (0,1.57) {Frame transition $F_W$};
    \draw[->,figgray] (-1.31,0)--(1.4,0);
    \draw[->,figgray] (0,-.12)--(0,1.3);
    \node[anchor=west,font=\footnotesize] at (.08,1.26) {$\sqrt3\Sigma_\times/W$};
    \node[below,font=\footnotesize] at (0,-.20) {$\sqrt3\Sigma_-/W$};
    \draw[figaccent,very thick,domain=0:180,samples=80] plot ({cos(\x)},{sin(\x)});
    \draw[->,figaccent,very thick] ({cos(74)},{sin(74)}) arc (74:115:1);
    \foreach \x/\lab in {-1/{-1},1/{1}} {
      \fill[figaccent] (\x,0) circle (.7pt);
      \node[below] at (\x,0) {$\lab$};}
    \fill[figaccent] (0,1) circle (.7pt);
    \node[below right,font=\footnotesize] at (0,1) {$t=0$};
    \node[anchor=east,font=\footnotesize] at (-1,.13) {$t\to+\infty$};
    \node[anchor=west,font=\footnotesize] at (1,.13) {$t\to-\infty$};
    \node[align=center,font=\footnotesize,text=figaccent] at (0,-.68)
        {Kasner: intrinsically flat slices\\throughout the transition};
  \end{scope}
\end{tikzpicture}
\caption{Exact phase portraits of \eqref{e:corbit} and \eqref{e:forbit} for $W>0$, after the
indicated shifts and rescalings. Both are semicircles by
$\tanh^2(Wt)+\operatorname{sech}^2(Wt)=1$, but only $C_W$ represents a curvature bounce.
Arrows point toward increasing logarithmic areal time $t$.}\label{fig:reference-orbits}
\end{figure}
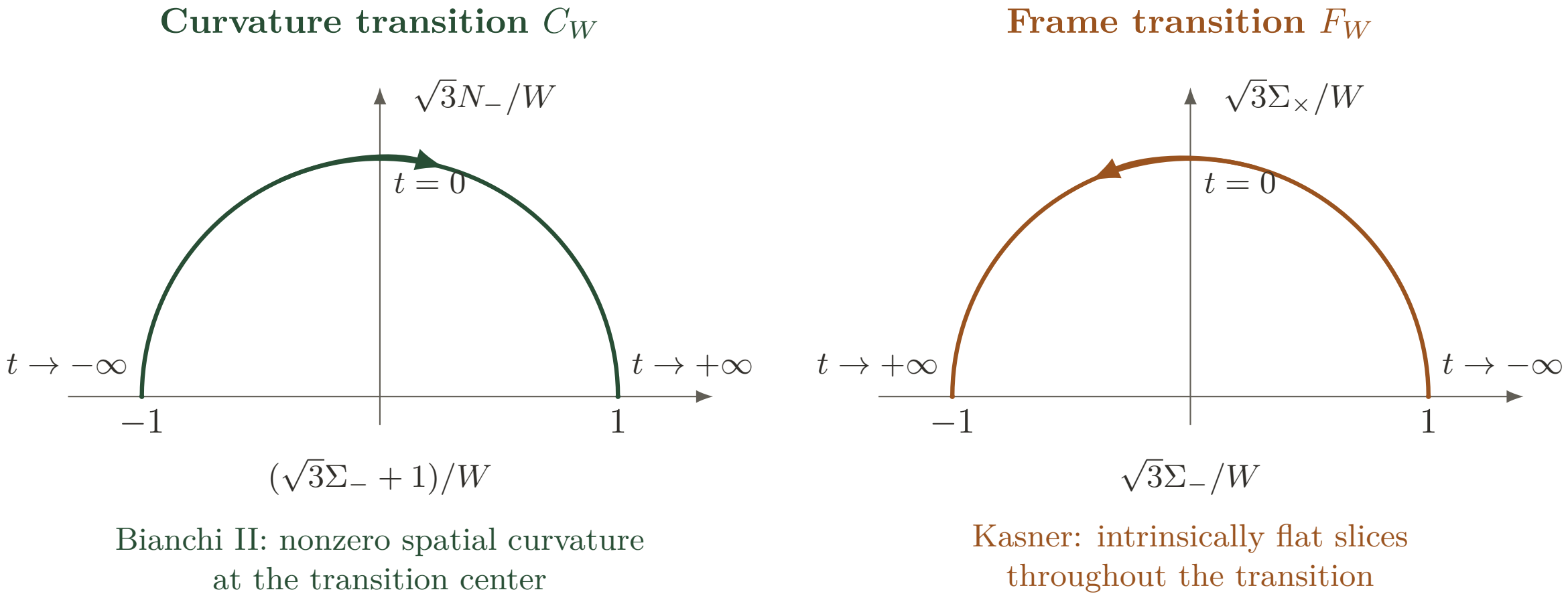

For $F_W$, choose $P(0)=Q(0)=0$. Integration gives
$P=\log\cosh(Wt)$, $Q=-\tanh(Wt)$ and $\lambda=-W^2t+\lambda_*$.
With $Y=(y-z)/\sqrt2$ and $Z'=(y+z)/\sqrt2$, the orbit metric is
\[
 g_{\rm orb}=a^2dY^2+b^2dZ'^2,\qquad
 a=e^{(W-1)t/2},\quad b=e^{-(W+1)t/2}.
\]
This is the Kasner solution of velocity $W$, with intrinsically flat
slices. Its unit principal directions $a^{-1}\partial_Y$ and
$b^{-1}\partial_{Z'}$ are parallel along the normals. Since
$\partial_y=(\partial_Y+\partial_{Z'})/\sqrt2$, the angle from the
first principal direction to $\partial_y$ has tangent $b/a=e^{-Wt}$
and derivative $-W\operatorname{sech}(Wt)/2$, as in \eqref{e:phitau}.
Figure~\ref{fig:reference-orbits} shows how the two changes in $P_t$
arise in different coordinate planes of the reduced state.

For $C_W$, the identity $\tanh^2+\operatorname{sech}^2=1$ gives
\begin{equation}\label{e:chiw}
 \chi_W(t)=\frac{W^2+4-2W\tanh(Wt)}{6}.
\end{equation}
Integrating \(ds/dt=\chi_W/2\) with \(s_W(0)=0\) gives
\begin{equation}\label{e:sw}
 s_W(t)=\frac{W^2+4}{12}t-\frac16\log\cosh(Wt),\qquad
 s'_W(t)=\frac{\chi_W(t)}{2}\ge\frac14.
\end{equation}
Since $s'_W\ge1/4$, the clock $r=s_W(t)$ ranges over $\mathbb R$.
We write $t_W=s_W^{-1}$ and evaluate $\mathfrak C_q(\mathcal B_W)(r)$
at $t=t_W(r)$. Denote the Kasner metrics at $Z_\pm$ by
$\mathcal K_W^\pm$. On $C_W$ and its two ends $\Sigma_\times=0$,
so the aligned frame marked at $r=0$ is Fermi--Walker transported by
\eqref{e:phitau}.

\subsection{Tube coordinates and frame identification}\label{s:tubes}
To match points off the central normal, first synchronize the Hubble
clocks on the two central normals. Then move transversely on the
corresponding areal slices, measuring displacement in Hubble units
at the reference center. For a candidate center $(\tau_c,X)$
and $W\ne0$ set
\begin{equation}\label{e:xcoord}
 \chi_W^0=\chi_W(0)=\frac{W^2+4}{6},\qquad
 x_{c,W}(\xi)=X+\frac{2e^{-\tau_c}}{\chi_W^0}\,\xi .
\end{equation}
On the normal $x=X$, Hubble time measures the logarithmic decrease
of the spatial volume density \cite[\S1, note~2]{uggla2003}.
Integrating \eqref{e:clock} from the center gives
\begin{equation}\label{e:sc}
 s_c(t)=-\frac13\log\frac{\mathcal L(\tau_c+t,X)}{\mathcal L(\tau_c,X)}
       =\frac12\int_0^t\chi\bigl(Z(\tau_c+v,X)\bigr)\,dv .
\end{equation}
With $t_c=s_c^{-1}$ the point corresponding to $(r,\xi)$ is
\begin{equation}\label{e:tube}
 \Psi_{\tau_c,X}^{W}(r,\xi)=\bigl(\tau_c+t_c(r),x_{c,W}(\xi)\bigr).
\end{equation}
At fixed $r$ all transverse points lie on the same areal slice.
By \eqref{e:frame}, \eqref{e:hubble} and \eqref{e:xcoord},
\begin{equation}\label{e:xderiv}
 H^{-1}e_1=\frac{2e^{-\tau}}{\chi}\partial_x
          =\frac{\chi_W^0e^{-t}}{\chi}\partial_\xi,\qquad t=\tau-\tau_c .
\end{equation}

For the center-fixed comparison let $O_{\mathrm{CF}}$ send the
aligned triad at the reference center to the aligned triad at the
candidate center. In the transported frames it fixes the transverse
axis and rotates the orbit plane by $\varphi_c-\bar\varphi_c$,
where the bar denotes the reference angle. For the unmarked
comparison we allow any oriented isometry $O$ of the orbit planes
and extend it by the identity on the transverse axis. In both
cases $\widehat O=1\oplus O$ fixes the unit normal.

On a tensor of type $(p,\ell)$ the action is
\begin{equation}\label{e:oaction}
 \mathscr T_{p,\ell}(G)=G^{\otimes p}\otimes(G^{-T})^{\otimes\ell},\qquad
 \widehat O\cdot T=\mathscr T_{p,\ell}(\widehat O)T .
\end{equation}
We use one matrix throughout the tube and apply it to each tensor,
\begin{equation}\label{e:otensor}
 (\widehat O\cdot\mathbf T)_j=\widehat O\cdot T_j .
\end{equation}
This action includes every covariant derivative index. For $q\ge4$
and $R,\rho>0$ put
\begin{equation}\label{e:distO}
 d_{O;q,R,\rho}\bigl((g,\tau_c,X),\mathcal B_W\bigr)
 =
 \sup_{\substack{|r|\le R\\|\xi|\le\rho}}
 \left|\mathfrak C_q(g)\bigl(\Psi_{\tau_c,X}^{W}(r,\xi)\bigr)
 -\widehat O\cdot\mathfrak C_q(\mathcal B_W)(r)\right|_E .
\end{equation}
The two comparison distances on the same tube are
\begin{equation}\label{e:dist}
 d^{\mathrm{CF}}_{q,R,\rho}=d_{O_{\mathrm{CF}};q,R,\rho},
 \qquad
 d^{\mathrm{orb}}_{q,R,\rho}=\min_{O\in SO(2)}d_{O;q,R,\rho}.
\end{equation}
The minimum exists since $SO(2)$ is compact and the tensor
difference is continuous in $O$ uniformly on the compact tube.
Different tubes may use different rotations.

\subsection{Kasner tails and the curvature core}\label{s:core}
The comparison must resolve the curvature at the center and the
change in transverse contraction between the ends. We first choose
how far along the reference orbit to place the two Kasner intervals.
For $S>0$ let
\begin{equation}\label{e:taildef}
 \Theta_q(W,S)=\max_{\sigma\in\{-,+\}}\ 
 \sup_{\sigma r\ge S}
 |\mathfrak C_q(\mathcal B_W)(r)-\mathfrak C_q(\mathcal K_W^\sigma)|_E .
\end{equation}
The reference state and its Kasner limits are spatially constant.
Thus the transverse derivatives in \eqref{e:jetdep} vanish, and
each aligned tensor in \eqref{e:jets} is a smooth function of the
state alone. These functions are uniformly Lipschitz on a closed
ball containing the orbit and both limits. Since the aligned frames
are Fermi--Walker transported, it suffices to bound the distance of
$C_W(t)$ to the limiting state. For $w=|W|>0$ and $\pm t\ge0$,
\eqref{e:corbit} gives
\[
 |C_W(t)-Z_\pm|^2=\frac{w^2}{3}
 \bigl[(1-\tanh(w|t|))^2+\operatorname{sech}^2(wt)\bigr]
 =\frac{4w^2}{3(1+e^{2w|t|})}.
\]
By \eqref{e:chiw}--\eqref{e:sw}, $|r|\le K_W|t|$ for
$K_W=(W^2+4+2w)/12$. Hence
\begin{equation}\label{e:taildec}
 \Theta_q(W,S)\le C_{q,W} e^{-wS/K_W}\longrightarrow0
 \qquad(S\to\infty).
\end{equation}

Two scalars will locate possible centers. We use the negative of
the normalized scalar curvature of the areal slices,
$B=-\mathcal S=-H^{-2}{}^{(3)}R$, and the transverse component
$K_\perp=\mathsf K_\perp=\mathsf K_{11}$ of the normalized second
fundamental form. The transverse scale factor $\mathcal L e^\tau$ gives
\[
 K_\perp=-\frac{\partial_\tau\log(\mathcal L e^\tau)}{H\mathcal L}
        =3-\frac2\chi .
\]
To compute $B$, use transverse proper distance $\ell$ on each
slice and write $h=d\ell^2+G_{AB}dy^A dy^B$. The flat orbit tori
have shape operator $S_{\rm orb}=\tfrac12G^{-1}\partial_\ell G$.
Its trace is $\tfrac12\partial_\ell\log\det G=0$ since $\det G=e^{-2\tau}$.
By the Gauss equation the tangential sectional curvature is
$-\det S_{\rm orb}=\tfrac12\operatorname{tr}(S_{\rm orb}^2)$.
The two mixed sectional curvatures sum to
$-\partial_\ell\operatorname{tr}S_{\rm orb}-\operatorname{tr}(S_{\rm orb}^2)
=-\operatorname{tr}(S_{\rm orb}^2)$. Doubling the sum of all three
sectional curvatures gives ${}^{(3)}R=-\operatorname{tr}(S_{\rm orb}^2)$.
In the aligned orbit frame,
\[
 S_{\rm orb}=\tfrac12
 \begin{pmatrix}
 e_1 P & e^P e_1 Q\\
 e^P e_1 Q & -e_1 P
 \end{pmatrix},
 \qquad
 B=\frac{(e_1P)^2+e^{2P}(e_1Q)^2}{2H^2}
  =\frac{2(U_2^2+U_4^2)}{\chi^2},
\]
where the last step uses \eqref{e:xderiv}. Substitution of
$\chi=(3+|U|^2)/6$ yields
\begin{equation}\label{eq:scalars}
 B=\frac{72(U_2^2+U_4^2)}{(3+|U|^2)^2},
 \qquad K_\perp=\frac{3(|U|^2-1)}{3+|U|^2}.
\end{equation}
In particular every slice has $\mathcal S\le0$. At the center of the
Bianchi~II reference, $U_W(0)=(1,0,0,W)$, so
\begin{equation}\label{e:corecur}
 H^{-2}{}^{(3)}R(0)=-\beta_W=-\frac{72W^2}{(W^2+4)^2}.
\end{equation}
At a Kasner end $K_\perp=3p_1(v_\pm)$, since $k_{11}=p_1/u$ and
$H=1/(3u)$. Let $k_W$ be the central transverse value and $D_W$ the
absolute difference of the two end values. Substituting
$6\chi_W(\pm\infty)=(1\mp w)^2+3$ in $K_\perp=3-2/\chi$ gives
\[
 k_W=\frac{3w^2}{w^2+4}=\frac{w^2+4}{24}\,\beta_W,\qquad
 D_W=\frac{48w}{((1+w)^2+3)((1-w)^2+3)} .
\]
Since $\beta_W,D_W>0$, we can choose the tolerance below to
separate the center from both tails and the two tails from each other.

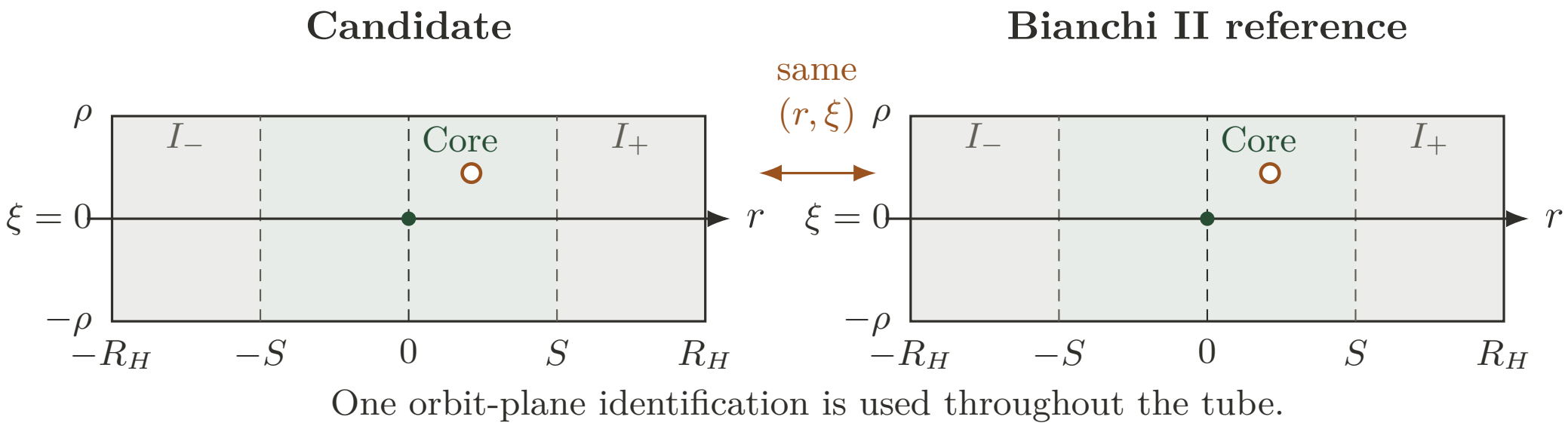
\begin{figure}[htbp]
\centering
\begin{tikzpicture}[color=figink,x=1cm,y=1cm,font=\small,>=Latex]
  \foreach \dx/\ttl in {0/{Candidate},7.0/{Bianchi II reference}}{
    \begin{scope}[xshift=\dx cm]
      \node[font=\small\bfseries] at (2.6,3.1) {\ttl};
      \fill[figgray!12] (0,.5) rectangle (1.3,2.3);
      \fill[figprimary!11] (1.3,.5) rectangle (3.9,2.3);
      \fill[figgray!12] (3.9,.5) rectangle (5.2,2.3);
      \draw[figink,semithick] (0,.5) rectangle (5.2,2.3);
      \foreach \x in {1.3,3.9} {\draw[figgray,densely dashed] (\x,.5)--(\x,2.3);}
      \draw[figink,semithick,->] (-.22,1.4)--(5.42,1.4) node[right] {$r$};
      \draw[figink,densely dashed] (2.6,.5)--(2.6,2.3);
      \foreach \x/\lab in {0/{-R_H},1.3/{-S},2.6/0,3.9/S,5.2/R_H}
        {\node[below,font=\footnotesize] at (\x,.47) {$\lab$};}
      \node[anchor=east,font=\footnotesize] at (-.04,2.3) {$\rho$};
      \node[anchor=east,font=\footnotesize] at (-.04,.5) {$-\rho$};
      \node[anchor=east,font=\footnotesize] at (-.04,1.4) {$\xi=0$};
      \node[font=\footnotesize,text=figgray] at (.65,2.1) {$I_-$};
      \node[font=\footnotesize,text=figprimary] at (3.05,2.1) {Core};
      \node[font=\footnotesize,text=figgray] at (4.55,2.1) {$I_+$};
      \fill[figprimary] (2.6,1.4) circle (1.8pt);
      \filldraw[draw=figaccent,fill=white,line width=.85pt] (3.15,1.80) circle (2.3pt);
    \end{scope}
  }
  \draw[<->,figaccent,semithick] (5.67,1.80)--(6.70,1.80);
  \node[font=\footnotesize,align=center,text=figaccent] at (6.18,2.45) {same\\$(r,\xi)$};
  \node[font=\footnotesize,align=center] at (6.1,-.24)
      {One orbit-plane identification is used throughout the tube.};
\end{tikzpicture}
\caption{The common domain $[-R_H,R_H]\times[-\rho,\rho]$, with
$R_H=S+L$. Filled dots mark the centers. Open circles indicate
the points compared at the same $(r,\xi)$, where $r$ is Hubble
time on the central normal.}\label{fig:comparison-tube}
\end{figure}

\begin{definition}[Geometric BKL bounce]\label{t:bounce}
Fix an integer $q\ge4$, positive $\rho,L$, and $0<\varepsilon<1$.
For $W\ne0$ set $a_W=\min\{\varepsilon/2,\beta_W/24,D_W/8\}$.
Choose a center $(\tau_c,X)$ and $S>0$ for which the comparison
tube $|r|\le R_H:=S+L$, $|\xi|\le\rho$ is defined
(Figure~\ref{fig:comparison-tube}). Under convention
$\bullet\in\{\mathrm{CF},\mathrm{orb}\}$ this tube describes a
geometric BKL bounce if
\begin{subequations}\label{eq:tol}
\begin{align}
 \Theta_q(W,S)&\le a_W, \label{e:tailcrt}\\
 d^\bullet_{q,R_H,\rho}\bigl((g,\tau_c,X),\mathcal B_W\bigr)
       &<a_W .\label{e:cmpcrit}
\end{align}
\end{subequations}
Its core is $|r|\le S$. Its incoming and outgoing Kasner intervals
are $I_-=[-S-L,-S]$ and $I_+=[S,S+L]$.
\end{definition}

For data $D$ let $B_\bullet(b;D,\theta)$ be the supremum of the
sizes of finite families of such tubes on the normal at $\theta$.
The tubes must lie entirely in $\{\tau>b\}$, and their closed
time intervals on this normal must be pairwise disjoint. The
count is zero when no tube qualifies and $+\infty$ if there are
arbitrarily large finite families. We keep $\tau_{\rm mark}$ fixed as $b$ varies.
Since $d^{\mathrm{orb}}\le d^{\mathrm{CF}}$, we have
$B_{\mathrm{CF}}\le B_{\mathrm{orb}}$. We use the center-fixed
convention in the local and connected-arc constructions.

\smallskip\noindent\emph{Necessary conditions at the center and on the tails.}
Evaluate the candidate tensors at $\Psi_{\tau_c,X}^W(r,\xi)$.
Both comparisons fix the transverse direction, so the tensor error
bounds the difference in $K_\perp$. To control the scalar curvature,
write $s_{ij}=A_{ijji}$ for $i<j$, where $A$ is the difference
of the two normalized spatial curvature tensors. The scalar
contraction is $2\sum_{i<j}s_{ij}$. By the curvature symmetries
each $s_{ij}$ occurs up to sign in four entries. Cauchy--Schwarz gives
\[
 \left|2\sum_{i<j}s_{ij}\right|
 \le 2\sqrt3\left(\sum_{i<j}s_{ij}^2\right)^{1/2}
 \le\sqrt3\,\|A\|_E .
\]
At $r=0$ the reference values of $(B,K_\perp)$ are
$(\beta_W,k_W)$. Thus \eqref{e:cmpcrit} gives, for every
$|\xi|\le\rho$,
\begin{equation}\label{eq:center}
 |B-\beta_W|<\sqrt3\,a_W,\qquad |K_\perp-k_W|<a_W .
\end{equation}
Using $a_W\le\beta_W/24$ and $w>0$, we obtain
\begin{equation}\label{e:coregap}
 \mathcal S_g(0,\xi)<-\tfrac78\beta_W,\qquad
 K_\perp(g)(0,\xi)>\frac{w^2+4}{24}\,\beta_W-a_W
       \ge\tfrac18\beta_W .
\end{equation}
It follows that $K_\perp\le0$ rules out a center in either comparison.
The curvature inequality excludes every frame transition in an exact
Kasner spacetime, since its areal slices are flat.

On either Kasner interval the triangle inequality, orthogonality of
$\widehat O$ and \eqref{eq:tol} bound the error relative to the
corresponding Kasner array by
$d^\bullet_{q,R_H,\rho}+\Theta_q(W,S)<2a_W\le\varepsilon$.
The limiting Kasner slices are flat, so the same contraction estimate
gives $|\mathcal S_g|<2\sqrt3\,a_W<\beta_W/4$. Also
$|K_\perp-3p_1(v_\pm)|<2a_W$. At any two points on opposite tails
the values of $K_\perp$ therefore differ by more than
$D_W-4a_W\ge D_W/2$.

\smallskip\noindent\emph{Separation of the unordered Kasner spectra.}
The transverse rates can differ even when a permutation identifies
the two Kasner triples. To find when this happens, write the two
positive exponents as $a,sa$ with $s>0$. The remaining exponent $p$
satisfies $p(1+s)a+sa^2=0$ by \eqref{e:kasner}. Together with
$p+(1+s)a=1$ this gives
\[
 p=m(s):=-\frac{s}{1+s+s^2},\qquad a=\frac{1+s}{1+s+s^2}.
\]
Since $m(s)=m(1/s)$, either ordering gives the same minimum
exponent $p$. This exponent determines the unordered triple.
Indeed, the other two exponents have sum $1-p$ and product $p(p-1)$.

At the incoming end $p_1^-/p_3^-=|W|/2$ by \eqref{e:kasnerpowers}.
Put $u=\max\{|W|/2,2/|W|\}\ge1$ and write the exponents as
$p=m(u)$, $a$ and $ua$.
By \eqref{e:epochaxes} the two outgoing nonnegative exponents are
proportional to $-p$ and $ua+2p$. Their ratio is
$(ua+2p)/(-p)=u-1$. Thus the outgoing minimum is $m(u-1)$,
including the flat end at $u=1$ by $m(0)=0$. Sorting the positive
axes when $u>1$ gives the classical epoch map
$u\mapsto\max\{u-1,(u-1)^{-1}\}$ \cite[Eq.~(1.2)]{damourlecian2011}.
Since $\mathsf K$ has eigenvalues $3p_i$ on a Kasner end, the
gap between its two limiting minimum eigenvalues is
\begin{equation}\label{e:spectralgap}
 g_W=3|m(u-1)-m(u)|
     =\frac{3|u^2-u-1|}{u^4+u^2+1}.
\end{equation}
Thus the unordered triples agree precisely when
$u=(1+\sqrt5)/2$, equivalently $|W|\in\{\sqrt5-1,\sqrt5+1\}$.
The marked transverse separation $D_W$ is positive even for these
two values of $|W|$.

\section{Constructing a chain on one normal}\label{s:constr}
To obtain many bounces on one normal, we work on the transverse
line and follow the solution at $x=X$. Rendall and Weaver iterated
hyperbolic inversion and the Gowdy--Ernst map to construct spikes of
arbitrarily large asymptotic velocity
\cite[\S6, Eqs.~(30)--(31)]{rendallweaver2001}. Lim wrote down the
first few iterates of a Taub solution, including the free constants
in the successive potentials \cite[\S5.5]{lim2008}.

We choose these constants as functions of $X$. At fixed iteration
depth $M$, the gaps between successive transitions then grow like
$\log X$ as $X\to\infty$. To compare the geometry on a tube about
the normal we need the same control off the line $x=X$. We derive
estimates on a single spatial strip containing all the tubes.

\subsection{The solution-generating transformation}\label{s:transf}
Each step takes a solution $(P,Q)$ of
\eqref{e:peq}--\eqref{e:qeq} to another solution $(P^+,Q^+)$.
The transformation determines $P^+$ and both derivatives of $Q^+$,
leaving the additive constant in $Q^+$ free. With $f=Qe^P$ it reads
\begin{align}
 P^+ &= P+\tau-\log(1+f^2),\label{e:ptrans}\\
 Q_x^+ &= (1-f^2)Q_\tau+2QP_\tau,\label{e:qxtrans}\\
 Q_\tau^+ &= e^{-2\tau}\big[(1-f^2)Q_x+2QP_x\big].\label{e:qttrans}
\end{align}

We use the hyperbolic inversion of
\cite[\S1]{kichenassamyrendall1998} in the form of
\cite[\S2, Eq.~(4)]{rendallweaver2001}, with the sign of the Ernst
potential reversed relative to Eq.~(7) of the latter paper. Lim
reverses the sign of the intermediate $Q$ and uses negative signs
in both Ernst derivatives \cite[\S3, Eqs.~(6)--(7)]{lim2008}.
The two conventions give the same composite map up to the additive
constant in $Q^+$. For its relation to the stationary axisymmetric
transformation of \cite{kramerneugebauer1968}, see the discussion
following Eq.~(7) of \cite{rendallweaver2001}.

To derive the map, identify the target with the upper half-plane
by $z=Q+i e^{-P}$. The real and imaginary parts of
$\omega=dP+i e^P dQ=i\,dz/\operatorname{Im}z$ form an orthonormal
coframe. Inversion sends $z$ to $\widetilde z=1/\bar z$, or
\[
 \widetilde P=-P+\log(1+f^2),\qquad
 \widetilde Q=Qe^{2P}/(1+f^2).
\]
Define the two coefficients
\begin{equation}\label{e:trig}
  \mathfrak c(f)=\frac{f^2-1}{1+f^2},
  \qquad
  \mathfrak s(f)=\frac{2f}{1+f^2}.
\end{equation}
Write $c=\mathfrak c(f)$ and $s=\mathfrak s(f)$. Since
$d\widetilde z=-d\bar z/\bar z^2$ and
$\operatorname{Im}\widetilde z=\operatorname{Im}z/|z|^2$,
\[
 \widetilde\omega=\frac{z}{\bar z}\,\bar\omega,\qquad
 \frac{z}{\bar z}=\frac{(f+i)^2}{1+f^2}=c+i s,\qquad
 \binom{d\widetilde P}{e^{\widetilde P}d\widetilde Q}
 =\begin{pmatrix}c&s\\s&-c\end{pmatrix}\binom{dP}{e^P dQ}.
\]
The matrix is orthogonal, so inversion preserves the target metric
and hence the wave-map equations.

For the Ernst step put $P^+=\tau-\widetilde P$, $a=e^{-\tau}$ and set
\[
 dQ^+=a^2e^{2\widetilde P}\widetilde Q_x\,d\tau
      +e^{2\widetilde P}\widetilde Q_\tau\,dx .
\]
The divergence equation for $\widetilde Q$ makes this one-form closed.
On a simply connected domain $\Omega$ it therefore determines $Q^+$
once we prescribe its value at one point. Multiplying the second row
of the coframe identity by $e^{\widetilde P}=e^{-P}(1+f^2)$ gives
\[
 e^{2\widetilde P}d\widetilde Q=2Q\,dP+(1-f^2)\,dQ.
\]
Its time and space components give \eqref{e:qxtrans} and
\eqref{e:qttrans}, while $P^+=\tau-\widetilde P$ gives \eqref{e:ptrans}.

To see how the field equations and constraints transform, write
$A=(P_\tau,e^P Q_\tau)$ and $B=(aP_x,ae^P Q_x)$. Inversion reflects
both vectors by the matrix above. The Ernst step exchanges their
second components and acts on their first components by
\[
 A^+=(1-\widetilde A_1,\widetilde B_2),\qquad
 B^+=(-\widetilde B_1,\widetilde A_2).
\]
Thus $(A_2^+)^2-(B_2^+)^2=-(\widetilde A_2^2-\widetilde B_2^2)$,
and $P^+=\tau-\widetilde P$ reverses the sign of the left-hand side
of \eqref{e:peq} as well. For \eqref{e:qeq} we have
\[
 \partial_\tau(e^{2P^+}Q^+_\tau)-\partial_x(a^2e^{2P^+}Q^+_x)
 =\partial_\tau\widetilde Q_x-\partial_x\widetilde Q_\tau=0 .
\]
Starting with a smooth seed on $\Omega=\mathbb R^2$, we can therefore
iterate the map to any finite depth.

In the constraints $\mathcal E=|A|^2+|B|^2$ and
$a\mathcal M=A\cdot B$. Inversion preserves both quantities
\cite[\S2, following~(4)]{rendallweaver2001}. The formulas for
$A^+,B^+$ give
\[
 \mathcal E^+-\mathcal E=1-2\widetilde A_1=2P^+_\tau-1,\qquad
 a(\mathcal M^+-\mathcal M)=-\widetilde B_1=aP^+_x .
\]
The constraints \eqref{e:lamtau}--\eqref{e:lamx} thus integrate to
\begin{equation}\label{e:lambdaiterate}
 d(\lambda^+-\lambda)=d(\tau-2P^+),\qquad
 \lambda^+=\lambda+\tau-2P^++\mathrm{const}.
\end{equation}

To express the map in the normalized variables of \eqref{e:state},
write $\sqrt3 Z=(-A_1,-B_1,-A_2,B_2)$. Substitution of the formulas
for $A^+,B^+$ gives the normalized map of
\cite[\S3, Eqs.~(13)--(16)]{lim2008},
$Z^+=Z[P^+,Q^+]=\mathcal G_f(Z)$, where
\begin{equation}\label{e:gmap}
  \mathcal G_f
  \begin{pmatrix}
    \Sigma_-\\ N_\times\\ \Sigma_\times\\ N_-
  \end{pmatrix}
  =
  \begin{pmatrix}
    -\mathfrak c(f)\Sigma_- -\mathfrak s(f)\Sigma_\times-1/\sqrt3\\
    -\mathfrak c(f)N_\times+\mathfrak s(f)N_-\\
    \mathfrak s(f)N_\times+\mathfrak c(f)N_-\\
    -\mathfrak s(f)\Sigma_-+\mathfrak c(f)\Sigma_\times
  \end{pmatrix}.
\end{equation}
The linear part is orthogonal, being a composition of two reflections
and a signed exchange. For $u=f^{-1}$ the coefficients are
$(c,s)=(1-u^2,2u)/(1+u^2)$, smooth at $u=0$. In particular,
$\mathcal G_\infty(a,b,c,d)=(-a-1/\sqrt3,-b,d,c)$ and
\begin{equation}\label{e:ginvol}
\mathcal G_\infty\circ\mathcal G_\infty=\operatorname{Id}.
\end{equation}

\subsection{The Taub seed and the recursive construction}\label{s:seed}
Take the Taub solution of \cite[\S4.3, Eqs.~(24)--(27)]{lim2008}
with zero additive constant in $Q$. Fix $w>0$ and $Q_*>0$ and write
\begin{equation}\label{e:seedhyp}
 h_{\mathrm s}(\tau)=\operatorname{sech}(w\tau),\qquad \vartheta(\tau)=\tanh(w\tau).
\end{equation}
The seed is
\begin{equation}\label{e:seedpq}
 P_0=\tau+\log h_{\mathrm s}-\log(2Q_*),\qquad Q_0=2Q_*wx .
\end{equation}
Its state is
\begin{equation}\label{e:seedz}
 Z_0=\left(\frac{w\vartheta-1}{\sqrt3},0,0,\frac{wh_{\mathrm s}}{\sqrt3}\right)
\end{equation}
and we may take
\begin{equation}\label{e:seedlam}
 \lambda_0=-(w^2+1)\tau+2\log\cosh(w\tau)+\lambda_* .
\end{equation}

Let $(P_j,Q_j)$ denote the $j$th iterate of the Taub seed. The
factor in the $j$th transformation is $f_j=Q_{j-1}e^{P_{j-1}}$.
We normalize the input potential by setting
\begin{equation}\label{e:primdef}
q_j:=\frac{Q_{j-1}}{2Q_*},\qquad j\ge1.
\end{equation}
Thus $q_1=wx$. Put $D_j=1+f_j^2$, $R_0=1$, and
$R_j=\prod_{k=1}^jD_k$. Summing \eqref{e:ptrans} and using
\eqref{e:seedpq} gives
\begin{equation}\label{e:prec}
 P_j=P_0+j\tau-\log R_j
 =(j+1)\tau+\log h_{\mathrm s}-\log(2Q_*)-\log R_j .
\end{equation}
Consequently, with \(A_j=q_j e^{j\tau}h_{\mathrm s}\),
\begin{equation}\label{e:frec}
 f_j=Q_{j-1}e^{P_{j-1}}=A_j/R_{j-1},\qquad j\ge1.
\end{equation}
Here $R_j\ge1$. Dividing \eqref{e:qxtrans}--\eqref{e:qttrans} at
level $j-1$ by $2Q_*$ yields, for $j\ge2$,
\begin{equation}\label{e:qxrec}
  (q_j)_x
  =(1-f_{j-1}^{\,2})(q_{j-1})_\tau
  +2q_{j-1}(P_{j-2})_\tau ,
\end{equation}
\begin{equation}\label{e:qtrec}
  (q_j)_\tau
  =e^{-2\tau}\Bigl[
  (1-f_{j-1}^{\,2})(q_{j-1})_x
  +2q_{j-1}(P_{j-2})_x
  \Bigr].
\end{equation}
For the first step we have $q_1=wx$, $(P_0)_\tau=1-w\vartheta$
and $(P_0)_x=0$. Hence
\[
 (q_2)_x=2wx(1-w\vartheta),\qquad
 (q_2)_\tau=we^{-2\tau}-w^3x^2h_{\mathrm s}^2 .
\]
Since $\vartheta'=wh_{\mathrm s}^2$, integration in $x$ gives
$w(1-w\vartheta)x^2$ plus a function of $\tau$ whose derivative is
$we^{-2\tau}$. Choosing the free constant to be $\eta X^2$ yields
\begin{equation}\label{e:qtwo}
  q_2(\tau,x)
=\eta X^2-w(w\vartheta-1)x^2-\frac{w}{2}e^{-2\tau}.
\end{equation}
This normalization agrees with \cite[Appendix~A, Eq.~(A4)]{lim2009}
upon setting $x_0=\tau_0=0$, $(E_1{}^1)_0=2$, $Q_0=Q_*$ and
dividing the potential by $2Q_*$, up to its additive constant.
For the factor of four in \cite[Eq.~(34)]{lim2008} see the correction
in \cite[Appendix~C, Eq.~(C.2)]{bini2009}.

\subsection{Choice of parameters and the common comparison region}\label{s:params}
Each higher potential $q_j$ will have size $X^{a_j}$ at $(0,X)$.
We need its variation across the strip to be smaller than this
prescribed value. We also need the strip to contain the earliest
tube, where the transverse scale is largest. These two requirements
determine the inequalities on the exponents $a_j$.

Fix $M\ge3$, $0<\kappa<1/2$ and
\begin{equation}\label{e:wrange}
 M+\kappa\le w\le M+1-\kappa .
\end{equation}
Then \(w-j\ge\kappa\) for \(j\le M\), and the terminal velocity
\(v=M+1-w\) lies in \([\kappa,1-\kappa]\).
Choose \(a_0=0,a_1=1,a_2=2\), and write \(\Delta_j=a_j-a_{j-1}\).
The construction uses only
\begin{equation}\label{e:deltab}
 1=\Delta_2<\Delta_3<\cdots<\Delta_M,\qquad a_M<w+M .
\end{equation}
For example, at every depth one may take
\begin{equation}\label{e:aexp}
 a_j=j+\frac{(j-1)(j-2)}{2M},\qquad 1\le j\le M.
\end{equation}
Indeed, $\Delta_j=1+(j-2)/M$ for $j\ge2$, and
$a_M-M=(M-1)(M-2)/(2M)<M/2<w$.

Set
\begin{equation}\label{e:dexp}
 d_j=2a_{j-1}-a_{j-2},\qquad 2\le j\le M .
\end{equation}
Since \(a_j-j\) is nondecreasing, \eqref{e:deltab} gives
\begin{equation}\label{e:expgap}
 a_j-d_j=\Delta_j-\Delta_{j-1}>0\quad(3\le j\le M),
 \qquad a_j<w+j\quad(1\le j\le M).
\end{equation}
The first inequality makes $X^{d_j}$ negligible compared with
$X^{a_j}$. The second will keep the transverse radii small compared with $X$.

For the second potential choose
\begin{equation}\label{e:etabnd}
 \eta>\tfrac92 w(w-1).
\end{equation}
For each $3\le j\le M$ fix $c_j>0$ and choose the constant of
integration in \eqref{e:qxrec}--\eqref{e:qtrec} by prescribing
\begin{equation}\label{e:qbase}
 q_j(0,X)=c_jX^{a_j}.
\end{equation}
To locate the transitions use $s=-1$ for $\tau<0$ and $s=+1$
for $\tau>0$. On either side,
$e^{j\tau}h_{\rm s}=2e^{W_{j,s}\tau}/(1+e^{-2w|\tau|})$ with
$W_{j,s}=j-sw$. Put $\varpi=(x-X)/X$. For $|\varpi|\le1/2$ set
\[
 B_{1,s}(\varpi)=w(1+\varpi),\quad B_{2,s}(\varpi)=\eta+(w-sw^2)(1+\varpi)^2,\quad
 B_{j,s}(\varpi)=c_j\quad(j\ge3).
\]
All three expressions are positive, since
$B_{2,s}\ge\eta-\tfrac94 w(w-1)>\eta/2$ by \eqref{e:etabnd}.
With $\beta_{j,s}=B_{j,s}(0)$, define the center by the equation
$2\beta_{j,s}X^{a_j}e^{W_{j,s}\tau}=1$, that is,
\begin{equation}\label{e:centers}
 c_{j,s}=-\frac{\log(2\beta_{j,s}X^{a_j})}{W_{j,s}},\qquad 1\le j\le M .
\end{equation}
The value one singles out the center of a curvature profile. Indeed,
for $K(W)=(-W/\sqrt3,0,0,0)$, \eqref{e:gmap} gives
$\mathcal G_{e^{Wt}}K(W)=C_W(t)$, whose curvature component attains
its maximum magnitude at $t=0$.

The ratios \(a_j/(w+j)\) and \(a_j/(w-j)\) both increase, since for
\(2\le j\le M\),
\begin{align}
 a_j(w+j-1)-a_{j-1}(w+j)
 &=\Delta_j(w+j-1)-a_{j-1}>0,\label{e:leftgap}\\
 a_j(w-j+1)-a_{j-1}(w-j)
 &=\Delta_j(w-j)+a_j>0.\label{e:rgtgap}
\end{align}
Here \(\Delta_j\ge1\), \(a_{j-1}<w+j-1\) and \(w>j\).
Thus for large \(X\),
\begin{equation}\label{e:order}
 c_{M,-}<\cdots<c_{1,-}<0<c_{1,+}<\cdots<c_{M,+},
\end{equation}
with each consecutive gap a positive multiple of $\log X$ plus $O(1)$.
For $R_*>0$ we take the common comparison strip to be
\begin{equation}\label{e:region}
 \mathcal C_X^{[M]}(R_*)=
 \left\{(\tau,x):c_{M,-}-R_*\le\tau\le c_{M,+}+R_*,
                  \quad \frac12\le\frac{x}{X}\le\frac32\right\}.
\end{equation}
By the final inequality in \eqref{e:expgap},
\begin{equation}\label{e:scales}
Xe^{c_{M,-}-R_*}
=e^{-R_*}(2c_M)^{-1/(w+M)}\,X^{\,1-a_M/(w+M)}\longrightarrow\infty.
\end{equation}
Set $\tau_{\min}=c_{M,-}-R_*$. For every selected center $c$ we
have $c\ge\tau_{\min}$ by \eqref{e:order}. Since $\chi_W^0\ge2/3$,
the scale $\ell_c=2e^{-c}/\chi_W^0$ satisfies
\[
 \frac{\rho\ell_c}{X}\le \frac{3\rho e^{-\tau_{\min}}}{X}=o(1)
\]
by \eqref{e:scales}. Thus all tubes of fixed transverse radius fit
inside the spatial strip for large $X$.

Set \(\mathscr E_x=x\partial_x\) and
\[
 \mathcal J_J=\{\partial_\tau^a\mathscr E_x^b:a+b\le J,\ a,b\ge0
 \text{ integers}\},\qquad |F|_{\mathcal J_J}=\sum_{L\in\mathcal J_J}|LF|.
\]
The two generators commute, and
\(x^b\partial_x^b=\prod_{p=0}^{b-1}(\mathscr E_x-p)\).
Since \(x\ge X/2\), this gives
\( |\partial_\tau^a\partial_x^b F|\le C_bX^{-b}|F|_{\mathcal J_J}\).
In the coordinates $(t,\xi)=(\tau-c,(x-X)/\ell_c)$ we obtain
\[
 |\partial_t^a\partial_\xi^b F(c+t,X+\ell_c\xi)|
 \le C_b(\ell_c/X)^b|F|_{\mathcal J_J}(c+t,X+\ell_c\xi),
 \qquad a+b\le J .
\]

\begin{proposition}\label{t:primest}
Fix \(M\ge3\), \(R_*>0\), an integer \(J\ge0\), and the parameters of
\eqref{e:wrange}--\eqref{e:qbase}. On \(\mathcal C_X^{[M]}(R_*)\), for
all sufficiently large \(X\) and \(3\le j\le M\),
\begin{align}
 |\partial_x q_j|_{\mathcal J_J}&\le CX^{d_j-1},\label{e:qxbd}\\
 |\partial_\tau q_j|_{\mathcal J_J}&\le CX^{d_j}.\label{e:qtbd}
\end{align}
The relative error \(r_j=q_j/(c_jX^{a_j})-1\) satisfies
{\begin{equation}\label{e:qrelerr}
 |r_j|_{\mathcal J_{J+1}}\le C X^{d_j-a_j}.
\end{equation}}
In particular \(q_j\ge c_jX^{a_j}/2\) by \eqref{e:expgap}. At every
level \(1\le j\le M\),
\begin{equation}\label{e:logbd}
 |L\log f_j|+|L\log D_j|\le C\qquad
 ({L\in\mathcal J_{J+1}},\ \operatorname{ord}L\ge1).
\end{equation}
{The state also satisfies \(|Z_i|_{\mathcal J_J}\le C\) for \(0\le i\le M\).}
The constants and the threshold for \(X\) depend only on the fixed parameters and \(J\).
\end{proposition}

\begin{proof}
Fix $J$ and argue by induction on the level. The term with
coefficient $f_i^2$ in the equation for $q_{i+1}$ can be large.
The preceding Ernst transformation lets us write it as a derivative
times $q_i^2$. Integrating this derivative before estimating its size
avoids a factor of $\log X$ from the length of the strip.

\smallskip\noindent\emph{Step 1. The seed bounds.}
Since $e^{-2\tau}\le e^{-2\tau_{\min}}=o(X^2)$ by
\eqref{e:scales}, \eqref{e:qtwo} gives
\[
 CX^2\ge q_2\ge[\eta-\tfrac94 w(w-1)-o(1)]X^2\ge\eta X^2/2.
\]
The formulas for the first derivatives of $q_2$ and
$\partial_\tau^a h_{\rm s}^2=O_a(h_{\rm s}^2)$ give
\begin{equation}\label{e:qtwobd}
 |\partial_x q_2|_{\mathcal J_J}\le CX,\qquad
 |\partial_\tau q_2|_{\mathcal J_J}\le C(e^{-2\tau}+w^2x^2h_{\rm s}^2)
 =Ce^{-2\tau}D_1\le CX^2 .
\end{equation}
Dividing by the lower bound for $q_2$ and using the chain rule
bounds all positive-order derivatives of $\log q_2$ through order
$J+1$. At every level \eqref{e:frec} gives
\[
 \log f_j=\log q_j+j\tau+\log h_{\rm s}
                  -\sum_{k=1}^{j-1}\log D_k .
\]
Since $\log D_j=\log(1+e^{2\log f_j})$ and
$\frac{d}{dz}\log(1+e^{2z})=1+\tanh z$ has bounded derivatives of
all orders, the bounds for $\log f_j$ pass to $\log D_j$.
Starting with $q_1=wx$ and then using the bounds for $\log q_2$
proves \eqref{e:logbd} for $j=1,2$.

\smallskip\noindent\emph{Step 2. Cancellation between successive transformations.}
Suppose the estimates hold through level $i$, where $2\le i<M$.
Write $b=e^{-2\tau}$, $\mathsf D F=(\mathscr E_x F,\partial_\tau F)^t$ and
\[
 B=\begin{pmatrix}0&x\\ b/x&0\end{pmatrix},\qquad B^2=bI.
\]
By \eqref{e:qxrec}--\eqref{e:qtrec},
$\mathsf Dq_{i+1}=B[(1-f_i^2)\mathsf Dq_i+2q_i\mathsf DP_{i-1}]$.
To evaluate $f_i^2 B\mathsf Dq_i$, let $(\widetilde P,\widetilde Q)$
be the inversion of $(P_{i-2},Q_{i-2})$ used at the preceding step.
With $p=f_{i-1}^2/(1+f_{i-1}^2)$, the inversion and the Ernst
equations in \S\ref{s:transf} read
\[
 2Q_*\widetilde Q=p/q_{i-1},\qquad
 P_{i-1}=\tau-\widetilde P,\qquad
 2Q_*\mathsf Dq_i=e^{2\widetilde P} B\mathsf D\widetilde Q .
\]
Apply $B$ to the last identity and use $B^2=bI$ and
$f_i=2Q_*q_i e^{\tau-\widetilde P}$. Then
\[
 f_i^2 B\mathsf Dq_i
 =2Q_*q_i^2 e^{2\tau}b\,\mathsf D\widetilde Q
 =q_i^2\mathsf D(p/q_{i-1}).
\]
Set $g_i=q_i^2p/q_{i-1}$. Differentiating the product gives
$\mathsf Dg_i=q_i^2\mathsf D(p/q_{i-1})+2g_i\mathsf D\log q_i$,
so the term containing $f_i^2$ cancels and we obtain
\begin{equation}\label{e:sumest}
 \mathsf D(q_{i+1}+g_i)
 =B(\mathsf Dq_i+2q_i\mathsf DP_{i-1})+2g_i\,\mathsf D\log q_i .
\end{equation}
By the induction hypothesis, the
bounded derivatives of $p=(1+\tanh(\log f_{i-1}))/2$ and $\log q_k$
give $|g_i|_{\mathcal J_{J+1}}\le C X^{2a_i-a_{i-1}}$.
Also $P_{i-1}=\log f_i-\log(2Q_*q_i)$ has bounded derivatives
of positive order. The entries $x,b/x$ of $B$ and their derivatives
are $O(X)$ by \eqref{e:scales}. Subtracting $\mathsf Dg_i$ in
\eqref{e:sumest} and using the product rule gives
\begin{equation}\label{e:pairbd}
 |\mathsf Dq_{i+1}|_{\mathcal J_J}
 \le C\big(X^{1+a_i}+X^{2a_i-a_{i-1}}\big)
 \le C X^{d_{i+1}} .
\end{equation}
Here $d_{i+1}=2a_i-a_{i-1}$ and $\Delta_i\ge1$.
This proves \eqref{e:qxbd}--\eqref{e:qtbd} since
$\partial_x=x^{-1}\mathscr E_x$.

\smallskip\noindent\emph{Step 3. Integration on the growing strip.}
Let $I_X$ be the time interval of \eqref{e:region}. Along $x=X$ the
time component of \eqref{e:sumest} has two terms. The first satisfies
\[
 \int_{I_X} b\bigl|(q_i)_x+2q_i(P_{i-1})_x\bigr|\,d\tau
 \le \tfrac12 C X^{a_i-1}e^{-2\tau_{\min}}\le C X^{a_i+1}.
\]
For the second we have
\[
 \int_{I_X}2|g_i\,\partial_\tau\log q_i|\,d\tau
 \le CX^{d_{i+1}}\int_{I_X}|\partial_\tau\log q_i|\,d\tau .
\]
The last integral is uniformly bounded. For $i=2$ the two
time-dependent terms of \eqref{e:qtwo} are monotone, each varies
by at most $CX^2$, and $q_2\ge\eta X^2/2$. For $i\ge3$,
\eqref{e:qtbd} and $|I_X|=O(1+\log X)$ bound the integral by
$C X^{d_i-a_i}(1+\log X)$, which tends to zero by \eqref{e:expgap}.

The endpoint terms from $g_i$ are $O(X^{d_{i+1}})$. Since
$a_i+1\le d_{i+1}$, integration from $(0,X)$ to $(\tau,X)$ bounds
the variation of $q_{i+1}$ by $CX^{d_{i+1}}$. Now integrate
\eqref{e:qxbd} from $(\tau,X)$ to $(\tau,x)$. With $j=i+1$,
\eqref{e:qbase} gives
{\begin{equation}\label{e:qerr}
 |q_j(\tau,x)-c_jX^{a_j}|\le C X^{d_j}+C X^{d_j-1}|x-X|
 \le C X^{d_j}.
\end{equation}}
Every derivative of $q_j$ of order $1$ through $J+1$ is a
derivative of order at most $J$ of a component of $\mathsf Dq_j$.
Hence \eqref{e:pairbd} and \eqref{e:qerr} imply \eqref{e:qrelerr}.
Since $d_j<a_j$, we obtain $q_j\ge c_jX^{a_j}/2$ and uniform bounds
on the positive-order derivatives of $\log q_j$ through order $J+1$.
Differentiating the formula of Step~1 gives
\begin{equation}\label{e:logf}
 \mathsf D\log f_j=\mathsf D\log q_j+(0,j-w\vartheta)^t
                    -\sum_{k=1}^{j-1}\mathsf D\log D_k .
\end{equation}
All the $D_k$ on the right have $k<j$, so the induction hypothesis
and Step~1 give \eqref{e:logbd} at level $j$. Finally, on this strip
$\mathfrak c(f)=\tanh(\log f)$ and
$\mathfrak s(f)=\operatorname{sech}(\log f)$. Their derivatives in
$\log f$ are bounded at every order. Composing the maps in
\eqref{e:gmap} starting from \eqref{e:seedz} gives the stated bounds
for $Z_j$.
\end{proof}

\section{Curvature and frame transitions in the iterated solution}\label{s:bounces}
At time $c_{k,s}$ the $k$th transformation produces a curvature
profile. Each subsequent transformation may exchange the curvature
and frame profiles. We determine the final profile by controlling
the coefficients of the transformations on the whole strip.

\subsection{Propagation of the transformation factors}\label{s:times}
The times $c_{i,s}$ were chosen from the numerators
$A_i=q_i e^{i\tau}h_{\rm s}$. The actual factor $f_i=A_i/R_{i-1}$
also contains all the earlier denominators. To estimate their effect
on $1/f_i$, use \eqref{e:frec} to write
\begin{equation}\label{e:factorone}
 R_i=R_{i-1}+\frac{A_i^2}{R_{i-1}}=A_i(f_i+f_i^{-1}).
\end{equation}
Since $R_0=1$, summing the increments up to level $i-1$ gives
\[
 \delta_i:=f_i^{-1}-A_i^{-1}=\frac{R_{i-1}-1}{A_i}
         =\sum_{k=1}^{i-1}\frac{A_k^2}{R_{k-1}A_i}.
\]
We claim that
\begin{equation}\label{e:factortwo}
 \delta_1=0,\qquad |\delta_2|_{\mathcal J_J}\le C_{J,w}h_{\rm s}/\eta,
 \qquad |\delta_i|_{\mathcal J_J}\le C X^{d_i-a_i}
          \quad (3\le i\le M).
\end{equation}
In particular all higher-level errors are $O(X^{-\nu})$ with
$\nu=\min_{3\le i\le M}(a_i-d_i)>0$ by \eqref{e:expgap}.
For $i\ge3$ the constants may depend on the fixed parameters and $J$.

For $i=2$ we have $\delta_2=A_1^2/A_2=w^2x^2h_{\rm s}/q_2$.
Using $q_2\ge\eta X^2/2$ and differentiating with
\eqref{e:qtwo} and \eqref{e:qtwobd} gives \eqref{e:factortwo}
with $C_{J,w}$ independent of $\eta$. The lower bound for $q_2$
holds for all sufficiently large $X$ once $\eta$ satisfies
\eqref{e:etabnd}.

For $i\ge3$, put $q_0=1$ and $A_0=h_{\rm s}$, so $R_0=1\ge A_0$.
For $k\ge2$ positivity and \eqref{e:factorone} give
$R_{k-1}\ge2A_{k-1}$. Thus for $1\le k<i$,
\[
 0\le\frac{A_k^2}{R_{k-1}A_i}
 \le\frac{A_k^2}{A_{k-1}A_i}
 =\frac{q_k^2}{q_{k-1}q_i}\,e^{-(i-k-1)\tau}
 \le C X^{d_{k+1}+i-k-1-a_i}.
\]
The last step uses $q_j\asymp X^{a_j}$ from
\eqref{e:qtwo} and Proposition~\ref{t:primest}, and
$e^{-\tau}\le CX$ from \eqref{e:scales}.
Since $\Delta_1=\Delta_2=1$ and the increments are nondecreasing,
$d_{r+1}-d_r=2\Delta_r-\Delta_{r-1}\ge1$ for $r\ge2$.
Summing these inequalities gives $d_{k+1}+i-k-1\le d_i$.
By \eqref{e:frec}, \eqref{e:logbd} and the bounds for $\log q_j$
in Proposition~\ref{t:primest}, the logarithm of each summand
has bounded positive-order derivatives. The chain rule therefore
bounds each derivative through order $J$ by a constant times the
summand itself. Summing over $k$ proves \eqref{e:factortwo}.

\subsection{The outer transition windows}
The leading terms of $q_1$ and $q_2$ vary across the strip, so
their profiles have a spatially dependent time shift. To compute it,
first keep the exact factors $b_1=f_1$ and $b_2=f_2$ and replace the
higher potentials by their prescribed values at $(0,X)$. Put
\[
 b_i=c_iX^{a_i}e^{i\tau}h_{\rm s}\quad(i\ge3),\qquad
 Z^{\rm app}=\mathcal G_{b_M}\cdots\mathcal G_{b_1} Z_0.
\]
This approximation also covers the central window. Away from
$\tau=0$ we use the exponential factors on each side $s\tau>0$.
With $y=x/X$, they are
\[
 p_{i,s}=2B_{i,s}(y-1)X^{a_i}e^{W_{i,s}\tau}
 =\frac{B_{i,s}(y-1)}{\beta_{i,s}}e^{W_{i,s}(\tau-c_{i,s})}.
\]
We shall use the following two bounds on \eqref{e:region}.
\begin{equation}\label{e:explicitproduct}
\begin{aligned}
 |Z_M-Z^{\rm app}|_{\mathcal J_J}&\le C'_J X^{-\nu},\\
 \left|Z_M-
 \mathcal G_{p_{M,s}}\cdots\mathcal G_{p_{1,s}}K(1-sw)
 \right|_{\mathcal J_J}
 &\le C_J e^{-w|\tau|}+C'_J X^{-\nu}\qquad(s\tau>0).
\end{aligned}
\end{equation}
The constants may depend on the fixed strip and parameters. For $J=0$
the coefficient of $e^{-w|\tau|}$ depends only on $M,w$.

The coefficients of \eqref{e:trig} satisfy
$\mathfrak c(f)+\mathrm i\mathfrak s(f)=H(1/f)=-H(-f)$,
where $H(u)=(1+\mathrm i u)/(1-\mathrm i u)$. The identity
\[
 H(u)-H(v)=\frac{2\mathrm i(u-v)}{(1-\mathrm i u)(1-\mathrm i v)}.
\]
bounds the change in the coefficients in terms of an additive error
in $f$ or $1/f$. For a relative error write $u-v=v(u/v-1)$.
The multipliers $(1-\mathrm i u)^{-1}$ and $v/(1-\mathrm i v)$
have modulus at most one and bounded derivatives with respect to
$\log|u|$ and $\log|v|$. Composing with $u,v$ therefore preserves
these derivative bounds through order $J$ whenever their positive-order
logarithmic derivatives are bounded.

For $i\ge3$ replace $1/f_i$ by
$1/A_i$ using \eqref{e:factortwo}, then use
$A_i/b_i=1+r_i$ from \eqref{e:qrelerr}. These two changes cost
$O(X^{-\nu})$ through order $J$. The first two factors are exact,
so composition gives the first line of \eqref{e:explicitproduct}.

For the second line put $m=1+e^{-2w|\tau|}$. Then
$b_i=p_{i,s}/m$ for $i=1$ and $i\ge3$. At $i=2$ first replace
$1/f_2$ by $1/A_2$ with error $O(h_{\rm s}/\eta)$.
Equation~\eqref{e:qtwo} gives
\[
 A_2+\tfrac{w}{2}h_{\rm s}
 =\big[\eta+(w-w^2\vartheta)y^2\big]X^2e^{2\tau}h_{\rm s}
 =\frac{p_{2,s}}{m}
 \left(1+\frac{w^2(s-\vartheta)y^2}{B_{2,s}(y-1)}\right).
\]
The additive correction on the left is $O(h_{\rm s})$, and the
relative correction on the right is $O(e^{-2w|\tau|})$, since
$m-1$ and $s-\vartheta$ are of that order and
$B_{2,s}\ge\eta/2$. Differentiation gives the same estimates through
order $J$. By \eqref{e:seedz}, $Z_0-K(1-sw)=O(e^{-w|\tau|})$
with its derivatives. Replacing the factors one at a time and using
the product rule proves the second line of \eqref{e:explicitproduct}.
At order zero each remaining map is an affine isometry, and the
intermediate states starting from $K(1-sw)$ have norm at most
$|K(1-sw)|+M/\sqrt3$. Together with \eqref{e:etabnd}, this bounds
the coefficient of $e^{-w|\tau|}$ in terms of $M,w$ alone.

\begin{proposition}[Outer transition windows]\label{t:windows}
Fix an odd depth $M\ge3$ and the parameters of \S\ref{s:params}
independently of \(X\). Let \(R,\rho>0\) and let \(J\ge0\) be an
integer. On the rectangle \(|t|\le R, |\xi|\le\rho\) at
\(c=c_{k,s}\), put \(W=W_{k,s}\) and \(\ell_c=2e^{-c}/\chi_W^0\).
Then
\[
 Z_M(c+t,X+\ell_c\xi)\longrightarrow
 \begin{cases}
 C_W(t),& k\text{ odd},\\
 F_W(t),& k\text{ even},
 \end{cases}
 \qquad 1\le k\le M,\quad s=\pm1 ,
\]
in \(C^J\), uniformly over the finite set of centers. The time
intervals are disjoint for all sufficiently large $X$. The odd levels
contribute $M+1$ curvature profiles.

On the full strip $|t|\le R$, $x=X(1+\varpi)$, $|\varpi|\le1/2$,
the limit of $Z_M(c+t,X(1+\varpi))$ in $C^J(t,\varpi)$ is
$C_W(t+\sigma_{k,s}(\varpi))$ for odd $k$ and
$F_W(t+\sigma_{k,s}(\varpi))$ for even $k$, where
\[
 \sigma_{k,s}(\varpi)=W^{-1}\log\!\left(B_{k,s}(\varpi)/B_{k,s}(0)\right).
\]
The shift vanishes identically for $k\ge3$.
\end{proposition}

\begin{figure}[htbp]
\centering
\begin{tikzpicture}[color=figink,x=1.25cm,y=.66cm,font=\small,>=Latex]
  \node[anchor=east,font=\footnotesize] at (.12,7.0) {Depth};
  \foreach \x/\lab in {1/{c_{7,-}},2/{c_{5,-}},3/{c_{3,-}},4/{c_{1,-}},6/{c_{1,+}},7/{c_{3,+}},8/{c_{5,+}},9/{c_{7,+}}}
    {\node at (\x,7.0) {$\lab$};}
  \draw[->,figgray,semithick] (.55,7.48)--(9.45,7.48)
    node[above left,font=\footnotesize]{increasing $\tau$};
  \draw[loosely dashed,figgray] (5,6.65)--(5,-.35);
  \node[font=\footnotesize] at (5,7.0) {$\tau=0$};
  \foreach \j in {1,...,7}{
    \pgfmathsetmacro{\yy}{7-\j}
    \node[anchor=east] at (.15,\yy) {$j=\j$};
    \ifnum\j=7
      \fill[figprimary!7,rounded corners=2pt] (.53,-.38) rectangle (9.47,.38);
    \fi
    \foreach \xx/\birth in {1/7,2/5,3/3,4/1,6/1,7/3,8/5,9/7}{
      \ifnum\j<\birth
        \node[text=figgray!85] at (\xx,\yy) {--};
      \else
        \pgfmathtruncatemacro{\parity}{mod(\j-\birth,2)}
        \ifnum\j>\birth
          \draw[->,thin,figgray] (\xx,\yy+.75)--(\xx,\yy+.27);
        \fi
        \ifnum\parity=0
          \node[draw=figprimary,fill=figprimary!13,text=figprimary,rounded corners=2pt,
                minimum width=8mm,minimum height=4.6mm,inner sep=1pt] at (\xx,\yy) {$C$};
        \else
          \node[draw=figaccent,fill=figaccent!13,text=figaccent,rounded corners=2pt,
                minimum width=8mm,minimum height=4.6mm,inner sep=1pt] at (\xx,\yy) {$F$};
        \fi
      \fi
    }
  }
\end{tikzpicture}
\caption[Curvature windows retained at depth seven]{The eight
odd-level windows for $M=7$ in the time order of \eqref{e:order}.
A dash marks a window that has yet to appear. Each subsequent
transformation interchanges the curvature ($C$) and frame ($F$)
profiles.}\label{fig:retained-windows}
\end{figure}
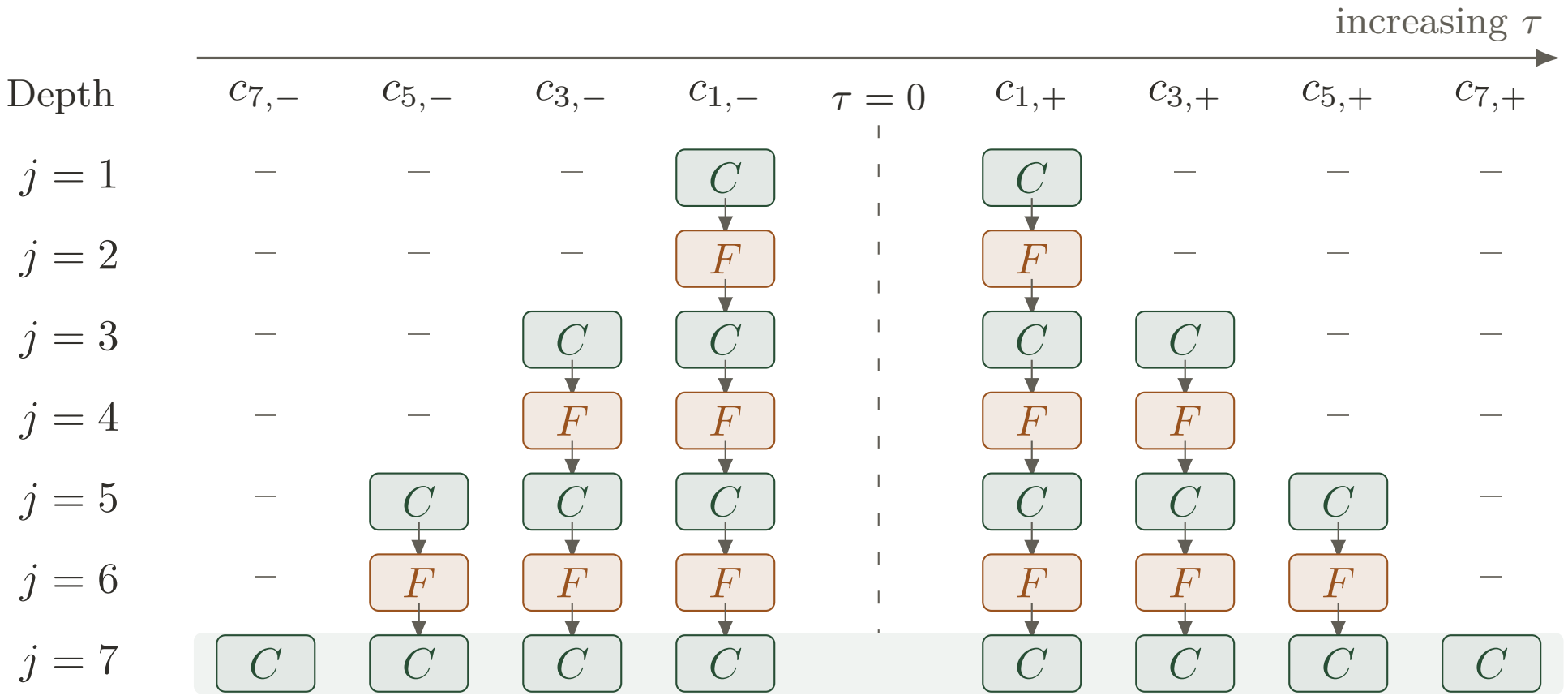

\begin{proof}
Fix $k,s$. In the second line of \eqref{e:explicitproduct} retain
the $k$th factor, replace the earlier parameters by zero and the
later ones by infinity. Denote the resulting profile by $V_{k,s}$.
Write $t=\tau-c_{k,s}$, $W=W_{k,s}$ and
$u=t+\sigma_{k,s}(\varpi)$. Since
$\mathcal G_0K(V)=K(V+1)$, the first $k-1$ maps send $K(1-sw)$
to $K(k-sw)=K(W)$. For the active factor $p_{k,s}=e^{Wu}$,
\eqref{e:gmap} gives
\[
 \mathcal G_{e^{Wu}}K(W)
   =(W\tanh(Wu)-1,0,0,W\operatorname{sech}(Wu))/\sqrt3=C_W(u).
\]
By \eqref{e:ginvol} and \eqref{e:gmap}, each of the last $M-k$
maps $\mathcal G_\infty$ interchanges $C_W$ and $F_W$. Since $M$ is
odd, $V_{k,s}=C_W(u)$ for odd $k$ and $V_{k,s}=F_W(u)$ for even $k$
(Figure~\ref{fig:retained-windows}).

To estimate the replacement error let
$D_{k,s}=\sum_{i<k}p_{i,s}+\sum_{i>k}p_{i,s}^{-1}$.
By \eqref{e:trig} their coefficient errors at order zero are at most
$2p_{i,s}$ and $2/p_{i,s}$, respectively. The same bounds, up to
$C_J$, hold through order $J$ by the Cayley formula used in
\eqref{e:explicitproduct} and the bounded logarithmic derivatives
of $p_{i,s}$. Telescoping the replacements on the half-strip
$s\tau>0$ gives
\begin{equation}\label{e:pexpand}
 |Z_M-V_{k,s}|_{\mathcal J_J}\le
 C_J\big(e^{-w|\tau|}+D_{k,s}\big)+C'_J X^{-\nu}.
\end{equation}
At order zero $C_0$ depends only on $M,w$, since each remaining map
is an affine isometry and all intermediate states are bounded by
$|K(1-sw)|+M/\sqrt3$. On the window $|t|\le R$ take $R_*>R$.
For $i<k$ the parameter $p_{i,s}$ tends to zero uniformly, while for
$i>k$ its reciprocal tends to zero. Indeed, \eqref{e:order} separates
the centers by gaps tending to infinity, and $W_{i,s}$ is positive on
the left and negative on the right. Thus $D_{k,s}\to0$ and
$|\tau|\to\infty$ on this window. Since
$\partial_\varpi=(1+\varpi)^{-1}\mathscr E_x$, \eqref{e:pexpand}
proves convergence in $C^J(t,\varpi)$.

On the tube $\varpi=(\ell_c/X)\xi$ we have $\ell_c/X\to0$ by
\eqref{e:scales}. Hence $\sigma_{k,s}(\varpi)\to\sigma_{k,s}(0)=0$
uniformly, and each $\xi$-derivative brings a factor $\ell_c/X$.
The same change of variables in the full-strip estimate gives
convergence in $C^J(t,\xi)$. By \eqref{e:order} the windows are
eventually disjoint. There are $(M+1)/2$ odd levels on each side.
\end{proof}

\section{From the reduced variables to spacetime geometry}\label{s:recover}

Section~\ref{s:bounces} gives estimates for $Z$ at equal areal time.
Definition~\ref{t:bounce} compares curvature and its covariant
derivatives at equal Hubble time in transported frames. The Gowdy
equations express the aligned tensors through order $q$ in terms of
$Z$ and its first $q+1$ transverse derivatives. Two further estimates
account for the change of clock and the relative rotation of the frames.

\subsection{Frame commutators and the second fundamental form}\label{s:aligned}
The constraints eliminate the lapse derivatives from the commutators
of the aligned frame. With
\begin{equation}\label{e:jdef}
 \mathcal J=N_{\times}\Sigma_{-}-N_{-}\Sigma_{\times},\qquad
 \boldsymbol{\partial}_1=2e^{-\tau}\partial_x,
\end{equation}
the constraints \eqref{e:lamtau}--\eqref{e:lamx} read
\begin{equation}\label{e:lamz}
 \lambda_{\tau}=-3|Z|^2,\qquad \lambda_x=-6e^\tau\mathcal J .
\end{equation}
Write $[e_a,e_b]=C_{ab}{}^d e_d$ and $\widehat C=C/H$. Since
$\theta^d(e_a)=\delta^d_a$, the exterior derivative of $\theta^d$ gives
\begin{equation}\label{e:commdef}
 \widehat C_{ab}{}^d=-H^{-1}d\theta^d(e_a,e_b).
\end{equation}
For a Killing-invariant function $F$ we have
$dF=\mathcal L^{-1}(F_\tau\theta^0+e^{-\tau}F_x\theta^1)$.
Differentiating \eqref{e:coframe} gives
\[
 \begin{aligned}
 d\theta^0&=d\log\mathcal L\wedge\theta^0,&
 d\theta^1&=(d\log\mathcal L+d\tau)\wedge\theta^1,\\
 d\theta^3&=-\tfrac12(dP+d\tau)\wedge\theta^3 .
 \end{aligned}
\]
The off-diagonal coefficients come from
\begin{equation}\label{e:dtheta}
 d\theta^2=\tfrac12(dP-d\tau)\wedge\theta^2+e^P dQ\wedge\theta^3 .
\end{equation}
Substitute $4d\log\mathcal L=d\lambda-3d\tau$ and use
\eqref{e:lamz}, \eqref{e:state} and $H\mathcal L=\chi/2$.
Up to antisymmetry the only possibly nonzero coefficients are
\begin{equation}\label{e:comm}
\begin{aligned}
 \chi\widehat C_{01}{}^0&=-3\mathcal J,&
 \chi\widehat C_{01}{}^1&=(3|Z|^2-1)/2,\\
 \chi\widehat C_{02}{}^2&=1+\sqrt3\Sigma_-,&
 \chi\widehat C_{03}{}^3&=1-\sqrt3\Sigma_-,&
 \chi\widehat C_{03}{}^2&=2\sqrt3\Sigma_\times,\\
 \chi\widehat C_{12}{}^2&=\sqrt3 N_\times,&
 \chi\widehat C_{13}{}^3&=-\sqrt3 N_\times,&
 \chi\widehat C_{13}{}^2&=-2\sqrt3 N_- .
\end{aligned}
\end{equation}
For $1\le i,j\le3$, differentiating $h(e_i,e_j)=\delta_{ij}$
along $e_0$ gives
\[
 -(\mathcal L_{e_0}h)(e_i,e_j)
 =h([e_0,e_i],e_j)+h(e_i,[e_0,e_j]).
\]
Thus
\begin{equation}\label{e:kcomp}
 k_{ij}=\tfrac12(C_{0i}{}^j+C_{0j}{}^i),\qquad
 \mathsf K_{ij}=\tfrac12(\widehat C_{0i}{}^j+\widehat C_{0j}{}^i).
\end{equation}
Substitution of \eqref{e:comm} gives
\begin{equation}\label{e:normk}
  \mathsf K_{\alpha\beta}
  =\frac{k_{\alpha\beta}}{H}
  =\frac{1}{\chi}
  \begin{pmatrix}
    \dfrac{3|Z|^2-1}{2} & 0 & 0\\[4pt]
    0 & 1+\sqrt3\,\Sigma_- & \sqrt3\,\Sigma_\times\\
    0 & \sqrt3\,\Sigma_\times & 1-\sqrt3\,\Sigma_-
  \end{pmatrix}.
\end{equation}
Since $\operatorname{tr}\mathsf K=3$, the normalized shear is
\begin{equation}\label{e:shear}
 \Sigma^H_{ij}=\mathsf K_{ij}-\delta_{ij}.
\end{equation}
For the curvature profile $C_W$ the spatial brackets in
\eqref{e:comm} reduce to
\begin{equation}\label{e:spcomm}
 [e_1,e_3]=n e_2,\qquad n/H=-2\sqrt3 N_-/\chi_W,\qquad
 [e_1,e_2]=[e_2,e_3]=0 .
\end{equation}

\subsection{The connection and the full curvature tensor}\label{s:connect}
When we differentiate the connection coefficients, the derivative
of their common factor $H$ also enters the curvature. Following the
Hubble normalization of \cite[preprint, eq.~(22)]{uggla2003}, with
the positive scale \eqref{e:hubble}, set
\begin{equation}\label{e:normfrm}
  \widehat e_a:=H^{-1}e_a,\qquad
  r_a:=\widehat e_a(\log H)=H^{-2}e_a(H).
\end{equation}
For a Killing-invariant scalar $F$, the frame \eqref{e:frame} and
$H\mathcal L=\chi/2$ give
\begin{equation}\label{e:normder}
  \widehat e_0F=\frac{2}{\chi}\partial_\tau F,\qquad
  \widehat e_1F=\frac{1}{\chi}\boldsymbol{\partial}_1F,\qquad
  \widehat e_2F=\widehat e_3F=0 .
\end{equation}

Differentiate $\log H=\log\chi-\log2-(\lambda-3\tau)/4$.
Since $3-\lambda_\tau=6\chi$ and
$\boldsymbol{\partial}_1\lambda=-12\mathcal J$ by \eqref{e:lamz},
\begin{equation}\label{e:loghder}
  r_0=3+\frac{2}{\chi}\partial_\tau\log\chi,\qquad
  r_1=\frac{\boldsymbol{\partial}_1\log\chi+3\mathcal J}{\chi},
  \qquad
  r_2=r_3=0 .
\end{equation}

Define the normalized connection matrices $\gamma_a$ in the aligned
frame by
\begin{equation}\label{e:conn}
 \nabla_{e_a}e_b=H(\gamma_a)^d{}_b e_d,\qquad
 (\gamma_a)^d{}_b=\gamma_{ab}{}^d,\qquad
 \widehat C_{abc}=\eta_{cd}\widehat C_{ab}{}^d .
\end{equation}
Lowering indices with $\eta$, the Koszul formula gives
\begin{equation}\label{e:koszul}
 2\gamma_{abc}=\widehat C_{abc}-\widehat C_{bca}+\widehat C_{cab}.
\end{equation}
In particular $2\gamma_{0ij}=\widehat C_{0i}{}^j-\widehat C_{0j}{}^i$
for spatial $i,j$, since $[e_i,e_j]$ is tangent. Hence
\begin{equation}\label{e:gammac}
 \gamma_{02}{}^3=-\gamma_{03}{}^2=-\sqrt3\Sigma_\times/\chi,\qquad
 \gamma_{00}{}^1=\gamma_{01}{}^0=-3\mathcal J/\chi .
\end{equation}
Differentiating $\nabla_{e_b}e_c=H(\gamma_b)^d{}_c e_d$ yields
\[
 H^{-2}\nabla_{e_a}\nabla_{e_b}e_c
 =\bigl(\widehat e_a\gamma_b+r_a\gamma_b+\gamma_a\gamma_b\bigr)^d{}_c e_d .
\]
Antisymmetrize in $a,b$ and subtract
$H^{-2}\nabla_{[e_a,e_b]}e_c=\widehat C_{ab}{}^d(\gamma_d)^f{}_c e_f$.
By \eqref{e:riemdef} the endomorphism
$\mathsf C_{ab}=H^{-2}R(e_a,e_b)$ is
\begin{equation}\label{e:normcur}
 \mathsf C_{ab}=(\widehat e_a+r_a)\gamma_b
 -(\widehat e_b+r_b)\gamma_a+[\gamma_a,\gamma_b]-\widehat C_{ab}{}^d\gamma_d .
\end{equation}
Thus $\gamma$ depends algebraically on $Z$, and $\mathsf C$ involves
at most one derivative of $Z$. Projection onto the slice gives
\begin{equation}\label{e:spconn}
 H^{-1}h({}^{(3)}\nabla_{e_i}e_j,e_k)=\gamma_{ijk}\qquad (1\le i,j,k\le3).
\end{equation}
Since the normal component of $\nabla_{e_i}e_j$ is $-k_{ij}e_0$,
the Gauss equation \cite[\S2.5.1, eq.~(2.92)]{gourgoulhon2007}
in our index convention reads
\begin{equation}\label{e:spcur}
 H^{-2}{}^{(3)}R_{ijkl}=\mathsf C_{ijkl}
          -\mathsf K_{il}\mathsf K_{jk}+\mathsf K_{jl}\mathsf K_{ik}.
\end{equation}

\subsection{Spatial curvature of the Bianchi~II reference}\label{s:spatial}
We use the spatial brackets to compute the individual sectional
curvatures of the Taub slices. Let
$K_{ij}=h({}^{(3)}R(e_i,e_j)e_j,e_i)$ and recall the orbit shape
operator $S_{\rm orb}$ from \S\ref{s:core}. Since the orbit is flat
and $\operatorname{tr}S_{\rm orb}=0$, its Gauss equation gives
$K_{23}=-\det S_{\rm orb}=\tfrac12\operatorname{tr}(S_{\rm orb}^2)$.
The traced Riccati equation along transverse geodesics
\cite[\S1.2, eq.~(3)]{eschenburg1987} gives
\[
 K_{12}+K_{13}=-\partial_\ell\operatorname{tr}S_{\rm orb}-
                     \operatorname{tr}(S_{\rm orb}^2)=-\operatorname{tr}(S_{\rm orb}^2).
\]
Hence \({}^{(3)}R=2(K_{12}+K_{13}+K_{23})
=-\operatorname{tr}(S_{\rm orb}^2)\). Expressing the matrix from
\S\ref{s:core} in terms of \eqref{e:state} and \eqref{e:hubble}, we find
\begin{equation}\label{e:refstat}
 \frac{S_{\rm orb}}{H}=\frac{\sqrt3}{\chi}
 \begin{pmatrix}-N_\times&N_-\\ N_-&N_\times\end{pmatrix},
 \qquad H^{-2}{}^{(3)}R=-\frac{6(N_\times^2+N_-^2)}{\chi^2}.
\end{equation}
The slices of $F_W$ are flat because the orbit metric is spatially
constant. For $C_W$, substituting $N_\times=0$ and
$N_-=W\operatorname{sech}(Wt)/\sqrt3$ gives
\begin{equation}\label{e:refcur}
 H^{-2}{}^{(3)}R(t)=-\frac{2W^2\operatorname{sech}^2(Wt)}{\chi_W(t)^2},
 \qquad H^{-2}{}^{(3)}R(0)=-\frac{72W^2}{(W^2+4)^2}.
\end{equation}
By \eqref{e:spcomm} and \eqref{e:refstat} the two eigenvalues of
$S_{\rm orb}$ on $C_W$ are $\pm n/2$, whence $K_{23}=n^2/4$.
The rotation $(e_1,e_3)\mapsto(e_3,-e_1)$ fixes $e_2$ and preserves
the constant bracket $[e_1,e_3]=n e_2$. The Koszul formula then gives
$K_{12}=K_{23}$. Since \({}^{(3)}R=-n^2/2\),
\[
 K_{13}={}^{(3)}R/2-K_{12}-K_{23}=-3n^2/4.
\]
These are Milnor's sectional curvatures for the Heisenberg group
\cite[Theorem~4.3 and Corollary~4.6]{milnor1976}.

\subsection{Covariant derivatives, time coordinates, and transported frames}\label{s:deriv}
The orbit projection illustrates how a covariant derivative acts on
the array \eqref{e:jets}. In the aligned frame it has constant entries,
\begin{equation}\label{e:proj}
 \Pi_{\mathbb T^2}=\operatorname{diag}(0,0,1,1).
\end{equation}
Hence its normalized derivative is the commutator
\begin{equation}\label{e:dproj}
 \mathscr D_a\Pi_{\mathbb T^2}=[\gamma_a,\Pi_{\mathbb T^2}].
\end{equation}
For a type $(p,\ell)$ tensor, differentiating the action
\eqref{e:oaction} at the identity gives the general component rule
\begin{equation}\label{e:covder}
 \mathscr D_a T=\widehat e_a T+
  (d\mathscr T_{p,\ell})_I(\gamma_a)T .
\end{equation}
The last term applies $\gamma_a$ to each upper index and
$-\gamma_a^T$ to each lower index, including earlier derivative indices.
To count the derivatives in this formula, set
$Y=e^{-\tau}\partial_x=\boldsymbol{\partial}_1/2$ and denote by
$J^mZ$ the ordered derivatives through order $m$ in
$\partial_\tau,\boldsymbol{\partial}_1$. To eliminate time derivatives,
use the state $U$ defined in \eqref{e:stateU}.
Indeed, \eqref{e:peq}--\eqref{e:qeq} give
\begin{equation}\label{e:syshyp}
 \begin{aligned}
  \partial_\tau U_1-YU_2&=U_3^2-U_4^2,&
  \partial_\tau U_2-YU_1&=-U_2,\\
  \partial_\tau U_3-YU_4&=-U_1U_3+U_2U_4,&
  \partial_\tau U_4-YU_3&=(U_1-1)U_4-U_2U_3 .
 \end{aligned}
\end{equation}
Write this system as \(U_\tau=A YU+F(U)\), where \(A\) exchanges
components \(1,2\) and \(3,4\), and \(F\) is the vector of polynomial
terms on the right of \eqref{e:syshyp}. Set
$\mathbf U_m=(U,YU,\ldots,Y^m U)$. Since $[\partial_\tau,Y]=-Y$,
\begin{equation}\label{e:transversejets}
 \partial_\tau(Y^bU)=A Y^{b+1}U+Y^bF(U)-bY^bU,\qquad b\ge0 .
\end{equation}
By the product rule $Y^b F(U)$ is a polynomial in $\mathbf U_b$.
Either basic derivative of $\mathbf U_b$ is therefore a polynomial in
$\mathbf U_{b+1}$. Applying the chain rule once per derivative expresses
every component of $J^mZ$ as a polynomial in $\mathbf U_m$.

By \eqref{e:comm}, \eqref{e:koszul} and \eqref{e:normk}, the
connection and $\mathsf K$ depend only on $U$, while the curvature
\eqref{e:normcur} uses one derivative. Each application of
\eqref{e:covder} increases the derivative order by at most one.
In the aligned frame we therefore have
\begin{equation}\label{e:jetdep}
  \begin{aligned}
    \mathscr D^j\mathsf K,\ \mathscr D^j\Pi_{\mathbb{T}^2}
&\quad\text{have components smooth in }\mathbf U_j,\\
    \mathscr D^j\mathsf C
&\quad\text{has components smooth in }\mathbf U_{j+1},
  \end{aligned}
  \qquad 0\le j\le q .
\end{equation}
The remaining entries of \eqref{e:jets} use at most $\mathbf U_1$
by \eqref{e:shear}, \eqref{e:spcur} and \eqref{e:weyl}.

In tube coordinates the frame derivatives \eqref{e:normder} acting
on Killing-invariant components are
\begin{equation}\label{e:hder}
 \widehat e_0=(2/\chi)\partial_t,\qquad
 \widehat e_1=(\chi_W^0e^{-t}/\chi)\partial_\xi .
\end{equation}
At each $\xi$ the common areal time is given by the inverse of
the central clock \eqref{e:sc}. Since $\chi\ge1/2$,
\begin{equation}\label{e:invtime}
 t_c'(r)=2/\chi(Z(\tau_c+t_c(r),X)),\qquad t_c(0)=0,\qquad
 |t_c(r)|\le4|r|.
\end{equation}
Let the orbit rotation in \eqref{e:fwrot} act on spatial components by
\begin{equation}\label{e:rotmat}
 \mathsf R(\theta)=1\oplus
 \begin{pmatrix}\cos\theta&-\sin\theta\\ \sin\theta&\cos\theta\end{pmatrix}.
\end{equation}
Write $\varphi_c,\bar\varphi_c$ for the two angles at the centers.
The rotation identifying the aligned triads there and the residual
angle at a general point are
\begin{align}
 O&=\mathsf R(\varphi_c-\bar\varphi_c),\label{e:ctrrot}\\
 \Delta\varphi(r,\xi)&=(\varphi(r,\xi)-\varphi_c)
                  -(\bar\varphi(r,\xi)-\bar\varphi_c).\label{e:relang}
\end{align}
Set $\widehat{\mathsf R}=1\oplus\mathsf R$. Differentiating
\eqref{e:oaction} along this rotation, each of the $d=p+\ell$ slots
contributes an operator of norm at most one, and therefore
\begin{equation}\label{e:rotbd}
 \|\widehat{\mathsf R}(\alpha)\cdot T
   -\widehat{\mathsf R}(\beta)\cdot T\|_E
 \le d\,|\alpha-\beta|\,\|T\|_E .
\end{equation}
\subsection{Geometric comparison from estimates on the reduced variables}
\label{s:compare}
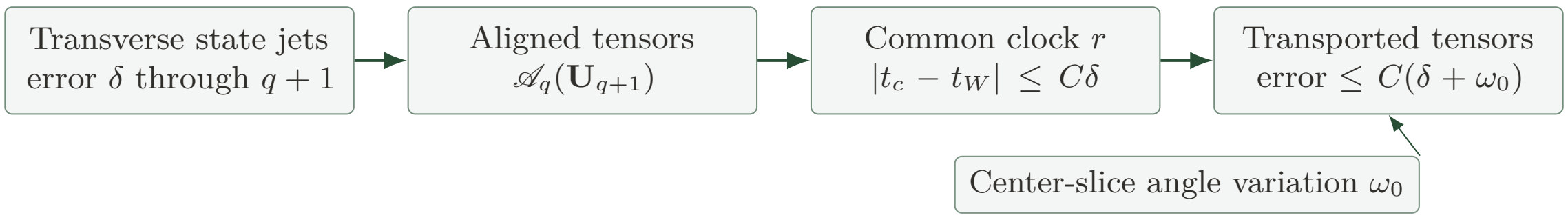
\begin{figure}[htbp]
\centering
\resizebox{.96\textwidth}{!}{%
\begin{tikzpicture}[color=figink,font=\small,>=Latex,every node/.style={text=figink}]

\tikzset{stage/.style={draw=figprimary!65,fill=figprimary!5,rounded corners=2pt,align=center,text width=3.25cm,minimum height=1.06cm,font=\footnotesize,inner sep=3pt}}
\node[stage] (a) at (0,0) {{Transverse state jets\\error $\delta$ through $q+1$}};
\node[stage] (b) at (4.0,0) {Aligned tensors\\{$\mathscr A_q(\mathbf U_{q+1})$}};
\node[stage] (c) at (8.0,0) {Common clock $r$\\$|t_c-t_W|\le C\delta$};
\node[stage] (d) at (12.0,0) {{Transported tensors\\error $\le C(\delta+\omega_0)$}};
\draw[->,figprimary,thick] (a.east)--(b.west);
\draw[->,figprimary,thick] (b.east)--(c.west);
\draw[->,figprimary,thick] (c.east)--(d.west);
\node[draw=figprimary!60,fill=figprimary!5,rounded corners=2pt,align=center,font=\footnotesize,inner sep=4pt] (rot) at (10.0,-1.23) {{Center-slice angle variation $\omega_0$}};
\draw[->,figprimary] (rot.north east)--(d.south);
\end{tikzpicture}}
\caption[Geometric comparison in transported frames]{For a smooth
Bianchi~II reference the tensor error is linear in the transverse
jet error $\delta$ and the variation $\omega_0$ of the relative angle
across the center slice.}\label{f:geom}
\end{figure}

We first compare the aligned tensors at equal areal time. To pass to
equal Hubble time we then vary only the time argument of the reference
solution. Thus the time regularity required in the estimate concerns
the reference alone (Figure~\ref{f:geom}).
Write $z(t,\xi)=Z(\tau_c+t,X+2e^{-\tau_c}\xi/\chi_W^0)$ on
$\mathcal R_{T,\rho}=[-T,T]\times[-\rho,\rho]$. For the transverse
derivatives set
\[
 J^m_\xi z=(\partial_\xi^b z)_{0\le b\le m},\qquad
 \|z\|_{m,\xi}=\max_{0\le b\le m}
 \sup_{\mathcal R_{T,\rho}}|\partial_\xi^b z|.
\]

\begin{proposition}[Quantitative comparison of normalized tensors]\label{t:compare}
Fix an integer $q\ge4$, $R_H,\rho>0$, $T>4R_H$ and a common
scale $\chi_W^0>0$. Let $g,\bar g$ be Gowdy solutions with
continuous marked frames obtained by \eqref{e:fwtrans}. Assume the
transverse jets $J_\xi^{q+1}z$ and $J_\xi^{q+1}\bar z$ are continuous on
$\mathcal R_{T,\rho}$, with both norms at most $B$. Put
$\delta_j=\|z-\bar z\|_{j,\xi}$ and $\delta=\delta_{q+1}$.
For the reference jet in \eqref{e:transversejets}, define the time
modulus of continuity
\[
 m_{\bar U}(h)=\sup_{\substack{|t-t'|\le h\\(t,\xi),(t',\xi)\in\mathcal R_{T,\rho}}}
 |\overline{\mathbf U}_{q+1}(t,\xi)-\overline{\mathbf U}_{q+1}(t',\xi)|.
\]
For the relative angle \eqref{e:relang} set
\begin{equation}\label{e:omegade}
 \omega=\sup_{|r|\le R_H,\ |\xi|\le\rho}|\Delta\varphi(r,\xi)|,
 \qquad \omega_0=\sup_{|\xi|\le\rho}|\Delta\varphi(0,\xi)|.
\end{equation}
Define the error in the transported frames by
\[
 \mathcal D_q=
 \sup_{|r|\le R_H,\ |\xi|\le\rho}
 |\mathfrak C_q(g)(r,\xi)-\widehat O\cdot\mathfrak C_q(\bar g)(r,\xi)|_E .
\]
With $C=C(q,T,\rho,\chi_W^0,B)$ we have
\[
 \mathcal D_q\le C\bigl(\delta+\omega_0+m_{\bar U}(2TB\delta_0)\bigr),
 \qquad \omega\le\omega_0+C\delta_0 .
\]
If also $J_\xi^{q+2}\bar z$ is continuous with norm at most $B$, then
\begin{equation}\label{e:tenerr}
 \mathcal D_q\le C(\delta+\omega_0).
\end{equation}
For $\bar g=\mathcal B_W$, $\mathcal D_q$ equals the center-fixed
distance in \eqref{e:dist}.
\end{proposition}

\begin{proof}
{By \eqref{e:jetdep} the aligned array is
$A_z=\mathscr A_q(\mathbf U_{q+1})$. At equal areal time the conversion
$Y^bU=((\chi_W^0/2)e^{-t})^b\partial_\xi^bU$ is the same for the two
jets. Smoothness of $\mathscr A_q$ on their common bounded jet ball gives}
{\begin{equation}\label{e:coeffbd}
 \begin{aligned}
 \|A_z-A_{\bar z}\|_\infty&\le C\delta,\qquad \|A_{\bar z}\|_\infty\le C,\\
 |A_{\bar z}(t,\xi)-A_{\bar z}(t',\xi)|_E
   &\le C m_{\bar U}(|t-t'|).
 \end{aligned}
\end{equation}}
Fix $(r,\xi)$ and put $t=s^{-1}(r)$,
$\bar t=\bar s^{-1}(r)$. Both clocks in \eqref{e:sc} have slope at
least $1/4$, so $|t|,|\bar t|\le4R_H<T$. Since
$|\chi(z)-\chi(\bar z)|\le B\delta_0$, integration gives
\begin{equation}\label{e:timeerr}
 |t-\bar t|\le4|\bar s(t)-s(t)|\le2TB\delta_0.
\end{equation}
Integrate \eqref{e:phitau} first on the common interval from $0$ to
$t$ and then along the reference from $t$ to $\bar t$. This yields
\[
 |\Delta\varphi(r,\xi)-\Delta\varphi(0,\xi)|
 \le \frac{\sqrt3}{2}\bigl(|t|\delta_0+B|t-\bar t|\bigr)
 \le C\delta_0.
\]
Taking the supremum gives the asserted bound on $\omega$.

Rotate both arrays into the candidate's aligned frame at the comparison
point. Each tensor has at most $q+4$ indices. By
\eqref{e:ctrrot}--\eqref{e:rotbd}, the residual rotation contributes
at most $(q+4)\|A_{\bar z}\|_\infty\omega$ to the error.
Insert $A_{\bar z}(t,\xi)$ between $A_z(t,\xi)$ and
$A_{\bar z}(\bar t,\xi)$. Equations~\eqref{e:coeffbd} and
\eqref{e:timeerr} bound the sum of the two differences by
$C(\delta+m_{\bar U}(2TB\delta_0))$. This gives the first estimate.
With one more continuous transverse derivative,
\eqref{e:transversejets} bounds $\partial_t\overline{\mathbf U}_{q+1}$.
The identity holds in distributions with a continuous right-hand side,
so $m_{\bar U}(h)\le Ch$ and \eqref{e:tenerr} follows.

For a reference in $C_tH_\xi^{q+2}$ the same argument gives a
H\"older modulus. For $V=Y^b\bar U$, $0\le b\le q+1$, the spatial
bound controls $V$ in $H^1$, and \eqref{e:transversejets} controls
$\partial_t V$ in $L^2$. For $f=V(t)-V(t')$ we obtain
\[
 \|f\|_\infty^2\le C_\rho\|f\|_{L^2}\|f\|_{H^1}
 \le C|t-t'|.
\]
Hence $m_{\bar U}(h)\le C\sqrt h$ on the fixed rectangle, with $C$
depending on the uniform $H^{q+2}$ bound.
\end{proof}

Mark all selected tubes of the level-$M$ solution on the slice
\begin{equation}\label{e:tauinit}
 \tau_F=c_{M,-}-R_*,\qquad R_*>T .
\end{equation}
For a selected curvature center $c$ the tube has spatial half-width
$\rho\ell_c$, with $\ell_c=2e^{-c}/\chi_W^0$. Since
$\chi_W^0\ge2/3$ and $c\ge c_{M,-}$, \eqref{e:centers} gives
\begin{equation}\label{e:ellrate}
 \frac{\ell_c}{X}\le\frac{3e^{-c_{M,-}}}{X}
 =O(X^{-\gamma}),\qquad \gamma=1-\frac{a_M}{w+M}>0 .
\end{equation}
For large $X$ the transport paths thus lie in \eqref{e:region},
where $|\partial_x Z_M|\le C/X$ by Proposition~\ref{t:primest}.
The reference angle vanishes, and the candidate angle starts at zero
on every normal at $\tau_F$. Subtracting \eqref{e:phitau} on two
normals gives
\begin{equation}\label{e:phixbd}
 \varphi_M(c,x)-\varphi_M(c,X)
 =-\frac{\sqrt3}{2}\int_{\tau_F}^c
  \big[(Z_M)_3(s,x)-(Z_M)_3(s,X)\big]\,ds .
\end{equation}
The mean value theorem bounds the integrand by $C|x-X|/X$.
For $|x-X|\le\rho\ell_c$, put $d=c-\tau_F\ge0$. Then
\begin{equation}\label{e:phidiff}
 \omega_0\le C(c-\tau_F)\rho\ell_c/X
 \le C\rho\,e^{-\tau_F}d e^{-d}/X
 \le C\rho\,e^{-\tau_F}/X .
\end{equation}
Since $e^{-\tau_F}=e^{R_*}e^{-c_{M,-}}$, \eqref{e:ellrate} yields,
for fixed $R_*$,
\begin{equation}\label{e:phibd}
 \max_c\omega_0\le C\rho X^{-\gamma}
\end{equation}
over all selected curvature tubes.

\begin{corollary}\label{t:geomwin}
Fix an odd integer $M\ge3$, an integer $q\ge4$, $\rho,L>0$ and
$0<\varepsilon<1$. The construction parameters can be chosen so that
$(P_M,Q_M,\lambda_M)$ undergoes at least $M+1$ geometric BKL bounces.
The selected tubes are disjoint and strictly ordered in Hubble time.
On each tube the eigenvalue triples of $\mathsf K$ on opposite Kasner
tails stay a positive distance apart under every permutation.
\end{corollary}

\begin{proof}
At every selected center $|W|=w\pm k$, where $M,k$ are odd
and $0<w-M<1$ by \eqref{e:wrange}. Hence $|W|\in(2j,2j+1)$
for some integer $j\ge0$. This excludes both $\sqrt5-1$ and
$\sqrt5+1$, so the minimum-eigenvalue gap $g_W$ in
\eqref{e:spectralgap} is positive. Set
$a_*=\min_W\{a_W,g_W/8\}>0$ over the $M+1$ references.
By \eqref{e:taildec}, the largest of their tail cutoffs gives a
common $S$ with
\begin{equation}\label{e:tailmax}
 \max_W\Theta_q(W,S)\le a_*/2 .
\end{equation}
Set $R_H=S+L$, choose $T>4R_H$ and $R_*>T$, and fix $\eta$ as in
\eqref{e:etabnd}. For each selected center $c$, denote its reference
parameter by $W_c$ and its transverse jet error by
\[
 \delta_c=\bigl\|Z_M(c+t,X+\ell_c\xi)-C_{W_c}(t)\bigr\|_{q+1,\xi}.
\]
By Proposition~\ref{t:windows} with $J=q+1$, $\max_c\delta_c\to0$.
Each reference is independent of $\xi$, so its transverse norm through
order $q+2$ equals its supremum norm. Taking the largest of the finitely
many constants in \eqref{e:tenerr} and using \eqref{e:phibd} gives
\[
 \max_c d^{\mathrm{CF}}_{q,R_H,\rho}((g,c,X),\mathcal B_{W_c})
 \le C\bigl(\max_c\delta_c+\rho X^{-\gamma}\bigr)\longrightarrow0 .
\]
Choose $X$ large enough that the maximum is below $a_*/2$ and the
gaps between successive selected centers exceed $8R_H$, using
\eqref{e:order}. All $M+1$ tubes satisfy Definition~\ref{t:bounce}.
On each tail, \eqref{e:tailmax} and the comparison bound place
$\mathsf K$ within $a_*$ of the identified Kasner tensor. Since
$\lambda_{\min}(A)=\min_{|v|=1}\langle Av,v\rangle$, the minimum
eigenvalues on opposite tails differ by more than
$g_W-2a_*\ge3g_W/4$. This bounds from below both the maximum difference
between the eigenvalue triples under every permutation and the
operator-norm difference under every orthogonal identification.
Finally \eqref{e:invtime} puts each tube in $|\tau-c|\le4R_H$.
The tubes are therefore disjoint and strictly ordered along the same
normal in increasing Hubble time.
\end{proof}

\section{Extension to a periodic Gowdy spacetime}\label{s:period}
A periodic extension must preserve both the momentum constraint and
the geometry on the selected tubes. We fit the initial interval of
dependence of the tubes inside a circle chart, then compose all the
Cauchy functions with one smooth map. This keeps the momentum density
an exact derivative. Finite propagation preserves the local solution
on the tubes, as in the periodic extension of a local spike by Rendall
and Weaver \cite[\S6, opening paragraph]{rendallweaver2001}.

\begin{lemma}\label{t:scale}
{Fix a real coordinate near
\(\theta_*\in\mathbb R/(2\pi\mathbb Z)\) and write
\(x_c=X+e^c(\theta-\theta_*)\). Given a local Gowdy solution, set
\begin{equation}\label{e:rescale}
 (P^{(c)},Q^{(c)},\lambda^{(c)})(\tau,\theta)
       =(P,Q,\lambda)(\tau-c,x_c)+(0,0,3c).
\end{equation}
These potentials give a local vacuum Gowdy solution isometric to the
original solution on lifts of the orbit coordinates.}
\end{lemma}
\begin{proof}
{The constraints \eqref{e:lamtau}--\eqref{e:lamx}
allow a free additive constant in $\lambda$. The choice $3c$ in
\eqref{e:rescale} gives an exact pullback by the local map
\[
 \Phi_c(\tau,\theta,y,z)
   =(\tau-c,x_c,e^{-c/2}y,e^{-c/2}z).
\]
Indeed, the transverse factor in \eqref{e:metric} has exponent
$(\lambda-3(\tau-c))/2=(\lambda^{(c)}-3\tau)/2$, with $\lambda$
evaluated at $(\tau-c,x_c)$, and
$e^{2(\tau-c)}dx_c^2=e^{2\tau}d\theta^2$.
In the orbit block the squared orbit forms acquire $e^{-c}$, and
$e^{-(\tau-c)}e^{-c}=e^{-\tau}$. Thus $\Phi_c^*g=g^{(c)}$.
The isometry preserves proper time, $H$ and all normalized tensors.
It takes each ordered Killing vector to a positive multiple of its
counterpart, so it preserves the marked frame and its transport.
Finally $x_c-X=e^c(\theta-\theta_*)$ and
$\ell_{\tau_c+c}=e^{-c}\ell_{\tau_c}$ preserve $\xi$ in
\eqref{e:xcoord}. Hence \eqref{e:dist} is unchanged.}
\end{proof}

To locate the interval of dependence, write \eqref{e:syshyp} as
$U_\tau=a(\tau)A U_x+F(U)$ with $a=e^{-\tau}$. The matrix $A$
interchanges components $1,2$ and $3,4$. Set
\[
 d_T(t)=\int_T^t a(s)\,ds,\qquad
 J(t)=[l+|d_T(t)|,r-|d_T(t)|].
\]
If two states agree on $[l,r]$ at $T$, they agree on $J(t)$ for as
long as it is nonempty, in either time direction.

Indeed, put $w=U-\widetilde U$ and $P_\sigma=(I+\sigma A)/2$ for
$\sigma=\pm1$. Through $x\in J(t)$ the characteristic of
$P_\sigma w$ has position
\[
 x(s)=x+\sigma\bigl(d_T(t)-d_T(s)\bigr).
\]
For $s$ between $T$ and $t$ the displacement is
$|d_T(t)|-|d_T(s)|$, so $x(s)\in J(s)$. Along this characteristic
\[
 \frac{d}{ds}P_\sigma w(s,x(s))
 =P_\sigma\bigl(F(U)-F(\widetilde U)\bigr)(s,x(s)).
\]
On a finite slab let $L_F$ be a Lipschitz constant for $F$ on a ball
containing both states. Since $w=P_+w+P_-w$ and $\|P_\sigma\|=1$,
integration and Gronwall's inequality on the interval $I_{T,t}$ with
endpoints $T,t$ give
\begin{equation}\label{e:coneflux}
 \begin{aligned}
 E(t)&=\max_{\sigma=\pm1}\sup_{x\in J(t)}|P_\sigma w(t,x)|,\\
 E(t)&\le E(T)+2 L_F\int_{I_{T,t}} E(s)\,ds
        \le e^{2L_F|t-T|}E(T).
 \end{aligned}
\end{equation}
For $C_tH^m_x$ solutions with $m\ge1$, the same integral formula
holds because in characteristic coordinates the distributional time
derivative equals the continuous source. Thus $E(T)=0$ gives $E(t)=0$.

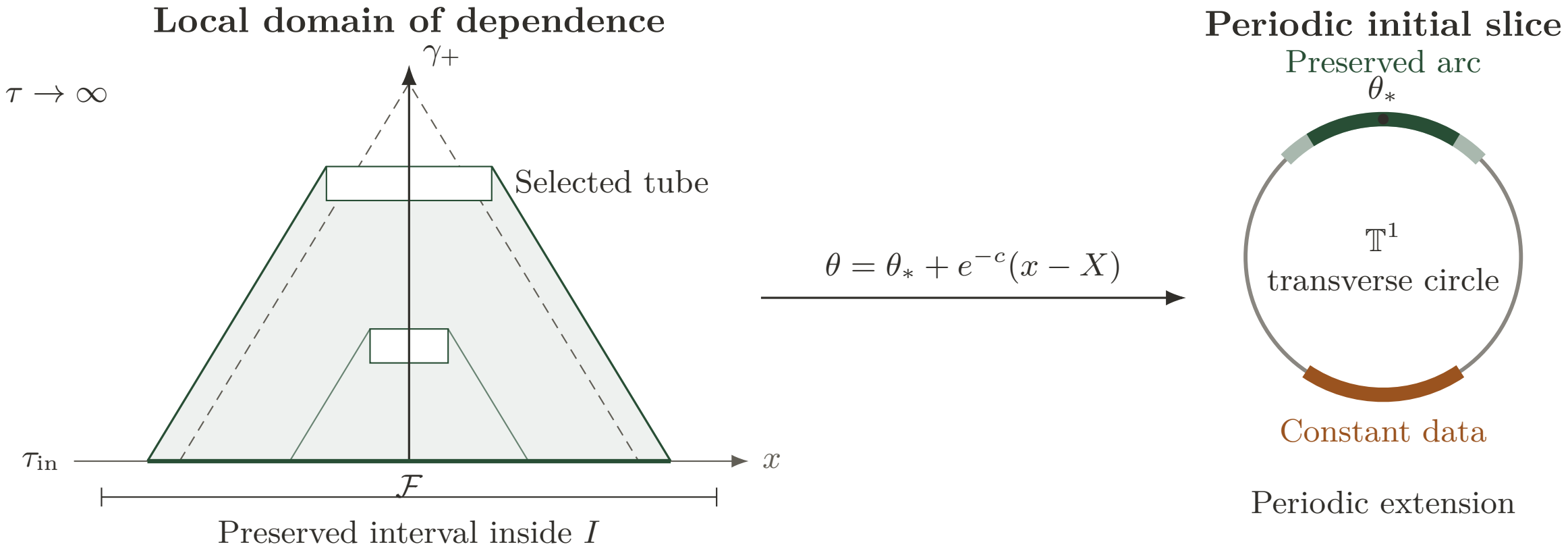
\begin{figure}[htbp]
\centering
\begin{tikzpicture}[color=figink,font=\small,>=Latex]
  \begin{scope}[x=2.25cm,y=3.7cm]
    \node[font=\small\bfseries] at (0,1.16) {Local domain of dependence};
    \fill[figprimary!8] (-1.14,0)--(-.36,.78)--(.36,.78)--(1.14,0)--cycle;
    \draw[figgray,densely dashed] (-1,0)--(0,1)--(1,0);
    \draw[figprimary,semithick] (-1.14,0)--(-.36,.78);
    \draw[figprimary,semithick] (1.14,0)--(.36,.78);
    \draw[figprimary!70,thin] (-.52,0)--(-.17,.35);
    \draw[figprimary!70,thin] (.52,0)--(.17,.35);
    \filldraw[draw=figprimary,fill=white] (-.17,.26) rectangle (.17,.35);
    \filldraw[draw=figprimary,fill=white] (-.36,.69) rectangle (.36,.78);
    \draw[figink,semithick,->] (0,0)--(0,1.05);
    \node[above right,font=\footnotesize] at (0,1.01) {$\gamma_+$};
    \node[font=\footnotesize,anchor=west] at (.40,.74) {Selected tube};
    \draw[->,figgray] (-1.46,0)--(1.48,0) node[right,font=\footnotesize] {$x$};
    \draw[figprimary,very thick] (-1.14,0)--(1.14,0);
    \draw[figink,thin] (-1.34,-.095)--(1.34,-.095);
    \draw[figink,thin] (-1.34,-.07)--(-1.34,-.12) (1.34,-.07)--(1.34,-.12);
    \node[below,font=\footnotesize] at (0,0) {$\mathcal F$};
    \node[below,font=\footnotesize] at (0,-.12) {Preserved interval inside $I$};
    \node[anchor=east,font=\footnotesize] at (-1.25,.97) {$\tau\to\infty$};
    \node[anchor=east,font=\footnotesize] at (-1.46,0) {$\tau_{\rm in}$};
  \end{scope}
  \begin{scope}[xshift=9.55cm]
    \node[font=\small\bfseries] at (0,4.29) {Periodic initial slice};
    \draw[figgray!75,line width=1.1pt] (0,2) circle (1.35cm);
    \draw[figprimary!40,line width=4pt] (0,2) ++(45:1.35) arc (45:135:1.35);
    \draw[figprimary,line width=4pt] (0,2) ++(58:1.35) arc (58:122:1.35);
    \draw[figaccent,line width=4pt] (0,2) ++(236:1.35) arc (236:304:1.35);
    \fill[figink] (0,3.35) circle (1.5pt);
    \node[above,font=\footnotesize] at (0,3.38) {$\theta_*$};
    \node[align=center,font=\footnotesize] at (0,2) {$\mathbb{T}^1$\\transverse circle};
    \node[text=figprimary,font=\footnotesize,align=center] at (0,3.92) {Preserved arc};
    \node[text=figaccent,font=\footnotesize,align=center] at (0,.30) {{Constant data}};
    \node[align=center,font=\footnotesize] at (0,-.40) {{Periodic extension}};
  \end{scope}
  \draw[->,figink,semithick] (3.45,1.6)--(7.62,1.6)
       node[midway,above,font=\footnotesize] {$\theta=\theta_*+e^{-c}(x-X)$};
\end{tikzpicture}
\caption[The initial footprint and its periodic extension]{{The
characteristics are straight in the coordinate $d(\tau)$. The data agree
with the local solution near $\mathcal F$ and are constant outside the
support of the cutoff.}}\label{fig:periodic-footprint}

\end{figure}

Take $\tau_{\rm in}=\tau_F$ from \eqref{e:tauinit}. The data that
determine a point $(\tau,x)$ with $\tau\ge\tau_{\rm in}$ lie on the
interval \cite[\S2]{rendall2012}
\begin{equation}\label{e:depint}
 I_{\rm in}(\tau,x)=[x-d(\tau),x+d(\tau)],\qquad
 d(\tau)=e^{-\tau_{\rm in}}-e^{-\tau}.
\end{equation}
Let $K\subset\{\tau>\tau_{\rm in}\}$ be a compact set containing
the projections of the selected closed tubes and any additional
comparison rectangles. We also want agreement along
$\gamma_+=\{(\tau,X):\tau\ge\tau_{\rm in}\}$. The union of the
initial intervals in \eqref{e:depint} has closed footprint
\begin{equation}\label{e:footset}
 \mathcal F=\overline{\bigcup_{(\tau,x)\in K\cup\gamma_+} I_{\rm in}(\tau,x)},
 \qquad
 \sup_{z\in\mathcal F}|z-X|
   =\sup_{(\tau,x)\in K\cup\gamma_+}\bigl(|x-X|+d(\tau)\bigr).
\end{equation}
The radius is finite because $K$ is compact and
$d(\tau)\le e^{-\tau_{\rm in}}$. Along $\gamma_+$ the intervals
increase to the entire closed interval of radius $e^{-\tau_{\rm in}}$
after taking the closure. Thus agreement on a neighborhood of
$\mathcal F$ gives agreement on nearby normals for all future times
(Figure~\ref{fig:periodic-footprint}).

\begin{proposition}\label{t:extend}
{Let the smooth local solution be defined on the future domain of
dependence of an initial interval \(I\) with \(\mathcal F\Subset I\).
Suppose the rescaled interval hull of \(\mathcal F\) is compactly contained
in a proper coordinate arc, as holds for every sufficiently large \(c\).
Then there are smooth vacuum Gowdy data on
the torus at \(\tau=\tau_{\rm in}+c\) whose maximal globally hyperbolic
development agrees with \eqref{e:rescale} near the rescaled \(K\) and on
\([\tau_{\rm in}+c,\infty)\times I_*\) for some open arc
\(I_*\ni\theta_*\). The transported frame components agree there.\par}
\end{proposition}
\begin{proof}
Choose a lifted interval $J$ containing the rescaled footprint
compactly, with $\overline J$ inside both the local data interval and
the circle chart. Take $0\le\zeta\le1$ in $C_c^\infty(J)$ equal to
one near the footprint. The map
\[
 \psi(\theta)=\theta_*+\zeta(\theta)(\theta-\theta_*)
\]
extends by $\theta_*$ to a smooth map from the circle into $J$.
At $\theta$ assign to $(P,Q,V_P,V_Q,\lambda)$ their local values
at $\psi(\theta)$. Each term in the momentum density contains one
spatial derivative, so \eqref{e:lamx} and the chain rule give
\[
 -2\mathcal M_{\rm per}=-2(\mathcal M_{\rm loc}\circ\psi)\psi'
       =\partial_\theta(\lambda_{\rm loc}\circ\psi).
\]
The period vanishes and is conserved \cite[\S1.2, after (5)]{ringstrom2009}.
Determine $\lambda_\tau$ from \eqref{e:lamtau} for the extended
data. All initial metric coefficients and their normal derivatives
agree with the local ones near the footprint.

Moncrief's theorem gives the full areal range $0<e^{-\tau}<\infty$
of the maximal globally hyperbolic development (MGHD) for these
smooth constant-area toroidal data \cite{moncrief1981}, as discussed in \cite[\S3.2]{ringstrom2010}.
The development is unique up to isometry
\cite{choquetbruhatgeroch1969}, see also \cite[Theorem~2.8]{sbierski2015}.

Apply \eqref{e:coneflux} to the initial intervals in \eqref{e:footset}.
The reduced states agree near the rescaled $K$. Along any one normal
these intervals are nested, so agreement extends back to the marking
slice. Integrating $P_\tau=U_1$, $Q_\tau=e^{-P}U_3$ and
\eqref{e:lamtau} from the common initial values gives equality of the
metric potentials. Equation~\eqref{e:fwtrans} then gives equality of
the transported frames.

The initial agreement set contains the closed interval of radius
$e^{-(\tau_{\rm in}+c)}$ about $\theta_*$ in its interior. Choose the arc $I_*$
so small that it contains $\theta_*$ and every interval of this radius
centered in $I_*$ lies in the agreement set. By \eqref{e:depint} this
gives agreement for all $\tau\ge\tau_{\rm in}+c$ on $I_*$.
\end{proof}

\section{The Kasner end of the seed}\label{s:asympt}
The limit $X\to\infty$ separates the transition windows in a family
of solutions. To identify the singularity we now fix a member of
this family, including $M$ and $X$, and let $\tau\to\infty$ along the
selected normal.

\subsection{Asymptotics of the recursive potentials}\label{s:kasner}
The factor $e^{-2\tau}$ in \eqref{e:qtrec} makes the time derivative
of each primitive integrable once the earlier primitives and their
spatial derivatives are bounded. The slowest decay then comes from
$f_M$, with rate $\alpha=w-M$. The corresponding Kasner velocity is
$v=1-\alpha\in[\kappa,1-\kappa]$ by \eqref{e:wrange}.

\begin{lemma}\label{t:asympt}
Let \(I_0\Subset(X/2,2X)\) be a compact interval with \(X\) in its interior. For
\(1\le j\le M\), there are smooth functions \(q_{j,\infty}(x)\) such that
  \begin{equation}\label{e:primlim}
    q_j=q_{j,\infty}+O(e^{-2\tau}),\qquad
    f_j=O(e^{-(w-j)\tau}),\qquad R_j=1+O(e^{-2(w-j)\tau}).
  \end{equation}
The final solution satisfies
  \begin{equation}\label{e:asytail}
    \begin{aligned}
      P_M&=v\tau-\log Q_*+O(e^{-2\alpha\tau}),\qquad
      Q_M=Q_{M,\infty}(x)+O(e^{-2\tau}),\\
      \lambda_M&=-v^2\tau+\lambda_\infty+O(e^{-2\alpha\tau}),
    \end{aligned}
  \end{equation}
where \(Q_{M,\infty}\) is smooth and \(\lambda_\infty\) is constant. The remainder bounds
hold uniformly on \(I_0\) and continue to hold after any number of mixed \(\tau\) and \(x\)
derivatives.
\end{lemma}
\begin{proof}
Start with $q_1=wx$ and $R_0=1$. Given $q_j,R_{j-1}$, compute
$f_j,R_j$ and then integrate the equation for $q_{j+1}$. At the last
step this gives $Q_M=2Q_*q_{M+1}$. We estimate each term on $I_0$
with any fixed number of mixed derivatives. Since
$h_{\rm s}=2e^{-w\tau}/(1+e^{-2w\tau})$,
\[
 f_j=\frac{2q_j e^{-(w-j)\tau}}{(1+e^{-2w\tau})R_{j-1}},
 \qquad R_j=R_{j-1}(1+f_j^2).
\]
A bounded $q_j$ and the previous estimate on $R_{j-1}$ give
$f_j=O(e^{-(w-j)\tau})$ and $R_j-1=O(e^{-2(w-j)\tau})$.
In \eqref{e:qtrec} for $q_{j+1}$ the bracket now involves only
$f_j$, $(q_j)_x$, $q_j$ and $(P_{j-1})_x=-\partial_x\log R_{j-1}$,
all bounded with their derivatives. Hence $(q_{j+1})_\tau=O(e^{-2\tau})$.
In each $C^k(I_0)$ the tail integral is at most
$C_k\int_\tau^\infty e^{-2s}\,ds=(C_k/2)e^{-2\tau}$, giving
a smooth spatial limit for $q_{j+1}$ and the bound needed to continue.
Time derivatives follow directly from the same equation. Finally
\eqref{e:prec} gives
\[
 P_M=(M+1-w)\tau-\log Q_* -\log(1+e^{-2w\tau})-\log R_M .
\]
Both logarithms are $O(e^{-2\alpha\tau})$.

To recover $\lambda_M$, put $v_j=j+1-w$. Since
$1+v_j^2-v_{j-1}^2=2v_j$, the constraint identity
\eqref{e:lambdaiterate} gives
\[
 (\lambda_j+v_j^2\tau)-(\lambda_{j-1}+v_{j-1}^2\tau)
 =-2(P_j-v_j\tau)+\mathrm{const}.
\]
Summing over $1\le j\le M$ and substituting \eqref{e:seedlam}
and \eqref{e:prec} yields
\[
 \lambda_M+v^2\tau=C+2(M+1)\log(1+e^{-2w\tau})
                         +2\sum_{j=1}^M\log R_j .
\]
Here $C$ is independent of $x$ and $\tau$. For $M=1$ the identity
agrees with Lim's first transform up to the additive constant
\cite[Eq.~(35)]{lim2008}. Since $w-j\ge\alpha$, \eqref{e:primlim}
bounds the logarithms and their derivatives by $O(e^{-2\alpha\tau})$.
This proves \eqref{e:asytail}.
\end{proof}

\subsection{Proper time and curvature at the Kasner end}\label{s:proof}
Write $K(V)=(-V/\sqrt3,0,0,0)$ and $Y=e^{-\tau}\partial_x$.
Suppose $Z\to K(V)$ and $YZ\to0$ along a fixed normal. The decay of
the lapse determines the remaining proper time. By \eqref{e:clock}, $-\partial_\tau\mathcal L=\tfrac32\chi\mathcal L$,
where $\chi\ge1/2$. The lapse thus decays at least as
$e^{-3\tau/4}$, and the remaining proper time
$u(\tau)=\int_\tau^\infty\mathcal L(s)\,ds$ is finite. Integrating
the same identity once and using $H=\chi/(2\mathcal L)$ gives
\[
 3Hu=\frac{\chi(\tau)\int_\tau^\infty\mathcal L(s)\,ds}
             {\int_\tau^\infty\chi(s)\mathcal L(s)\,ds}
 \longrightarrow 1 .
\]
Indeed the lapse-weighted average of $\chi$ on $[\tau,\infty)$
tends to the same positive limit $(V^2+3)/6$ as $\chi(\tau)$.
The convergence is uniform wherever the state convergence is uniform.

For \(0<V<1\), the potential estimates we use are
\begin{equation}\label{e:terminalinput}
 \begin{aligned}
 P&=V\tau+P_\infty+O(e^{-\delta\tau}),&
 \lambda&=-V^2\tau+\lambda_\infty+O(e^{-\delta\tau}),\\[-2pt]
 e^P(Q-Q_\infty)&=O(e^{-\delta\tau}),& &\delta>0 .
 \end{aligned}
\end{equation}
A sufficient condition for \eqref{e:terminalinput} is
\[
 |P_\tau-V|+|\mathcal E-V^2|+|e^P Q_\tau|\le C e^{-\delta\tau}.
\]
Indeed, integrating the first two terms, with
$\lambda_\tau=-\mathcal E$, gives $P_\infty$ and $\lambda_\infty$.
For the mixed term choose $\tau$ so large that $P_\tau\ge V/2$
thereafter. Then $Q_\tau=e^{-P}(e^P Q_\tau)$ is integrable and
\[
 e^{P(\tau)}|Q(\tau)-Q_\infty|
 \le C\int_\tau^\infty e^{-(V/2)(s-\tau)}e^{-\delta s}\,ds
 =\frac{C}{V/2+\delta}\,e^{-\delta\tau}.
\]
The estimates hold uniformly on an arc if the input bounds are uniform
and $V$ stays in a compact subinterval of $(0,1)$.

{Freeze $V,P_\infty,Q_\infty,\lambda_\infty$ at the chosen normal.
They specify an exact Kasner comparison metric as in \eqref{e:kasnerpowers},
with $P_{\rm K}=V\tau+P_\infty$, $Q_{\rm K}=Q_\infty$ and
$\lambda_{\rm K}=-V^2\tau+\lambda_\infty$. Put $d=V^2+3$ and
$A=e^{\lambda_\infty/4}$. The lapse of this Kasner metric is
$\mathcal L_{\rm K}=Ae^{-d\tau/4}$. Equation~\eqref{e:terminalinput}
gives $\mathcal L/\mathcal L_{\rm K}=1+O(e^{-\delta\tau})$.
Integrating the leading exponential and bounding its error by
$C\int_\tau^\infty e^{-(d/4+\delta)s}\,ds$ gives}
{\begin{equation}\label{e:propert}
 u=u_{\rm K}(1+O(e^{-\delta\tau})),\qquad
 u_{\rm K}=\frac{4A}{d}e^{-d\tau/4}.
\end{equation}}

{Use the fixed spatial coframe $dx,\,dy+Q_\infty dz,\,dz$.
In the exact Kasner metric its three scale factors are $b_i u_{\rm K}^{p_i}$
for constants $b_i>0$ and the exponents $p_i=p_i(V)$ of
\eqref{e:kasnerpowers}. At the same $\tau$ the corresponding diagonal
factors for $g$ differ by the ratios
$\mathcal L/\mathcal L_{\rm K}$ and $e^{\pm(P-P_{\rm K})/2}$.
Each ratio is $1+O(e^{-\delta\tau})$. In the orbit block the off-diagonal
term in the scaled one-form is $e^P(Q-Q_\infty)=O(e^{-\delta\tau})$
by \eqref{e:terminalinput}. Thus in the coframe scaled by
$b_i u^{p_i}$ the spatial metric has matrix $I+O(e^{-\delta\tau})$
by \eqref{e:propert}.}

The limits $Z\to K(V)$ and $YZ\to0$ give convergence of the normalized
curvature to its Kasner value by \eqref{e:jetdep}. In a Kasner frame
the independent time--space components have
magnitudes \(|p_i(p_i-1)|/u^2\), \(1\le i\le3\), and the spatial
components have magnitudes \(|p_i p_j|/u^2\), \(i<j\).
Each independent component occurs four times in the contraction.
By the Kasner relations,
\[
 \sum_{i<j}p_ip_j=0,\qquad
 p_i(p_i-1)=-p_i(p_j+p_k)=p_jp_k
\]
for distinct $i,j,k$. Squaring the first identity gives
\[
 \sum_{i<j}(p_ip_j)^2=-2p_1p_2p_3(p_1+p_2+p_3)=-2p_1p_2p_3 .
\]
The time--space and spatial contributions are therefore equal.
Converting the normalized curvature to proper-time units with
$Hu\to1/3$ gives
\begin{equation}\label{e:kretsch}
 \lim_{\tau\to\infty}u^4 R_{abcd}R^{abcd}
 =8\sum_{i<j}(p_i p_j)^2=-16p_1p_2p_3
 =\frac{64(1-V^2)^2}{(V^2+3)^3}>0 .
\end{equation}
For example, $V=1/2$ gives $(p_1,p_2,p_3)=(-3,4,12)/13$ and
$-16p_1p_2p_3=2304/2197$.
Chru\'sciel derived the leading Kasner curvature term using a cone
integrability condition \cite[\S\S3.4--3.5, Prop.~3.4.1 and proof of
Thm.~3.5.1]{chrusciel1991}. The same function of $V$ appears in
Rendall and Weaver's true-spike calculation
\cite[\S3, final curvature calculation]{rendallweaver2001}.

For the smooth seed, Lemma~\ref{t:asympt} gives
\eqref{e:terminalinput} with $V=v$ and $\delta=2\alpha$. Indeed,
$e^{P_M}(Q_M-Q_{M,\infty})=O(e^{-(2-v)\tau})$ and
$2-v=1+\alpha>2\alpha$. The slowest decaying component in
\eqref{e:state} is $e^{P_M-\tau}(Q_M)_x=O(e^{-\alpha\tau})$,
also after spatial differentiation. Thus $Z_M\to K(v)$ and $YZ_M\to0$
on compact subintervals of $(X/2,2X)$.

\begin{proof}[Proof of Theorem~\ref{t:main}]
Choose an odd \(M\ge\max\{3,N-1\}\), and use
Corollary~\ref{t:geomwin} to obtain \(M+1\) curvature tubes on
\(x=X\). Select \(N\) of them in increasing order. All are marked on
the slice \(\tau_F\) of \eqref{e:tauinit}. Their largest spatial
half-width is at most \(3\rho e^{-c_{M,-}}\), by
\eqref{e:ellrate}. The characteristic displacement back to
\(\tau_F\) is at most \(e^{-\tau_F}\), by \eqref{e:depint}. Thus
the radius of the footprint in \eqref{e:footset}, including the
entire future central normal, is at most
\[
  3\rho e^{-c_{M,-}}+e^{-\tau_F}
     =(3\rho e^{-R_*}+1)e^{-\tau_F}=o(X)
\]
by \eqref{e:scales}. For large \(X\) its closure consequently lies
in \((X/2,3X/2)\), where the local data are defined.

With this \(X\) fixed, choose the shift \(c\) in
Lemma~\ref{t:scale} so large that the rescaled footprint fits inside
a circle chart and \(\tau_F+c>T_0\). Proposition~\ref{t:extend}
gives smooth constrained toroidal data \(D_N\) whose maximal globally
hyperbolic development agrees with the marked local solution on
the selected tubes and along the entire future central normal
\(\gamma_N\). The rescaling preserves the Hubble clock and the
comparison tensors. The disjointness, ordering and spectral gap
therefore follow from Corollary~\ref{t:geomwin}, proving (i) and
(ii).

Along \(\gamma_N\) the terminal velocity is
\(v=M+1-w\in[\kappa,1-\kappa]\) by \eqref{e:wrange}.
Equations~\eqref{e:terminalinput} and~\eqref{e:propert}
give the Kasner asymptotics and finite remaining proper time. By
\eqref{e:kretsch}, \(u^4R_{abcd}R^{abcd}\) tends to a strictly
positive constant, hence \(R_{abcd}R^{abcd}\to+\infty\).
The part of \(\gamma_N\) between the first center and any later
regular slice has finite proper time by smoothness. This proves (iii).
\end{proof}

\section{Stability of the finite chain}\label{s:stabil}
The proof of Theorem~\ref{t:stable} has two time scales. On a finite
interval, continuous dependence preserves the strict comparisons in
Corollary~\ref{t:geomwin}. To follow the solution all the way to the
singularity, we extend the data on a late slice $T$ where the state
is close to a low-velocity Kasner state on the entire circle. The
decay estimate starting at $T$ will also rule out further centers.

\subsection{Periodic data near the terminal Kasner state}
\label{s:late-extension}
Fix a marking slice $\tau_b$ independently of the depth of the chain.
The shift $c=\tau_b-\tau_F$ in Lemma~\ref{t:scale} sends the local
marking slice to $\tau_b$. Write $I_r=\{|\theta-\theta_*|<r\}$ in
the lifted angle. On $\overline I_r$, $0<r\le\pi$, the unshifted
profile is evaluated at $x/X=1+\mu_X(\theta-\theta_*)$, where
\begin{equation}\label{e:lastslice}
 \mu_X=\frac{e^c}{X}=e^{\tau_b}\frac{e^{-\tau_F}}{X}\longrightarrow0,
 \qquad T=c+c_{M,+}+B,\qquad \alpha=w-M .
\end{equation}
Here $T$ lies $B$ units of areal time beyond the last curvature
center. Fix $B>0$ and $R_*>B$ before letting $X$ tend to infinity,
so that \eqref{e:scales} and \eqref{e:tauinit} give $\mu_X\to0$.
The shift preserves $U$ because
$e^{-\tau}\partial_\theta=e^{-(\tau-c)}\partial_x$ on the pulled-back
potentials. For odd $M\ge3$ the last window has zero transverse phase
by Proposition~\ref{t:windows}. Each angular derivative gains a factor
$\mu_X$, so $U(T)$ converges in $C^m(\overline I_r)$ to the constant
state corresponding to $C_{-\alpha}(B)$. By \eqref{e:corbit}, the
$\ell^1$ distance of this limit from $U^*=(1-\alpha,0,0,0)$ is
\[
 \alpha\bigl(1-\tanh(\alpha B)+\operatorname{sech}(\alpha B)\bigr)
 \le 4\alpha e^{-\alpha B}.
\]

On the slice $T$, compose the four Cauchy functions and $\lambda$
with a fixed smooth map $\psi$ as in Proposition~\ref{t:extend}.
Choose $\psi$ with image in $\overline I_r$ and equal to the identity
on $I_\ell$, where $e^{-\tau_b}<\ell<r$. The chain rule gives zero
momentum period and multiplies the two angular derivatives in $U$ by
$\psi'$. Thus
\[
 \begin{aligned}
 U_{\rm per}(T)&=(U_1\circ\psi,\ \psi'(U_2\circ\psi),\
                    U_3\circ\psi,\ \psi'(U_4\circ\psi)),\\
 \limsup_{X\to\infty}\|U_{\rm per}(T)-U^*\|_{H^m(\mathbb T^1)}
   &\le 4C_{m,\psi}\alpha e^{-\alpha B}.
 \end{aligned}
\]
Indeed, the second and fourth components of $U^*$ vanish, so the
product rule bounds the extension norm by
$C_{m,\psi}\|U(T)-U^*\|_{C^m(\overline I_r)}$. The constant is
independent of $B$, $X$ and $T$. To reach a prescribed radius around
$U^*$, first choose $B$ and then take $X$ sufficiently large.

{Put $I=I_{\ell-e^{-\tau_b}}$. The angular displacement of a
characteristic from any $\tau\ge\tau_b$ to the extension slice $T$
is $|e^{-\tau}-e^{-T}|\le e^{-\tau_b}$. Its whole base at $T$
lies in $I_\ell$ for every $\theta\in I$. Equation~\eqref{e:coneflux}
gives equality of the periodic and local states there, on either
side of $T$. Integration from $T$ gives the common potentials, and
transport from $\tau_b$ gives the common marked frames on
$[\tau_b,\infty)\times I$. For the local open-set theorem use
$r=1/2$, $\ell=3/8$ and $e^{-\tau_b}<1/8$, so that
$I_{1/4}\subset I$ (Figure~\ref{f:causal}). A causal curve with
endpoint in $I_{1/8}$ stays in $I_{1/4}$ after $\tau_b$, since its
remaining angular travel is at most \(e^{-\tau}\).}

We next compare the state on this arc with its value on the central
normal. For $\tau_b\le\tau\le T$ and $\theta\in I$,
\[
 \partial_\theta=\mu_X(X/x)\mathscr E_x .
\]
The corresponding unshifted points lie in \eqref{e:region}.
Proposition~\ref{t:primest} bounds the state and its Euler derivative
there. Equation~\eqref{e:prec} and the bounds for $\log D_i$ give
$|\mathscr E_x P|\le C$. Hence
\begin{equation}\label{e:seedangular}
 \sup_{\substack{\tau_b\le\tau\le T\\\theta\in I}}
 \bigl(|U(\tau,\theta)-U(\tau,\theta_*)|
              +|\partial_\theta U|+|P_\theta|\bigr)\le C\mu_X .
\end{equation}
The first term follows by integration in $\theta$. Here $C$ depends
on the fixed window parameters and $R_*$ and is uniform for large $X$.

{The same derivative bound controls frame transport from
$\tau_b$. At a center $t_j$ the tube has angular half-width
at most $3\rho e^{-t_j}$. If its transverse base lies in $I$,
subtract the angle integrals on two normals as in \eqref{e:phixbd}.
For $h=t_j-\tau_b\ge0$ their variation from transport is bounded by
\[
 C\rho\mu_X h e^{-t_j}\le C\rho\mu_X e^{-\tau_b},
\]
since $h e^{-h}\le1$. If the marking predates $\tau_b$, the variation
already present at $\tau_b$ is added to this bound.}

\subsection{Persistence on a common open arc}\label{s:stability-proof}
The finite-time estimates below control the tensors and the transported
frames on every selected tube. For $\tau\ge T$, the sign of the
transverse component of the second fundamental form will exclude every
possible bounce center, independently of the reference parameter.
\begingroup
\begin{proof}[Proof of Theorem~\ref{t:stable}]
{Fix $\tau_b>\max\{\tau_0,T_0\}$ with $e^{-\tau_b}<1/8$,
independently of $N$. Choose odd $M\ge\max\{3,N-1\}$ and select
$N$ of the $M+1$ curvature windows in Corollary~\ref{t:geomwin}.
Their \(W_j\) are fixed before \(X\).
Choose $A>1$ so the reference pairs at $\sigma=\pm A$ are within
$\epsilon_{\rm L}/3$ in $\ell^1$ of $(1\mp|W_j|,0)$.
Choose the geometric radius $\rho_*=\rho+1$ and $S$ as in
\eqref{e:tailmax}, then take $T_{\rm r}>\max\{A,4(S+L)\}+1$.
In \eqref{e:lastslice} take $B>T_{\rm r}$ large enough that
$4C_{m,\psi}\alpha e^{-\alpha B}<\epsilon_*/2$, where
$\epsilon_*=\epsilon_*(m,\kappa)$ is the radius chosen after \eqref{e:stabeng}.
Then choose $R_*>B$ with $3\rho_*e^{-R_*}<1$, fix the remaining
seed parameters, and increase $X$. The periodic state at $T$ lies
strictly inside the stated ball.}

{Every enlarged rectangle is between $\tau_b$ and $T$.
Its angular half-width is at most
\[
 3\rho_*e^{-(c+c_{M,-})}=3\rho_*e^{-(\tau_b+R_*)}<1/8 .
\]
Thus the rectangles and the normals used to transport their frames
lie in the region of agreement constructed in
\S\ref{s:late-extension}. The periodic seed inherits the $C^1$
estimates of Proposition~\ref{t:windows} and the strictly ordered tubes
of Corollary~\ref{t:geomwin}. Evolve to $\tau_0$ to obtain $D_N$.
When varying the data we keep the marking slice, reference parameters,
widths and shifted centers $\tau_j$ fixed.}

\smallskip\noindent\textit{Step 1. Finite-time dependence and the selected tubes.}
For the state \(U\) of \eqref{e:stateU}, the evolution on the circle
is \eqref{e:syshyp} with \(Y=e^{-\tau}\partial_\theta\).
The orthonormal target frame for wave maps
\cite{christodouloutahvildarzadeh1993} gives the first-order Gowdy
system of Chae and Chru\'sciel \cite[\S5, equations (5.1)--(5.2)]{chaechrusciel2004}.
In their notation $t=-e^{-\tau}$ and $U=(-t)(f_1,g_1,f_2,g_2)$.
{Write \eqref{e:syshyp} as $U_\tau=e^{-\tau}A U_\theta+F(U)$,
where $A(U_1,U_2,U_3,U_4)=(U_2,U_1,U_4,U_3)$. For $\sigma=\pm1$ put
$Y_\sigma=(g_\sigma,h_\sigma)=(U_1+\sigma U_2,U_3+\sigma U_4)$ and
$D_\sigma=\partial_\tau-\sigma e^{-\tau}\partial_\theta$.
In these components the principal evolution is translation on the circle,
an isometry on $H^m$. Since $F$ is a polynomial and $H^m$ is an algebra
for $m\ge1$, Picard iteration gives a unique solution in
$C(H^m)\cap C^1(H^{m-1})$ as long as its $H^m$ norm stays bounded.

{To control the solution in both time directions, use
\eqref{e:syshyp} to compute
\[
 D_\sigma Y_\sigma=h_{-\sigma}(h_\sigma,-g_\sigma)
             +\tfrac12(Y_{-\sigma}-Y_\sigma).
\]
The first term is perpendicular to $Y_\sigma$, as in
\eqref{e:nullbalance}. Fix a slice $T$ and set
$W_\sigma(t)=e^{(t-T)/2}Y_\sigma(t)$ to cancel the diagonal damping.
Along a $\sigma$-characteristic, the only term that can change
$|W_\sigma|$ is $W_{-\sigma}/2$. Indeed, taking the inner product with
$W_\sigma/(|W_\sigma|^2+\varepsilon^2)^{1/2}$ bounds the absolute
derivative of the regularized norm by $|W_{-\sigma}|/2$.
Integrate between $T$ and $t$, let $\varepsilon\downarrow0$, and take
the maximum over characteristics. For $M(t)=\max_{\sigma,\theta}
|W_\sigma(t,\theta)|$ and $I$ the interval with endpoints $T,t$, this gives
\[
 M(t)\le M(T)+\tfrac12\int_I M(s)\,ds
      \le e^{|t-T|/2}M(T),
\]
where the last bound follows from Gronwall in the direction from $T$
to $t$. Undoing the exponential weight, we find that
$B_{\max}(t)=\max_{\sigma,\theta}|Y_\sigma(t,\theta)|^2$ satisfies
\[
 B_{\max}(t)\le B_{\max}(T)\quad(t\ge T),\qquad
 B_{\max}(t)\le e^{2(T-t)}B_{\max}(T)\quad(t\le T).
\]
Because $|U|^2=(|Y_+|^2+|Y_-|^2)/2$, this bounds the coefficient in
the Sobolev estimate below.}
For $m\ge1$ the source is continuous in $(t,\theta)$ by Sobolev
embedding. The integral equation therefore holds on every
characteristic of the $C(H^m)$ solution.
For the interval $I$ with endpoints $T$ and $t$, the translation
formula gives
\[
 \|U(t)\|_{H^m}\le\|U(T)\|_{H^m}
  +C_m\int_I(1+\|U(s)\|_\infty)\|U(s)\|_{H^m}\,ds .
\]
The characteristic projections are orthogonal, translations are
isometries, and the tame product inequality bounds $\|F(U)\|_{H^m}$
by the integrand times $C_m$. The bound on $B_{\max}$ and Gronwall's
inequality give a uniform $H^m$ bound on each finite slab for bounded
initial data. This proves global areal existence and persistence of
smoothness. Since $F$ is Lipschitz on the resulting Sobolev ball, the
same integral formula applied to the difference of two solutions gives
\[
 \sup_I\|U^A-U^B\|_{H^m}\le C_I\|U^A(T)-U^B(T)\|_{H^m}.
\]}

{To recover the potentials from $D\in\mathcal X^m$, first integrate
$P_\tau=U_1$ from $P_D$. The second row
of \eqref{e:syshyp} gives $\partial_\tau(e^\tau U_2)=\partial_\theta U_1$,
so the initial identity $P_\theta=e^\tau U_2$ persists. Next integrate
$Q_\tau=e^{-P}U_3$ from $Q_D$. Using the recovered $P_\theta$, the
fourth row gives}
{\[
 \partial_\tau(e^{\tau-P}U_4)
 =e^{-P}\partial_\theta U_3-e^{\tau-P}U_2U_3
 =\partial_\theta(e^{-P}U_3).
\]
Thus $Q_\theta=e^{\tau-P}U_4$ persists as well. These identities
hold distributionally at the stated regularity. The two time integrals
control $P,Q$ in $C(H^m)$, and their spatial identities supply the
extra derivative. The first and third rows of \eqref{e:syshyp} then
give the Gowdy equations. Since initialization $D\mapsto U$,
Sobolev products and smooth composition are locally Lipschitz, the
same reconstruction for a difference gives on any finite slab $I$
containing $\tau_0$,}
{\[
 \sup_{t\in I}\|D^A(t)-D^B(t)\|_{\mathcal X^m}
 \le C_I\|D^A(\tau_0)-D^B(\tau_0)\|_{\mathcal X^m}.
\]
Either endpoint can be used as the initial slice. By \S\ref{s:areal}
the constraint form is closed and its period is conserved. It recovers
$\lambda$ with the same spatial regularity on the lift, and periodically
for constrained data. For smooth constrained data the global areal
metric is the MGHD by the areal existence theorem cited in
Proposition~\ref{t:extend}.}
On a finite slab containing the marking slice and the tubes, Sobolev
embedding gives uniform control of the transverse derivatives through
order $m-1$. Equation~\eqref{e:transversejets} controls the mixed
derivatives. Since $m-1\ge q+1$, these estimates cover all the
derivatives in the tensor comparison. Integration of \eqref{e:phitau}
from the common marking slice controls the frame angles. Uniform
continuity of the jets on the enlarged rectangle also allows the
center to vary.

To compare the distances of two candidates $g,\bar g$ to the same
reference, use $O_{g,W}=O_{g,\bar g}O_{\bar g,W}$ from
\eqref{e:ctrrot}. Orthogonality and the triangle inequality bound the
difference of these distances by $\mathcal D_q(g,\bar g)$. By
Proposition~\ref{t:compare} this bound tends to zero as the data and
center of $g$ tend to those of $\bar g$. Thus on a product neighborhood
of $(D_N,\theta_*)$ all selected distances stay below the common
$a_*$ of Corollary~\ref{t:geomwin}. The intervals remain disjoint and
start after $\max\{\tau_0,T_0\}$. The eigenvalue estimate in that
corollary gives the separation in Theorem~\ref{t:main}(ii).

\smallskip\noindent\textit{Li's variables along causal curves.}
In the notation of \cite[Corollary~5.3]{li2024}, set
$Y=(p,z,r)=(U_1,U_4,-U_3)$ and $G(Y)=(r^2-z^2,(p-1)z,-pr)$.
Along the projection $\gamma(\tau)=(\tau,\theta(\tau))$ of an
absolutely continuous causal curve, the first, fourth and negative
third rows of \eqref{e:syshyp} give, almost everywhere,
{\begin{equation}\label{e:causalprojection}
 \begin{aligned}
 (Y\circ\gamma)'&=G(Y)\circ\gamma+E,\\
 E&=\dot\theta\,\partial_\theta Y
   +e^{-\tau}\partial_\theta(U_2,U_3,-U_4)-U_2(0,U_3,U_4)
 \quad\text{along }\gamma,\\
 |E|_1&\le C e^{-\tau}\bigl(|\partial_\theta U|
                   +|P_\theta|(|U_3|+|U_4|)\bigr).
 \end{aligned}
\end{equation}
The last inequality uses $|\dot\theta|\le e^{-\tau}$ and
$U_2=e^{-\tau}P_\theta$.}

{Restrict the endpoint arc in Step~1 to $I_{1/8}$.
Every such causal curve stays in $I_{1/4}$ during all selected windows.
Proposition~\ref{t:windows} gives convergence at $\theta_*$ to the
curvature profile, whose components $U_2$ and $U_3$ vanish.
Estimate~\eqref{e:seedangular} transfers the profile to the whole
arc and makes the spatial terms in \eqref{e:causalprojection} small.
Thus, for any $\eta_0>0$, increasing $X$ and then shrinking the finite-slab
data neighborhood makes both the $\ell^1$ state error and $|E|_1$
smaller than $\eta_0$ on every window, uniformly in these curves. The two-variable system
omits only $r^2=U_3^2\le\eta_0^2$ in the first two components of $G$.
Taking $\eta_0+\eta_0^2<\epsilon_{\rm L}/3$ proves the profile
and derivative bounds in (iv). The choice of $A$ then gives the
endpoint estimates by the triangle inequality.}

\smallskip\noindent\textit{Step 2. Stability in the low-velocity regime.}
By \eqref{e:lastslice} and the extension estimate following it, the
seed satisfies $\|U(T)-U^*\|_{H^m(\T^1)}<\epsilon_*$. Step~1 preserves
this strict inequality on a neighborhood of $D_N$ at $\tau_0$.
Choose $I_N$ with closure in the arc of Step~1, inside $I_{1/8}$.
The energy estimate below holds on the entire circle.

\begin{figure}[htbp]
\centering
\begin{tikzpicture}[color=figink,x=1.28cm,y=.88cm,font=\small,>=Latex]
 \fill[figprimary!12] (-2.5,0)--(2.5,0)--(3.5,1.45)--(2.8,2.55)
                    --(-2.8,2.55)--(-3.5,1.45)--cycle;
 \draw[figprimary,thick] (-2.5,0)--(-3.5,1.45)--(-2.8,2.55)
                         (2.5,0)--(3.5,1.45)--(2.8,2.55);
 \draw[figink,->] (-3.9,-.12)--(-3.9,2.88);
 \draw[figgray,dashed] (-3.65,0)--(3.65,0) (-3.65,2.55)--(3.65,2.55);
 \draw[figprimary,very thick] (-3.5,1.45)--(3.5,1.45);
 \node[anchor=east] at (-3.93,0) {$\tau_b$};
 \node[anchor=east] at (-3.93,1.45) {$T$};
 \node[anchor=east] at (-3.93,2.55) {$\tau\to\infty$};
 \draw[figink,densely dotted] (-1.95,0)--(-1.95,2.55) (1.95,0)--(1.95,2.55);
 \node[fill=figprimary!12,inner sep=1.5pt] at (0,.68) {Earlier windows and marked frames};
 \node at (0,2.02) {Terminal agreement};
 \node[fill=white,inner sep=2pt,font=\footnotesize] at (0,1.45) {Extension agrees on $I_{3/8}$};
 \draw[figink,|-|] (-1.95,-.33)--(1.95,-.33) node[midway,below] {$I_{1/4}$};
\end{tikzpicture}
\caption{Characteristics travel an angular distance less than $1/8$
between $T$ and any $\tau\ge\tau_b$. This leaves a fixed arc on which
the periodic seed agrees with the local solution on both sides of $T$.}
\label{f:causal}
\end{figure}
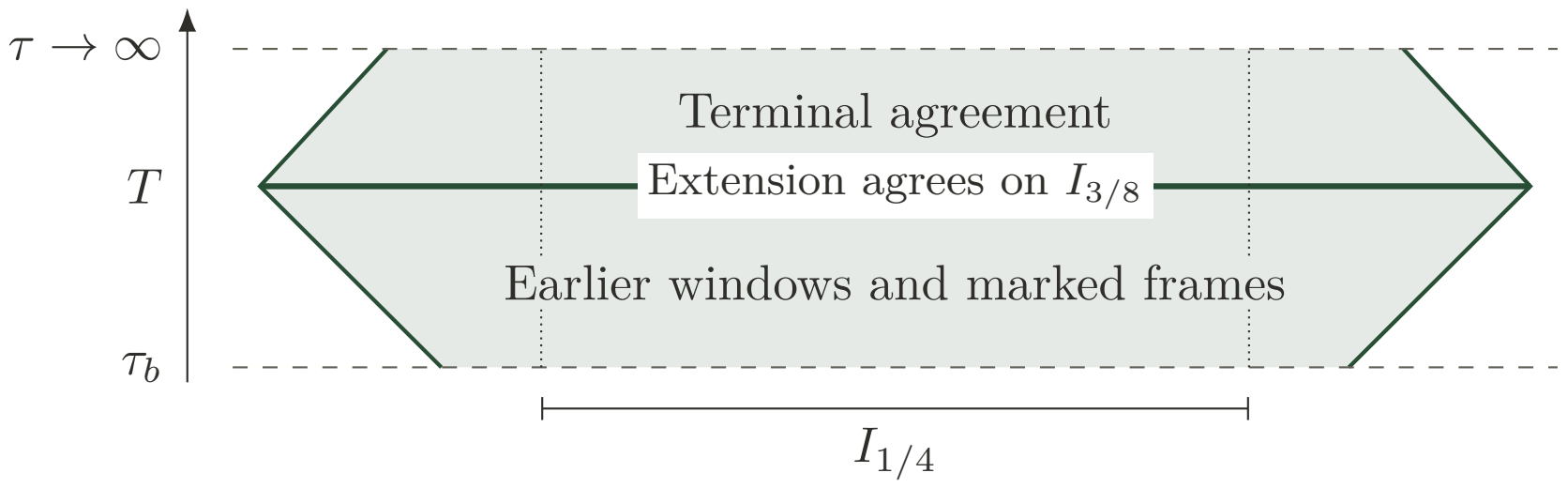

Write $u=U$, $v=1-\alpha$ and
\[
 z=u-U^*=(p,d),\qquad d=(u_2,u_3,u_4),\qquad
 z_P=(p,u_2),\qquad z_Q=(u_3,u_4).
\]
The three components of $d$ are damped. The pair $z_Q$ enters the
equation for $p$ only through $f(z_Q)=u_3^2-u_4^2$. With
$a=e^{-\tau}$, equation~\eqref{e:syshyp} becomes
\[
 \begin{aligned}
 \partial_\tau z_P&=a\,\partial_\theta(u_2,p)+(f(z_Q),-u_2),\\
 \partial_\tau z_Q&=a\,\partial_\theta(u_4,u_3)
       -\operatorname{diag}(v,1-v)z_Q+\mathsf M(z_P)z_Q,
 & \mathsf M(z_P)&=\begin{pmatrix}-p&u_2\\-u_2&p\end{pmatrix}.
 \end{aligned}
\]
Write $\|\cdot\|_m=\|\cdot\|_{H^m(\mathbb T^1)}$,
$\mathscr E_m=\|z\|_m^2$ and $\mathscr F_k=\|d\|_{H^k}^2$.

For two solutions denote the difference by $\Delta$ and the arithmetic
mean by an overbar. Set $E=\|\Delta z\|_m^2$ and $D=\|\Delta d\|_m^2$.
Periodicity cancels the spatial terms in the $H^m$ energy pairing.
Since $v,1-v\ge\kappa$ by \eqref{e:wrange}, the linear damping
contributes at least $\kappa D$. For the nonlinear terms we have
\[
 \begin{aligned}
 \Delta f&=2(\bar u_3\,\Delta u_3-\bar u_4\,\Delta u_4),\\
 \Delta(\mathsf M(z_P)z_Q)&=\mathsf M(\bar z_P)\,\Delta z_Q+\mathsf M(\Delta z_P)\,\bar z_Q .
 \end{aligned}
\]
Pair the first line with $\Delta p$ and the second with $\Delta z_Q$.
The $H^m$ product estimate bounds the term with $\mathsf M(\bar z_P)$
by $C_m\|\bar z_P\|_m D$. Each remaining product contains $\bar z_Q$
and one damped difference. We obtain
{
\begin{equation}\label{e:relativeenergy}
 E'+2\kappa D\le C_m\bigl(\|\bar z_P\|_m D
                    +\|\bar z_Q\|_m\sqrt{ED}\bigr).
\end{equation}
Take the second solution to be the constant $U^*$.
Then $E=\mathscr E_m$, $D=\mathscr F_m$, and the two means
satisfy $2\|\bar z_P\|_m\le\sqrt E$, $2\|\bar z_Q\|_m\le\sqrt D$.
Equation~\eqref{e:relativeenergy} gives
\begin{equation}\label{e:stabeng}
 \partial_\tau\mathscr E_m+2\kappa\mathscr F_m
 \le C_m\sqrt{\mathscr E_m}\,\mathscr F_m .
\end{equation}
Choose $\epsilon_*=\epsilon_*(m,\kappa)$ small enough to absorb
the terms proportional to $\epsilon_* D$ here and below, with
$C_{\rm emb}\epsilon_*<\kappa/2$ for $H^m\hookrightarrow C^0$.
If $\sqrt{\mathscr E_m(T)}<\epsilon_*$, continuation in
\eqref{e:stabeng} gives, for every $\tau\ge T$,
\[
 \mathscr E_m(\tau)+\kappa\int_T^\tau\mathscr F_m(s)\,ds
 \le\mathscr E_m(T),\qquad |u-U^*|<\kappa/2 .
\]
The integrated inequalities pass to $H^m$ data by smooth
approximation on each finite slab, using Step~1.}
{To isolate the decay of the orbit pair, use the reflection
$(z_P,z_Q)\mapsto(z_P,-z_Q)$. It preserves \eqref{e:syshyp} since
$f$ is even and the $z_Q$ equation is linear in $z_Q$ for fixed $z_P$.
Compare $u$ with its reflection in \eqref{e:relativeenergy}. Then
$\bar z_Q=0$ and $E=D=4\|z_Q\|_m^2$, so
$E'\le-(2\kappa-C_m\epsilon_*)E\le-\kappa E$.
For the other damped component the second row of \eqref{e:syshyp}
already gave $\partial_\tau(u_2/a)=\partial_\theta u_1$. Writing
$a_T=e^{-T}$ and $h=\tau-T$, we obtain}
{\begin{equation}\label{e:stabdec}
 \begin{aligned}
 \|z_Q(T+h)\|_m&\le e^{-\kappa h/2}\|z_Q(T)\|_m,\\
 u_2(T+h)&=e^{-h}\left(u_2(T)+a_T\int_0^h
                       \partial_\theta u_1(T+s)\,ds\right).
 \end{aligned}
\end{equation}
The uniform top-order bound gives
$\|\partial_\theta u_1\|_{m-1}\le\sqrt{\mathscr E_m(T)}$,
where $\|\cdot\|_{m-1}$ denotes the $H^{m-1}$ norm. Thus $u_2$
is $O((1+h)e^{-h})$ in $H^{m-1}$ for fixed $a_T$. It follows that
$d=O_{H^{m-1}}(e^{-\kappa h/2})$.}

{To integrate the equation for $u_1$, observe that
$\|\partial_\theta u_2\|_{m-1}\le\sqrt{\mathscr E_m(T)}$
by \eqref{e:stabeng}, and \eqref{e:stabdec} gives
$\|f(z_Q(T+h))\|_m\le C_m e^{-\kappa h}\|z_Q(T)\|_m^2$.
Both terms in $\partial_\tau u_1=a\partial_\theta u_2+f(z_Q)$
are integrable in $H^{m-1}$. Their integrals from $T+h$ to infinity
give a limit $v_\infty$ with}
{
\[
 \|u_1(T+h)-v_\infty\|_{m-1}
 \le a_T e^{-h}\sqrt{\mathscr E_m(T)}
     +\frac{C_m}{\kappa}e^{-\kappa h}\|z_Q(T)\|_m^2 .
\]
The pointwise bound following \eqref{e:stabeng} passes to the limit,
so $\kappa/2\le v_\infty\le1-\kappa/2$. Together with
\eqref{e:stabdec} this gives convergence of all four components in
$H^{m-1}$ at rate $e^{-\kappa h/2}$ (Figure~\ref{f:damp}).}
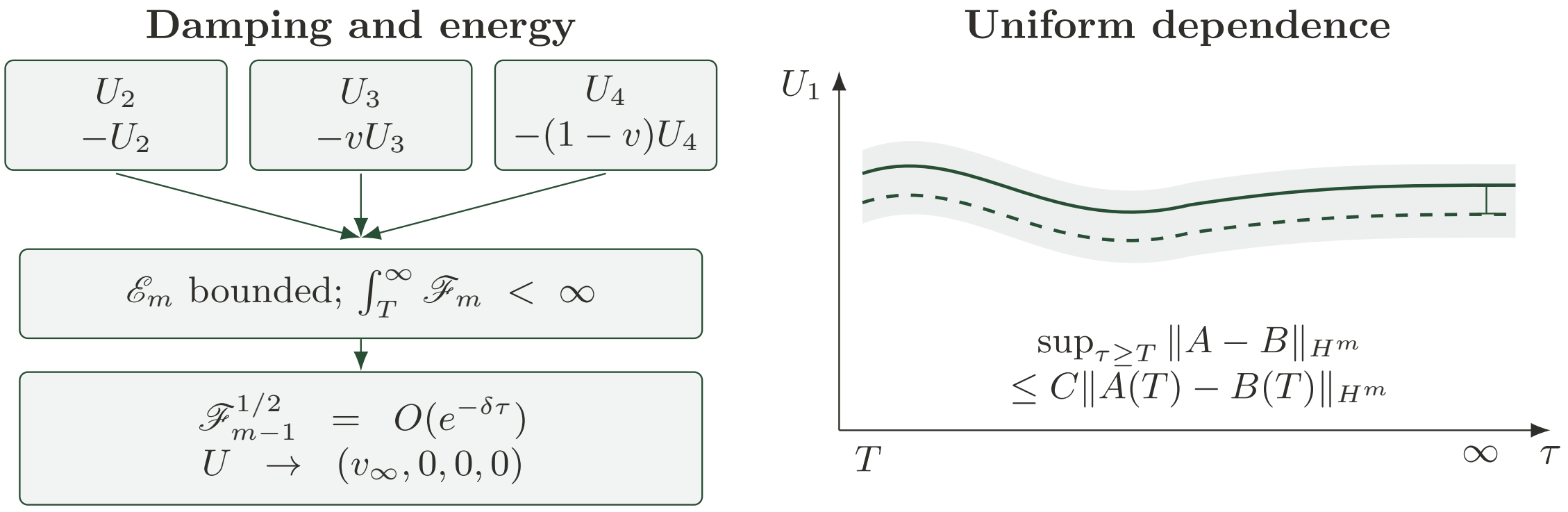
\begin{figure}[htbp]
\centering
\resizebox{.96\textwidth}{!}{%
\begin{tikzpicture}[color=figink,font=\small,>=Latex,every node/.style={text=figink}]

\begin{scope}[x=1cm,y=1cm]
\node[font=\small\bfseries] at (3.0,3.45) {Damping and energy};
\foreach \x/\a/\b in {0.9/{U_2}/{-U_2},3/{U_3}/{-vU_3},5.1/{U_4}/{-(1-v)U_4}}{
 \node[draw=figprimary,fill=figprimary!7,rounded corners=2pt,minimum width=1.9cm,minimum height=.94cm,align=center,font=\footnotesize] at (\x,2.7) {$\a$\\$\b$};
 \draw[figprimary,->] (\x,2.2)--(3,1.65);
}
\node[draw=figprimary,fill=figprimary!6,rounded corners=2pt,align=center,font=\footnotesize,text width=5.5cm,inner sep=5pt] (eng) at (3,1.17) {$\mathscr E_m$ bounded; $\int_T^\infty\mathscr F_m<\infty$};
\node[draw=figprimary,fill=figprimary!6,rounded corners=2pt,align=center,font=\footnotesize,text width=5.5cm,inner sep=5pt] (out) at (3,-.07) {$\mathscr F_{m-1}^{1/2}=O(e^{-\delta\tau})$\\$U\to(v_\infty,0,0,0)$};
\draw[figprimary,->] (eng.south)--(out.north);
\end{scope}
\begin{scope}[xshift=7.1cm,x=1cm,y=1cm]
\node[font=\small\bfseries] at (2.9,3.45) {Uniform dependence};
\draw[figink,->] (0,0)--(0,3.08);
\draw[figink,->] (0,0)--(6.1,0) node[below] {$\tau$};
\node[anchor=east,font=\footnotesize] at (0,2.96) {$U_1$};
\fill[figprimary!9] (0.2,2.4) .. controls (1.1,2.75) and (1.8,1.8) .. (3.0,2.12) .. controls (4.1,2.3) and (4.8,2.28) .. (5.8,2.28) -- (5.8,1.65) .. controls (4.8,1.65) and (4.1,1.66) .. (3.0,1.49) .. controls (1.8,1.2) and (1.1,2.12) .. (.2,1.77) --cycle;
\draw[figprimary,thick] (.2,2.20) .. controls (1.1,2.5) and (1.8,1.64) .. (3.0,1.93) .. controls (4.1,2.1) and (4.8,2.1) .. (5.8,2.10);
\draw[figprimary,dashed,thick] (.2,1.95) .. controls (1.1,2.25) and (1.8,1.39) .. (3.0,1.69) .. controls (4.1,1.85) and (4.8,1.85) .. (5.8,1.85);
\draw[figprimary,|-|] (5.55,1.85)--(5.55,2.1);
\node[align=center,font=\footnotesize] at (3.1,.55) {$\sup_{\tau\ge T}\|A-B\|_{H^m}$\\$\le C\|A(T)-B(T)\|_{H^m}$};
\node[below,font=\footnotesize] at (.25,0) {$T$};
\node[below,font=\footnotesize] at (5.5,0) {$\infty$};
\end{scope}
\end{tikzpicture}}
\caption{{The full state converges exponentially one order below the top energy. The orbit components $(u_3,u_4)$ decay exponentially also at the top order. The right panel shows the uniform difference estimate.}}\label{f:damp}
\end{figure}

{We still need convergence in $H^m$, since integrating
$\partial_\theta u_2$ directly costs one derivative. We use
\eqref{e:relativeenergy} first for two solutions in the small ball
and then for a solution and its spatial translate.
Absorb $C_m\|\bar z_P\|_m D$ into the left-hand side and use
$C_m\|\bar z_Q\|_m\sqrt{ED}\le\kappa D+C_{m,\kappa}\|\bar z_Q\|_m^2 E$.
The coefficient is integrable, since
$\|\bar z_Q\|_m^2\le(\mathscr F_m^A+\mathscr F_m^B)/2$.
Gronwall gives}
{\[
 \sup_{t\ge T}\|u^A(t)-u^B(t)\|_m\le C_{m,\kappa}\|u^A(T)-u^B(T)\|_m .
\]}
{For each $y$, the translate $S_yu(t,\theta)=u(t,\theta+y)$
solves the same equation and stays in the same ball. Thus
\[
 \sup_{t\ge T}\|S_yu(t)-u(t)\|_m
 \le C_{m,\kappa}\|S_yu(T)-u(T)\|_m\longrightarrow0
 \qquad(y\to0).
\]
Together with the uniform bound from \eqref{e:stabeng}, this is the
translation criterion for relative compactness in $H^m(\mathbb T^1)$
\cite[Corollary~9]{hancheolsenholden2010}. To use the stated
Euclidean criterion, multiply the periodic extensions by a fixed
smooth cutoff equal to one on a period. All derivatives through
order $m$ have common compact support, and the product rule preserves
the uniform translation bound. Every sequence $t_j\to\infty$
therefore has an $H^m$-convergent subsequence. Its limit must equal
$(v_\infty,0,0,0)$ by convergence in $H^{m-1}$, proving strong
convergence of the whole trajectory in $H^m$.}
{Passing to this limit in the same two-solution estimate,
using the finite-slab estimate in Step~1 and restricting to $I_N$,
gives local Lipschitz dependence of $v_\infty$ in $H^m(I_N)$.}
{Finally, $m\ge q+2$ leaves at least one Sobolev derivative after
$q+1$ spatial differentiations. For $Y=e^{-\tau}\partial_\theta$
and $1\le b\le q+1$, the embedding $H^1(\T^1)\hookrightarrow C^0$ gives
\[
 \|Y^bu\|_\infty\le C e^{-b\tau}\|u\|_{H^m}\le C' e^{-b\tau}.
\]
Thus the jet $\mathbf U_{q+1}$ in \eqref{e:transversejets} tends
uniformly on the closed arc to $((v_\infty(\theta),0,0,0),0,\ldots,0)$.}
\smallskip\noindent\textit{Step 3. Recovery of the terminal geometry.}
{{For $V=v_\infty(\theta)$, the exponential
bounds for $U_1-V,U_2,U_3,U_4$ in Step~2 are uniform on
$\overline{I_N}$. The integration argument at \eqref{e:terminalinput}
therefore gives the three potential estimates uniformly there.}
With the normalized jet limit from Step~2,
\eqref{e:propert} and \eqref{e:kretsch} give the Kasner coframe and
finite remaining proper time $u$, $Hu\to1/3$, and
$u^4 R_{abcd}R^{abcd}\to64(1-V^2)^2/(V^2+3)^3$ uniformly on the
closed arc. The limiting coefficient has a positive minimum on this
velocity interval. Equation~\eqref{e:jetdep} also gives the aligned
Kasner limits through order $q$. In the Fermi frame they are rotated
by the limiting angle because $\varphi_\tau=U_3/2$ is uniformly
integrable.
\par}

\smallskip\noindent\textit{Step 4. Finiteness of the geometric bounce count.}
{By Step~2 and $v\le1-\kappa$, we have
$|U|\le |U-U^*|+v<1-\kappa/2$ for $\tau\ge T$ on $I_N$.
Equation~\eqref{eq:scalars} gives}
{\[
 \mathsf K_\perp=\frac{3(|U|^2-1)}{|U|^2+3}<0 .
\]
Every bounce center requires $\mathsf K_\perp>0$ by
\eqref{e:coregap}. Thus all centers precede $T_\sharp=T$
(Figure~\ref{f:sign}).}
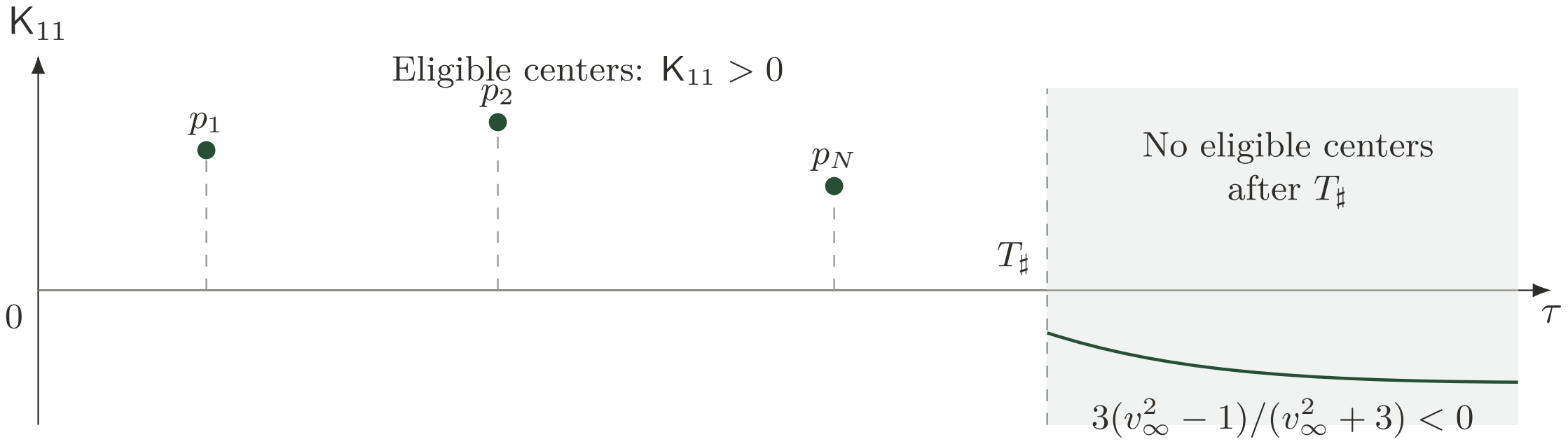
\begin{figure}[htbp]
\centering
\resizebox{.96\textwidth}{!}{%
\begin{tikzpicture}[color=figink,font=\small,>=Latex,every node/.style={text=figink}]

\draw[figink,->] (0,0)--(13.5,0) node[below] {$\tau$};
\draw[figink,->] (0,-1.2)--(0,2.1) node[above] {$\mathsf K_{11}$};
\fill[figprimary!7] (9.0,-1.2) rectangle (13.2,1.8);
\draw[figprimary!60,dashed] (9.0,-1.2)--(9.0,1.8);
\draw[figgray!70,thin] (0,0)--(13.2,0);
\foreach \x/\y/\n in {1.5/1.25/1,4.1/1.50/2,7.1/.93/N}{
 \draw[figgray!65,dashed] (\x,0)--(\x,\y);
 \fill[figprimary] (\x,\y) circle (2.3pt);
 \node[above,font=\footnotesize] at (\x,\y) {$p_{\n}$};
}
\node[align=center,font=\footnotesize] at (4.9,1.95) {Eligible centers: $\mathsf K_{11}>0$};
\draw[figprimary,thick] (9,-.38).. controls (10,-.7) and (11.1,-.81).. (13.2,-.82);
\node[align=center,font=\footnotesize] at (11.15,1.07) {No eligible centers\\after $T_\sharp$};
\node[align=center,font=\footnotesize] at (11.1,-1.14) {$3(v_\infty^2-1)/(v_\infty^2+3)<0$};
\node[above left,font=\footnotesize] at (9,0) {$T_\sharp$};
\node[below left,font=\footnotesize] at (0,0) {$0$};
\end{tikzpicture}}
\caption{{Schematic bounce centers before $T_\sharp$. Every center has $\mathsf K_{11}>0$, while the terminal arc has $\mathsf K_{11}<0$.}}\label{f:sign}
\end{figure}

{It suffices to measure the incoming halves of the tubes, since a
tube centered before $T_\sharp$ can end after it. Fix a normal, set
$\tau_a=\max\{\tau_0,T_0\}$ and normalize the Hubble clock by
$s(\tau_a)=0$ in \eqref{e:sc}. For $n\ge1$ disjoint tubes after $\tau_a$
write $l_j,c_j,S_j$ for their left endpoints, centers and core
half-widths. The intervals $[l_j,c_j]$ lie in $[\tau_a,T_\sharp]$,
and the clock on the $j$th tube is $s(\tau)-s(c_j)$. Hence}
{\begin{equation}\label{e:incominglength}
 nL<\sum_{j=1}^n(S_j+L)
    =\sum_{j=1}^n\bigl(s(c_j)-s(l_j)\bigr)
    \le s(T_\sharp)\le C_*(T_\sharp-\tau_a).
\end{equation}
Here $s'=(3+|U|^2)/12\le (3+B_{\max}(\tau_0))/12$ by Step~1.
This last quantity has a common upper bound $C_*$ on the data
neighborhood, proving (iii).}

{All strict bounds hold on a ball $\mathcal U_N$ about $D_N$ on
$\tau_0$. For unconstrained data recover the metric on the lift.}
{To describe the constraint near the seed, use the canonical variables
$z_0=(Y,\Pi)$, where $Y=(P,Q)$ and $\Pi=(V_P,e^{2P}V_Q)$
\cite[Eqs.~(5)--(6)]{bergergarfinkle1998}. This smooth change of
Sobolev coordinates preserves
smooth data. The period condition is $\mathcal C(z_0)=\int\Pi\cdot Y_\theta=0$.
It is affine in either variable separately. Its differential is
\[
 d\mathcal C_{z_0}(y,\pi)
   =\int (Y_\theta\cdot\pi-\Pi_\theta\cdot y).
\]
At any nonconstant pair one can therefore fix a smooth direction $e$
in just one variable for which $d\mathcal C_{z_0}(e)\ne0$.
This derivative stays nonzero on a neighborhood.}
{For every pair $z$ in that neighborhood,
$\mathcal C(z+t e)=\mathcal C(z)+t\,d\mathcal C_z(e)$ exactly.
The unique constrained point on its line is
\[
 z-\frac{\mathcal C(z)}{d\mathcal C_z(e)}\,e .
\]
As $z$ varies in a hyperplane transverse to $e$ through a constrained
point, this formula gives a smooth graph of codimension one. Applied
to smooth approximations of that point, it gives smooth constrained
approximations, since the scalar correction tends to zero.
Constant pairs are already smooth. Their evolutions are homogeneous
and have flat areal slices, so the negative curvature in
\eqref{e:coregap} puts the seed in the regular part of the constraint.}
\end{proof}
\par\endgroup

\begingroup
\subsection{Matching the curvature and frame windows}\label{s:chain}

Theorem~\ref{t:stable}(iv) follows the signed velocity across the
selected curvature windows. Between these windows the orbit axes can
exchange roles. To follow a causal curve through the entire chain,
we match the intervening frame profiles to the Kasner states in the
gaps. The forcing in \eqref{e:causalprojection} has a factor
$e^{-\tau}$. Bounds on the spatial derivatives therefore make its
supremum and its integral small if the first window starts late enough.

\begin{proposition}[A matched finite reference chain]\label{t:chain}
{Fix an odd depth \(M\ge3\), \(w,\kappa\) as in \eqref{e:wrange},
and the exponents \(a_j\) and primitive constants \(c_3,\ldots,c_M>0\)
of \S\ref{s:params}.} Write
\(K(V)=(-V/\sqrt3,0,0,0)\). Prescribe an accuracy
$\epsilon_{\rm ch}>0$, a finite derivative order $J$, a transverse
radius $\rho_{\rm ch}>0$ and a minimum window half-width. For
(iii)--(iv) also fix the geometric parameters, initial slice, Sobolev
order and tolerances specified there. One can choose a common
half-width $A>0$ at least as large as the prescribed minimum, then
$\eta$ as in \eqref{e:etabnd}, and finally $X$ sufficiently large so
that the following hold.
\begin{enumerate}[label=\textup{(\roman*)}]
\item All \(2M\) outer windows of half-width \(A\), centered at
\(c_{k,-},c_{k,+}\), \(1\le k\le M\), and the central window
\([-A,A]\) are strictly ordered and disjoint. The final state \(Z_M\)
is within \(\epsilon_{\rm ch}\) in \(C^J\) of \(C_W\) at odd birth
levels and of \(F_W\) at even birth levels, with \(W=w+k\) on the
left and \(W=-(w-k)\) on the right. Here the comparison coordinates
are the centered time and the scaled transverse coordinate as in
Proposition~\ref{t:windows}, with \(|\xi|\le\rho_{\rm ch}\).
On the central window, use $x=X+\xi$. The profile there is $F_w$
to the same accuracy.
\item On the central normal worldline, each entire gap between
successive windows is within \(\epsilon_{\rm ch}\) in the reduced
state of a single Kasner state. On the left the gap indexed by \(k\)
is \([c_{k,-}+A,c_{k-1,-}-A]\) for \(k\ge2\), and
\([c_{1,-}+A,-A]\) for \(k=1\). On the right it is
\([c_{k-1,+}+A,c_{k,+}-A]\) for \(k\ge2\), and
\([A,c_{1,+}-A]\) for \(k=1\). The respective velocities are
\begin{equation*}
 \begin{array}{c|cc}
 &\text{left gap}&\text{right gap}\\ \hline
 k\ \text{odd}&1-w-k&1+w-k\\
 k\ \text{even}&w+k&k-w
 \end{array}
\end{equation*}
They agree exactly with the outgoing and incoming reference
velocities of the two adjacent windows. The terminal reference
velocity of the last curvature window is \(v=M+1-w\).
\item The accuracy can be chosen so that all $M+1$ odd-level curvature
windows satisfy Definition~\ref{t:bounce}. After periodic extension
the window and gap estimates, with strict margins for the seed and any
prescribed positive tolerance, persist on a common nonempty open arc for sufficiently small
perturbations of the reduced data on the fixed initial slice in
$\mathcal X^m$, $m\ge\max\{q+2,J+1\}$. For constrained data these
are vacuum
Gowdy spacetimes. Their terminal Kasner end is as in
Theorem~\ref{t:stable}.
\item Fix an initial slice $\tau_0$, an integer
$m\ge\max\{q+2,J+1\}$ and an error tolerance $\epsilon_{\rm dyn}>0$.
There are a common first window time
\(\tau_{\rm a}>\tau_0\), a nonempty open neighborhood of the
constructed reduced data in \(\mathcal X^m\), and a common open
terminal arc. For each datum in this neighborhood and every future
causal curve \(\gamma\) defined for all \(\tau\ge\tau_{\rm a}\) with
terminal transverse coordinate in that arc, the pointwise window
and gap approximations of (i)--(ii) hold
along \(\gamma\) (in the shifted areal times), and, with
\(\mathscr P=P_\tau\circ\gamma\),
{\(\mathscr Q=(e^{P-\tau}Q_\theta)\circ\gamma\) and
\(\mathscr R=(-e^P Q_\tau)\circ\gamma\)}, one has almost everywhere
on \([\tau_{\rm a},\infty)\)
\begin{equation}\label{e:triodem}
 \begin{aligned}
  \mathscr P'&=\mathscr R^2-\mathscr Q^2+E_P,\\
  \mathscr Q'&=(\mathscr P-1)\mathscr Q+E_Q,\\
  \mathscr R'&=-\mathscr P\mathscr R+E_R,
 \end{aligned}
\end{equation}
where the prime denotes the derivative along \(\gamma\) in logarithmic
areal time, and
\begin{equation}\label{e:trioerr}
 \operatorname*{ess\,sup}_{\tau\ge\tau_{\rm a}} |E(\tau)|_1
 +\int_{\tau_{\rm a}}^\infty |E(\tau)|_1\,d\tau<\epsilon_{\rm dyn},
 \qquad |E|_1=|E_P|+|E_Q|+|E_R|.
\end{equation}
One may simultaneously arrange the relative-time decay estimate
\begin{equation}\label{e:triodec}
 {|E(\tau)|_1\le\epsilon_{\rm dyn}e^{-(\tau-\tau_{\rm a})}}
 \quad\text{for almost every }\tau\ge\tau_{\rm a}.
\end{equation}
{The metric interpretation for all reduced data is as in
Theorem~\ref{t:stable}(i)--(ii).}
\end{enumerate}
\end{proposition}

To illustrate the matching in (ii), take $M=3$ and $w=7/2$. The first curvature transition
sends $15/2$ to $2-15/2=-11/2$, and the next frame transition sends
$-11/2$ to $11/2$. Iterating these two rules gives the chain in
Figure~\ref{f:chain}. The last curvature transition sends $3/2$ to
$1/2$.
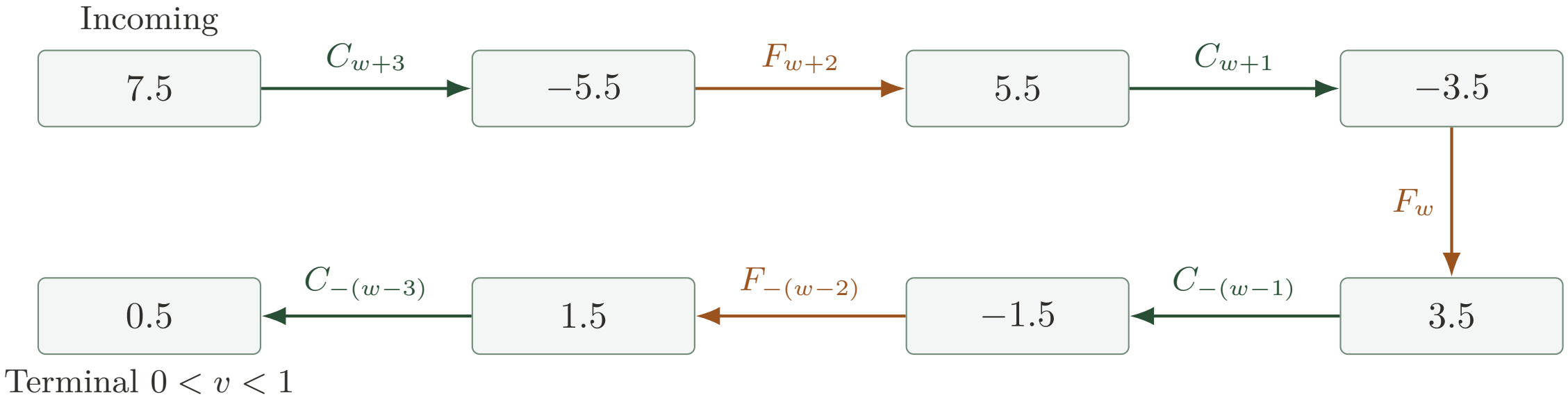
\begin{figure}[htbp]
\centering
\resizebox{.96\textwidth}{!}{%
\begin{tikzpicture}[color=figink,font=\small,>=Latex,every node/.style={text=figink}]

\tikzset{vel/.style={draw=figprimary!65,fill=figprimary!5,rounded corners=2pt,minimum width=2.1cm,minimum height=.72cm,font=\small}}
\node[vel] (v0) at (0,2.15) {$7.5$};
\node[vel] (v1) at (4.1,2.15) {$-5.5$};
\node[vel] (v2) at (8.2,2.15) {$5.5$};
\node[vel] (v3) at (12.3,2.15) {$-3.5$};
\node[vel] (v4) at (12.3,0) {$3.5$};
\node[vel] (v5) at (8.2,0) {$-1.5$};
\node[vel] (v6) at (4.1,0) {$1.5$};
\node[vel] (v7) at (0,0) {$0.5$};
\foreach \i/\j/\lab/\col in {0/1/{C_{w+3}}/figprimary,1/2/{F_{w+2}}/figaccent,2/3/{C_{w+1}}/figprimary,4/5/{C_{-(w-1)}}/figprimary,5/6/{F_{-(w-2)}}/figaccent,6/7/{C_{-(w-3)}}/figprimary}{
 \draw[->,\col,thick] (v\i)--(v\j) node[midway,above,font=\footnotesize,text=\col] {$\lab$};
}
\draw[->,figaccent,thick] (v3.south)--(v4.north) node[midway,left,font=\footnotesize,text=figaccent] {$F_w$};
\node[above,font=\footnotesize] at (v0.north) {Incoming};
\node[below,font=\footnotesize] at (v7.south) {Terminal $0<v<1$};
\end{tikzpicture}}
\caption{{Reference velocities for $M=3$, $w=7/2$. Four curvature maps $V\mapsto2-V$ alternate with three frame reversals $V\mapsto -V$.}}\label{f:chain}
\end{figure}

\begin{proof}
{\noindent\emph{The central window.}
On $|\tau|\le A$, $1/2\le y=x/X\le3/2$, consider the
factors $b_i$ of $Z^{\rm app}$ in \eqref{e:explicitproduct}.
Here $b_1=wyXe^\tau h$ and $b_i=c_iX^{a_i}e^{i\tau}h$ for $i\ge3$,
where $h=\operatorname{sech}(w\tau)$. Thus their reciprocals are
$O(X^{-a_i})$ in $C^J(\tau,y)$ for fixed $A,J,w,c_3,\ldots,c_M$,
independently of $\eta$. The corresponding maps tend to
$\mathcal G_\infty$. For the second factor, put $T=\tanh(w\tau)$ and
$r=e^{-w\tau}$. Substituting \eqref{e:qtwo} into
$1/f_2=(1+f_1^2)/A_2$ gives, in the same norm with $A,\eta$ fixed,}
{\begin{equation}\label{e:secondinverse}
 \frac1{f_2}
 =\frac{w^2y^2h(1+f_1^{-2})}
 {\eta+(w-w^2T)y^2-we^{-2\tau}/(2X^2)}
 \longrightarrow z=\frac{w^2y^2h}{\eta+(w-w^2T)y^2}.
\end{equation}
The limiting denominator is at least $B_{2,+}(y-1)\ge\eta/2$.
Write $B_\pm=B_{2,\pm}(y-1)$ and $g=B_-/B_+$. Substituting
$T=(1-r^2)/(1+r^2)$ and $h=2r/(1+r^2)$ from \eqref{e:halfangle}
gives
\[
 z=\frac{(B_--B_+)r}{B_++B_-r^2}=\frac{gr-r}{1+gr^2},
 \qquad H(z)=\frac{H(gr)}{H(r)},\qquad
 H(u)=\frac{1+\mathrm i u}{1-\mathrm i u}.
\]
Indeed,
\[
 \frac{H(gr)}{H(r)}
 =\frac{1+gr^2+\mathrm i(gr-r)}{1+gr^2-\mathrm i(gr-r)}=H(z).
\]
The first limiting map sends $C_w$ to $F_w$, and the final $M-2$
limiting maps compose to $\mathcal G_\infty$ by \eqref{e:ginvol}.
On $F_w=w(-T,0,h,0)/\sqrt3$, the two maps
$\mathcal G_\infty\mathcal G_{1/z}$ multiply $T+\mathrm i h=H(r)$
by $\mathfrak c(1/z)+\mathrm i\mathfrak s(1/z)=H(z)$, by \eqref{e:gmap}.
The resulting phase is therefore $H(gr)$. Since
$gr=e^{-w(\tau-d_\eta(y))}$, the limit on the entire strip is
$F_w(\tau-d_\eta(y))$, where}
{\[
 d_\eta(y)=\frac1w\log\frac{B_{2,-}(y-1)}{B_{2,+}(y-1)}
 =\frac1w\log\!\left(1+\frac{2w^2 y^2}{B_{2,+}(y-1)}\right).
\]
For $w=7/2$ and $\eta=150$, this gives $d_\eta(1)=(2/7)\log(663/565)
\simeq0.046$. Since $B_{2,+}\ge\eta/2$ and its positive-order
$y$-derivatives are bounded independently of $\eta$,
$\|d_\eta\|_{C^J([1/2,3/2])}\le C_{J,w}/\eta$.
The bounded derivatives of $F_w$ through order $J+1$ then give the
same bound for the difference between the shifted and centered profiles,
uniformly in $A$. Restricting to
$y=1+\xi/X$ gives the central comparison in (i).}

\smallskip
{\noindent\emph{Kasner states in the gaps.}
In gap $k$, $W_{i,s}(\tau-c_{i,s})\le-\kappa A$ for $i<k$ and
$W_{i,s}(\tau-c_{i,s})\ge\kappa A$ for $i\ge k$. The ratios
$B_{i,s}(y-1)/\beta_{i,s}$ are bounded above and below uniformly
for large $\eta$. Thus $p_{i,s}\le C e^{-\kappa A}$ in the first
group and $p_{i,s}^{-1}\le C e^{-\kappa A}$ in the second.
Replacing these factors by $0$ and $\infty$ in the outer product
of \eqref{e:explicitproduct} costs at most
$C_{M,w}e^{-\kappa A}+C'_{A,\eta}X^{-\nu}$ on the whole gap,
by the coefficient bounds in the proof of Proposition~\ref{t:windows}
and $|\tau|\ge A$. This leaves the single state
\[
 \mathcal G_\infty^{M-k+1}\mathcal G_0^{k-1}K(1-sw)
 =\mathcal G_\infty^{M-k+1}K(k-sw).
\]
Indeed, \eqref{e:gmap} gives $\mathcal G_0K(V)=K(V+1)$ and
$\mathcal G_\infty K(V)=K(1-V)$. As $M$ is odd, the remaining
velocity is $1-k+sw$ for odd $k$ and $k-sw$ for even $k$, exactly
the table in (ii). For $k\ge2$, setting $p_{k,s}=\infty$ in the
$k$th window or $p_{k-1,s}=0$ in the $(k-1)$st gives this same
product. For $k=1$ the velocity is $sw$, the corresponding end
of $F_w$.} Choose $A$ to control the exponential tails, $\eta$ to
control the central shift, and finally $X$ to separate the windows and
bound the remaining errors in (i)--(ii).

\smallskip\noindent\emph{Geometric comparison and openness.}
{
{For the odd-level windows use Proposition~\ref{t:windows}
with derivative order at least \(\max\{J,q+1\}\) and a transverse
radius covering both comparisons. Fix the reference tails as in
Corollary~\ref{t:geomwin}. Choosing \(A\) larger than all resulting
areal time radii before fixing \(\eta,X\) certifies all \(M+1\)
curvature windows.}
{Use the fixed marking and the periodic extension
\eqref{e:lastslice} with $B=A$. Write
$a_X=c_{M,-}-A$, $b_X=c_{M,+}+A$,
$\tau_{\rm a}=a_X+c=\tau_b+R_*-A$ and $T=b_X+c$.
Take the same $\tau_b>\max\{\tau_0,T_0,\log 8\}$ as in
Theorem~\ref{t:stable}. Choose $A$ large enough for the required
profile accuracies and for entry into the terminal ball, namely
$4C_{m,\psi}\alpha e^{-\alpha A}<\epsilon_*(m,\kappa)/2$,
with $\alpha=w-M$ as in \eqref{e:lastslice}. Fix $\eta$ for
(i)--(ii). Since $\tau_{\rm a}=\tau_b+R_*-A$,
we can increase $R_*>A$ until $3\rho_* e^{-R_*}<1$ and
$2C_{m,\kappa}e^{-\tau_{\rm a}}<\epsilon_{\rm dyn}$, where the
constant comes from the unit spatial bounds derived below and is
independent of $R_*,X$. Fix $R_*$ before taking $X$ large
in \eqref{e:region}. The angular half-width of every enlarged
outer tube is then below $1/8$, just as in the proof of
Theorem~\ref{t:stable}. In the central window $x=X+\xi$ the angular
half-width is $\rho_{\rm ch}e^{-c}\to0$ because $\tau_F\to-\infty$.
For large $X$ all these rectangles and the frame transports are inside
the region of agreement and $\|U(T)-U^*\|_{H^m}<\epsilon_*$ on
the whole circle.}
{At each fixed $X$, Step~1 of the proof of Theorem~\ref{t:stable} transports the
open conditions on the slice $T$ to $\tau_0$ and preserves the
constraint. Since $m\ge\max\{q+2,J+1\}$, the window and gap estimates
and their strict geometric margins persist for nearby data and
centers on a common arc. This proves (iii).}
\par}

\smallskip
\noindent\emph{The forcing along causal curves.}
We estimate the spatial terms in \eqref{e:causalprojection} using
\eqref{e:seedangular} up to $T$ and the decay of the orbit variables
after $T$ (Figure~\ref{f:resid}).

\begin{figure}[htbp]
\centering
\resizebox{.96\textwidth}{!}{%
\begin{tikzpicture}[color=figink,font=\small,>=Latex,every node/.style={text=figink}]

\begin{scope}[x=1cm,y=1cm]
\fill[figprimary!7] (0,1.25) rectangle (7.1,3.0);
\fill[figgray!9] (7.1,1.25) rectangle (13,3.0);
\draw[figink,->] (0,1.25)--(13.4,1.25) node[right,font=\footnotesize] {$\tau$};
\draw[figprimary,dashed] (7.1,.98)--(7.1,3.15);
\node[font=\footnotesize\bfseries] at (3.55,2.76) {Matched finite chain};
\node[font=\footnotesize\bfseries] at (10.1,2.76) {Terminal low-velocity regime};
\foreach \x/\lab/\col in {.55/C/figprimary,1.55/F/figaccent,2.55/C/figprimary,3.55/F/figaccent,4.55/C/figprimary,5.55/F/figaccent,6.55/C/figprimary}{
 \draw[\col,thick] (\x-.42,1.62) .. controls (\x-.12,1.62) and (\x-.16,2.2).. (\x,2.2).. controls (\x+.16,2.2) and (\x+.12,1.62).. (\x+.42,1.62);
 \node[text=\col,font=\footnotesize] at (\x,2.4) {$\lab$};
}
\node[align=center,font=\footnotesize,text=figprimary] at (10.05,2.0) {Low-velocity estimate\\on the physical circle};
\node[below,font=\footnotesize] at (0,1.25) {$a_X+c$};
\node[below,font=\footnotesize] at (7.1,1.25) {$b_X+c$};
\node[below,font=\footnotesize] at (12.95,1.25) {$\infty$};
\draw[figink,->] (0,-.8)--(13.3,-.8);
\draw[figink,->] (0,-.8)--(0,.66);
\draw[figprimary,thick,domain=0:12.9,samples=100] plot (\x,{-.8+1.25*exp(-\x)});
\node[anchor=west,font=\footnotesize] at (3.7,.2) {{$|E|_1\le C_{m,\kappa}e^{-\tau_{\rm a}}e^{-s}$}};
\node[below,font=\footnotesize] at (0,-.8) {$s=0$};
\end{scope}
\end{tikzpicture}}
\caption{{The data are extended at the last window endpoint $T=b_X+c$. Backward agreement protects the finite chain and forward damping controls the terminal interval. On both intervals $|E|_1\le C_{m,\kappa}e^{-\tau_{\rm a}}e^{-s}$, where $s=\tau-\tau_{\rm a}$. The first window time $\tau_{\rm a}$ determines the error bound.}}\label{f:resid}
\end{figure}
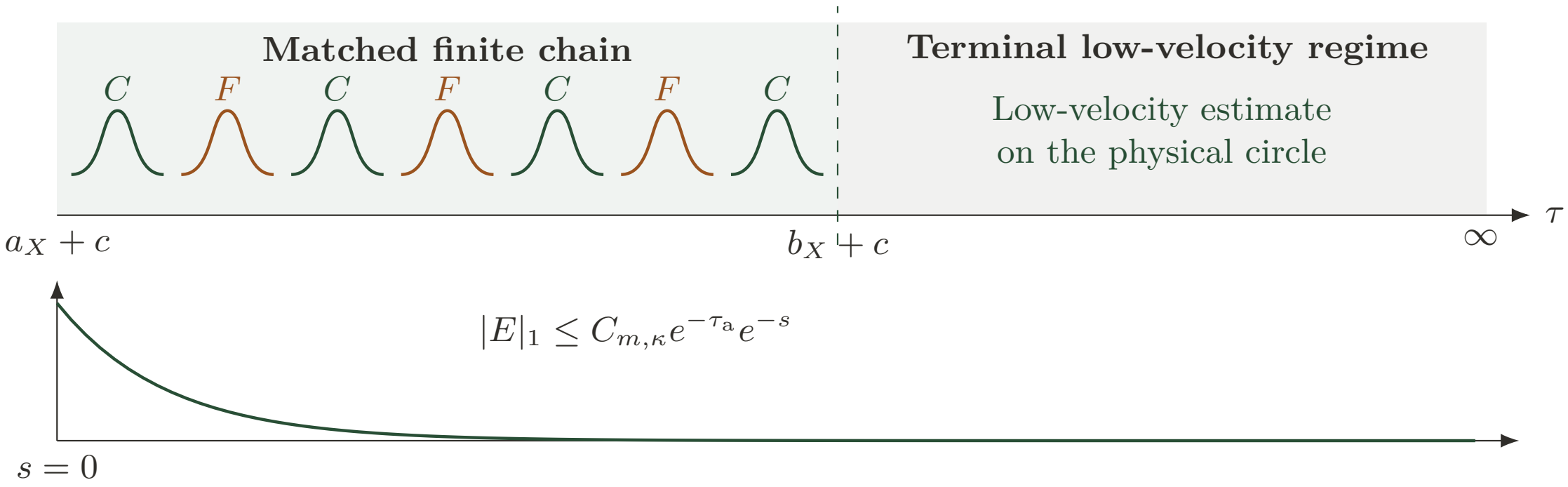

{First consider the two types of reference profiles in the same
variables $(p,z,r)=(\mathscr P,\mathscr Q,\mathscr R)$. The
Gowdy--Ernst involution is $I(p,z,r)=(1-p,r,z)$ \cite[Eq.~(16)]{lim2008}.
For the vector field $G$ in \eqref{e:causalprojection},}
{\[
 G(I(p,z,r))=(z^2-r^2,-pr,(p-1)z)=DI\,G(p,z,r).
\]
Thus $I$ exchanges the two invariant planes in Figure~\ref{f:trio}.
Li's quadratic quantity $K_1=((p-1)^2+z^2+r^2)/2$
\cite[Corollary~5.3 and proof of Lemma~6.1]{li2024} has derivative
$-r^2$ along the autonomous system. Its transform $K_1\circ I$
has derivative $-z^2$. On $r=0$ and $z=0$, respectively, these give
the same circle integral used in \eqref{e:halfangle}. The map
$p\mapsto1-p$ carries the curvature reflection $V\mapsto2-V$
to the frame reflection $V\mapsto -V$, which exchanges the two
orbit exponents in \eqref{e:kasnerpowers}.}

\begin{figure}[htbp]
\centering
\resizebox{.96\textwidth}{!}{%
\begin{tikzpicture}[color=figink,font=\small,>=Latex,every node/.style={text=figink}]

\begin{scope}[x=.37cm,y=1.35cm]
\node[font=\small\bfseries] at (0,2.06) {Curvature reference $C_W$};
\draw[figink,->] (-7,-.08)--(7.3,-.08) node[right,font=\footnotesize] {$t$};
\draw[figink,->] (-7,-.08)--(-7,1.93);
\draw[figgray!50,dotted] (-7,1)--(7,1);
\draw[figgray!65,dotted] (0,-.08)--(0,1.85);
\draw[figprimary,very thick,domain=-7:7,samples=110] plot (\x,{1-.7*sign(\x)*(1-exp(-1.4*abs(\x)))/(1+exp(-1.4*abs(\x)))});
\draw[figaccent,thick,densely dashed,domain=-7:7,samples=110] plot (\x,{1.4*exp(-.7*abs(\x))/(1+exp(-1.4*abs(\x)))});
\node[text=figprimary,anchor=west,font=\footnotesize] at (-6.6,1.78) {$\mathscr P$};
\node[text=figaccent,font=\footnotesize] at (0,.78) {$\mathscr Q$};
\node[below,font=\footnotesize] at (0,-.08) {$0$};
\node[left,font=\footnotesize] at (-7,1) {$1$};
\node[anchor=east,font=\footnotesize] at (7,.48) {$\mathscr P_+=0.3$};
\node[anchor=west,font=\footnotesize] at (-6.6,.25) {$\mathscr R=0$};
\end{scope}
\begin{scope}[xshift=4.4cm,x=.37cm,y=1.35cm]
\begin{scope}[xshift=2.7cm]
\node[font=\small\bfseries] at (0,2.06) {Frame reference $F_W$};
\draw[figink,->] (-7,0)--(7.3,0) node[right,font=\footnotesize] {$t$};
\draw[figink,->] (-7,-.85)--(-7,1.12);
\draw[figgray!65,dotted] (0,-.85)--(0,1.1);
\draw[figprimary,very thick,domain=-7:7,samples=110] plot (\x,{.7*sign(\x)*(1-exp(-1.4*abs(\x)))/(1+exp(-1.4*abs(\x)))});
\draw[figaccent,thick,densely dashed,domain=-7:7,samples=110] plot (\x,{1.4*exp(-.7*abs(\x))/(1+exp(-1.4*abs(\x)))});
\node[anchor=east,font=\footnotesize] at (6.8,.82) {$\mathscr P$};
\node[text=figaccent,font=\footnotesize] at (0,.82) {$\mathscr R$};
\node[below,font=\footnotesize] at (0,0) {$0$};
\node[anchor=west,font=\footnotesize] at (-6.7,-.23) {$\mathscr Q=0$};
\end{scope}
\end{scope}
\end{tikzpicture}}
\caption{{Exact profiles for $W=0.7$. {The solid curve gives $\mathscr P$ in both panels. The dashed curve gives $\mathscr Q$ on the left and $\mathscr R$ on the right.} In the curvature window $\mathscr R=0$ and $\mathscr P$ decreases. In the frame window $\mathscr Q=0$ and $\mathscr P$ increases.}}\label{f:trio}
\end{figure}
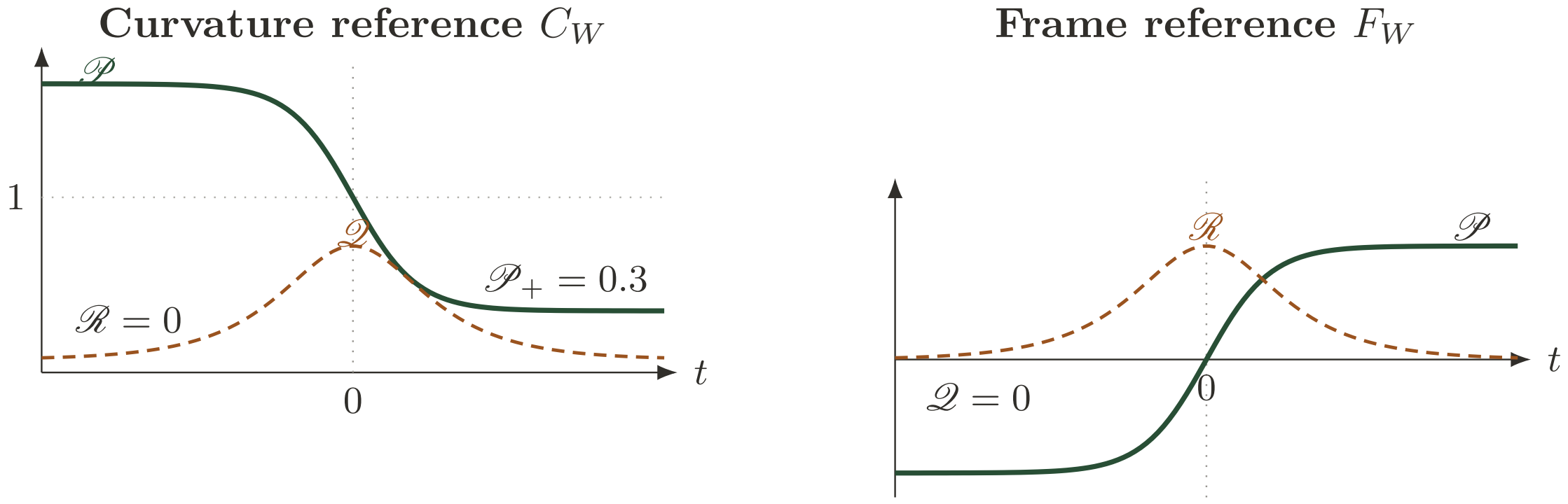

{On the finite chain \eqref{e:seedangular} transfers
the central window and gap estimates to $I_{1/4}$ with strict margins
for large $X$. The same estimate controls both spatial derivatives in
\eqref{e:causalprojection}. Since the seed state is uniformly bounded,
finite-time dependence at fixed $X$ preserves the margins and gives}
{\begin{equation}\label{e:triospc}
 \sup_{\substack{\tau_{\rm a}\le\tau\le T\\ \theta\in I_{1/4}}}
 (1+|U|)(|\partial_\theta U|+|P_\theta|)<1,
 \qquad \|U(T)-U^*\|_{H^m(\mathbb T^1)}<\epsilon_*
\end{equation}
on a common neighborhood at $\tau_0$. Choose the terminal arc in
the intersection of the arc in (iii) with $I_{1/8}$. The angular
displacement estimate of \S\ref{s:late-extension} keeps each causal
curve in $I_{1/4}$ along the chain. By \eqref{e:causalprojection} and
\eqref{e:triospc}, $|E|_1\le Ce^{-\tau}$ up to $T$, with $C$
independent of $R_*$ because the product in \eqref{e:triospc} is
bounded by one.}

{For $h=\tau-T\ge0$, \eqref{e:stabeng}--\eqref{e:stabdec}
and $H^m\hookrightarrow C^1$ give $|\partial_\theta U|\le C_m$
and $|U_3|+|U_4|\le C_m e^{-\kappa h/2}$, taking $\epsilon_*\le1$.
At any fixed $\theta\in I_{1/4}$, \eqref{e:triospc} gives
$|P_\theta(T,\theta)|<1$. Integrating
$\partial_\tau P_\theta=\partial_\theta U_1$ at that same $\theta$
gives $|P_\theta|\le1+C_m h$ there. Thus the product in
\eqref{e:causalprojection} stays bounded because
$(1+h)e^{-\kappa h/2}$ is bounded. On each of the prescribed curves
the estimate on both intervals is}
{\[
 |E(\tau)|_1\le C_{m,\kappa}e^{-\tau}
    =C_{m,\kappa}e^{-\tau_{\rm a}}e^{-(\tau-\tau_{\rm a})}
 \quad\text{for almost every }\tau\ge\tau_{\rm a}.
\]
Since $\sup_{h\ge0}e^{-h}=\int_0^\infty e^{-h}\,dh=1$, the sum
of the essential supremum and the integral is at most
$2C_{m,\kappa}e^{-\tau_{\rm a}}$.
Our choice of $R_*$ therefore gives \eqref{e:trioerr}
and \eqref{e:triodec}.}
\end{proof}

{In Li's areal time $t_{\rm L}=e^{-\tau}$, set
$t_{\rm a}=e^{-\tau_{\rm a}}$. The residual in the equations for
$t_{\rm L}\,d/dt_{\rm L}$ is $-E$, with
$|E|_1\le\epsilon_{\rm dyn}t_{\rm L}/t_{\rm a}$ for almost every
$0<t_{\rm L}\le t_{\rm a}$. Its integral in \eqref{e:trioerr}
uses the measure $dt_{\rm L}/t_{\rm L}$.}

Can a single autonomous orbit approximate the solution on the whole
half-line? The difficulty already appears in the linearization at
a Kasner state $(p,0,0)$ with $p>1$. A perturbation $z$ in the
$\mathscr Q$ direction satisfies $z'=(p-1)z$, so a gap of length
$\Delta\tau$ amplifies it by $e^{(p-1)\Delta\tau}$. The existence of such
a uniform approximation remains open.
\par\endgroup

\section{Bounces on a large connected arc}\label{s:large-arcs}
To preserve the same sequence on a long arc, we confine the periodic
extension to a short interval and bound the angular distance a
characteristic can travel from it. Extending at the end of the chain
gives control of the final Kasner state on the whole circle. Extending
just before the last $N$ curvature windows gives an exact count on
the arc.

\begingroup
\subsection{A common sequence and a global Kasner end}\label{s:cover}
\begin{proof}[Proof of Theorem~\ref{t:cover}]
{Choose the angular origin $\theta_*=0$ and write $I_r=(-r,r)$ in
the chart $(-\pi,\pi)$. Given $\delta$, take $0<d<\pi\delta/4$ and set
\[
 J_i=I_{\pi-id}\quad(1\le i\le4),\qquad G=J_4,\qquad
 |G|=2\pi-8d>2\pi(1-\delta).
\]
Take a smooth
$0\le\zeta_0\le1$, compactly supported in $(-\pi,\pi)$ and equal to one
on $J_1$. The real-valued map $\psi(\theta)=\zeta_0(\theta)\theta$
extends smoothly by zero at the seam. It equals the identity on
$J_1$ and has bounded image in $[-\pi,\pi]$.
Fixing this map before the scale of the seed allows its derivative
bounds to depend on $\delta$. We apply the angular extension of
Proposition~\ref{t:extend} with this $\psi$
(Figures~\ref{f:fold} and~\ref{f:cover-mech}). For a related
localization of Gowdy data see
\cite[proof of Lemma~6]{ringstrom2004expansions}.}

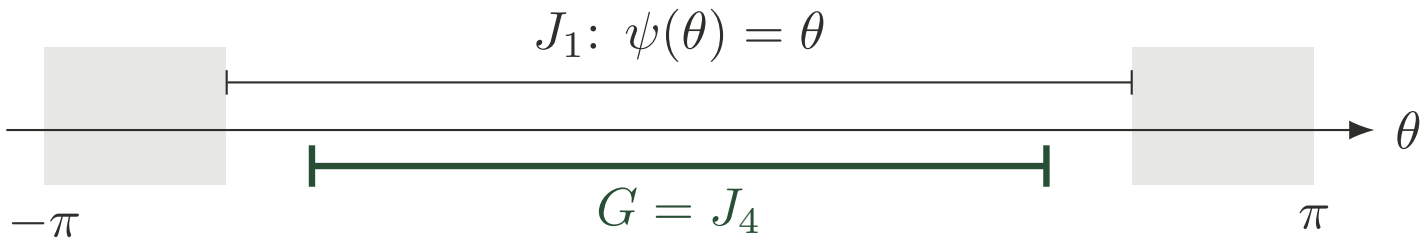
\begin{figure}[htbp]
\centering
\begin{tikzpicture}[color=figink,x=1.00cm,y=.7cm,font=\small,>=Latex]
\fill[figgray!15] (-4.2,-.52) rectangle (-3.0,.78);
\fill[figgray!15] (3.0,-.52) rectangle (4.2,.78);
\draw[->] (-4.45,0)--(4.6,0) node[right] {$\theta$};
\draw[figink,|-|] (-3.0,.45)--(3.0,.45) node[midway,above] {$J_1$: $\psi(\theta)=\theta$};
\draw[figprimary,very thick,|-|] (-2.45,-.34)--(2.45,-.34) node[midway,below] {$G=J_4$};
\node[below] at (-4.2,-.52) {$-\pi$};
\node[below] at (4.2,-.52) {$\pi$};
\end{tikzpicture}
\caption{{The shaded pieces meet at the periodic seam. The initial
functions are extended there. The distance from $\overline G$ to
the complement of $J_1$ is $3d$. The drawing enlarges this margin.}}\label{f:fold}

\end{figure}

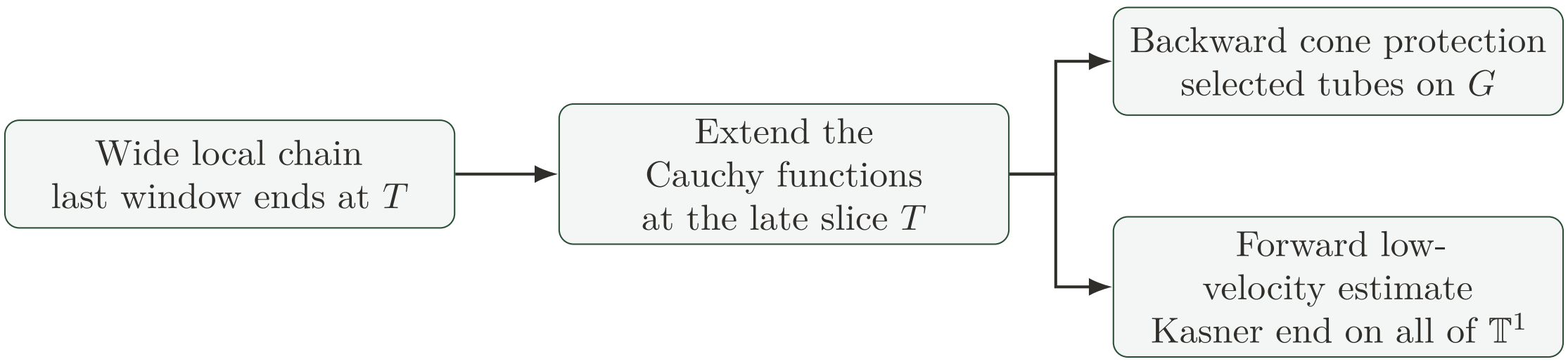
\begin{figure}[htbp]
\centering
\resizebox{.94\textwidth}{!}{\begin{tikzpicture}[color=figink,font=\small,>=Latex]
\tikzset{foldstage/.style={draw=figprimary,fill=figprimary!5,rounded corners,align=center,text width=4.1cm,minimum height=1.05cm,inner sep=4pt}}
\node[foldstage] (a) at (0,0) {Wide local chain\\last window ends at $T$};
\node[foldstage] (b) at (5.4,0) {Extend the Cauchy functions\\at the late slice $T$};
\node[foldstage] (d) at (10.8,1.1) {Backward cone protection\\selected tubes on $G$};
\node[foldstage] (e) at (10.8,-1.1) {Forward low-velocity estimate\\Kasner end on all of $\mathbb T^1$};
\draw[->,thick] (a)--(b);
\draw[->,thick] (b.east)--++(.45,0)|-(d.west);
\draw[->,thick] (b.east)--++(.45,0)|-(e.west);
\end{tikzpicture}}
\caption{The same data at $T$ determine the earlier transition tubes
on $G$ by finite propagation and the terminal Kasner state on the
whole circle by damping.}\label{f:cover-mech}
\end{figure}

{\emph{Applying the late extension to $G$.}
Take an odd $M\ge\max\{3,N-1\}$, put $w=M+1/2$, and select $N$
of its $M+1$ curvature centers. Then $\alpha=w-M=1/2$ in
\eqref{e:lastslice}, and we may take $\kappa=1/4$ in the terminal estimate.
Fix their strict tail and spectral margins, with $R_H=S+L$, as in
Corollary~\ref{t:geomwin}. In \eqref{e:lastslice} take $r=\pi$ and
$\ell=\pi-d$ with the map $\psi$ just constructed. Choose
$\tau_b>\max\{\tau_0,T_0\}$ with $(1+3\rho)e^{-\tau_b}<d$.
Choose $B>4R_H+1$ so that
$4C_{m,\psi}\alpha e^{-\alpha B}<\epsilon_*/2$, then fix
$R_*>B+1$ and the remaining seed parameters. By the estimate at
\eqref{e:lastslice}, for large $X$ the periodic data satisfy the
constraint and lie in the terminal stability ball on the whole circle.

The distance from $\overline G$ to the complement of $J_1$ is
$3d$. For a center in $\overline G$ the angular half-width of a tube
is at most $3\rho e^{-\tau_b}$, and characteristics travel at most
$e^{-\tau_b}$. Their sum is less than $d$, so the entire base lies
in $I_{\ell-e^{-\tau_b}}$. The local solution and the transported frame
therefore agree with their periodic extensions. On $|\theta-\theta_*|\le\pi$
the argument $\varpi=\mu_X(\theta-\theta_*)$ tends uniformly to zero.
The full-strip limit of Proposition~\ref{t:windows} consequently gives
the centered profile on each tube, also for a level-one window with
nonconstant phase. Each transverse differentiation of the phase
gains $\mu_X$ in angle, and the tube scale is bounded. The frame
variation following \eqref{e:seedangular} tends to zero as well.
Proposition~\ref{t:compare} gives all $N$ strict geometric comparisons
and their spectral separation uniformly on $\overline G$.

Evolve the seed to $\tau_0$. At fixed $X$ the comparison distances and
the endpoints vary continuously with the initial datum and the center
by Step~1 of the proof of Theorem~\ref{t:stable}. Compactness of $\overline G$ and
the strict margins give a single open neighborhood. Shrink it so
that the state at $T$ stays inside the global small ball. The
energy and curvature estimates in Steps~2--3 of that proof give
the terminal conclusions on the full circle. For $\tau\ge T$,
$|U|<1-\kappa/2$ implies $\mathsf K_\perp<0$, so \eqref{e:coregap}
excludes every later center. Equation~\eqref{e:incominglength} bounds
the number of disjoint tubes with earlier centers uniformly. The
constrained neighborhood contains the smooth seed.\par}
\end{proof}

\subsection{Exact counts after a prescribed slice}\label{s:fixedct}
Fix the counting slice $b$. We cut the local chain in the Kasner
interval preceding the last $N$ curvature windows and place the cut
after $b$ (Figure~\ref{f:fixedct-schem}). To count all disjoint tubes
we need two tests. The first rules out centers between the selected
windows. The second forces every tube centered in a given window to
contain the same curvature maximum.

\begin{figure}[htbp]
\centering
\resizebox{.96\textwidth}{!}{\begin{tikzpicture}[color=figink,font=\small,>=Latex,x=1cm,y=1cm]
\node[anchor=west,font=\bfseries] at (0,3.50) {Unshifted local chain};
\draw[->] (.3,2.24)--(14.1,2.24) node[right] {$\tau$};
\draw[figaccent,thick] (2.9,1.92)--(2.9,2.56);
\node[above,figaccent] at (2.9,2.56) {$F$};
\node[below] at (2.9,1.92) {$c_{\rm prev}$};
\draw[dashed] (4.4,1.92)--(4.4,2.64);
\node[below] at (4.4,1.92) {$\tau_{\rm cut}$};
\foreach \x/\l in {6.3/{1},9.0/{2},12.5/{N}}{
 \draw[figprimary,very thick] (\x,1.92)--(\x,2.56);
 \node[above,figprimary] at (\x,2.56) {$C_{\l}$};}
\node[below] at (6.3,1.92) {$c_{\rm first}$};
\node at (10.75,2.47) {$\cdots$};
\draw[->,thick] (4.4,1.39)--(4.4,.17) node[midway,right,yshift=4pt,font=\footnotesize] {$c=\tau_b-\tau_{\rm cut}$};
\node[anchor=west,font=\bfseries] at (0,.75) {Periodic development};
\fill[figgray!12] (.3,-.33) rectangle (4.4,.13);
\fill[figprimary!8] (4.4,-.33) rectangle (13.1,.13);
\fill[figgray!12] (13.1,-.33) rectangle (14.1,.13);
\draw[->] (.3,-.1)--(14.1,-.1) node[right] {$\tau$};
\node[below] at (.3,-.33) {$\tau_0$};
\node[below] at (1.7,-.33) {$b$};
\node[below] at (4.4,-.33) {$\tau_b$};
\foreach \x/\l in {6.3/{1},9.0/{2},12.5/{N}}{
 \draw[figprimary,very thick] (\x,-.4)--(\x,.2);
 \node[above,figprimary] at (\x,.2) {$C_{\l}$};}
\node at (10.75,.14) {$\cdots$};
\node[below] at (13.1,-.33) {$T$};
\node[align=center,font=\footnotesize] at (2.6,-1.48) {Fixed early slab:\\no eligible centers};
\node[align=center,font=\footnotesize] at (8.7,-1.48) {Retained windows:\\one tube per window};
\node[align=center,font=\footnotesize] at (13.1,-1.48) {Terminal:\\no later centers};
\end{tikzpicture}}
\caption{The time shift sends the cut in the local chain to the
extension slice $\tau_b>b$. The first retained tube begins after
$\tau_b$.}
\label{f:fixedct-schem}
\end{figure}
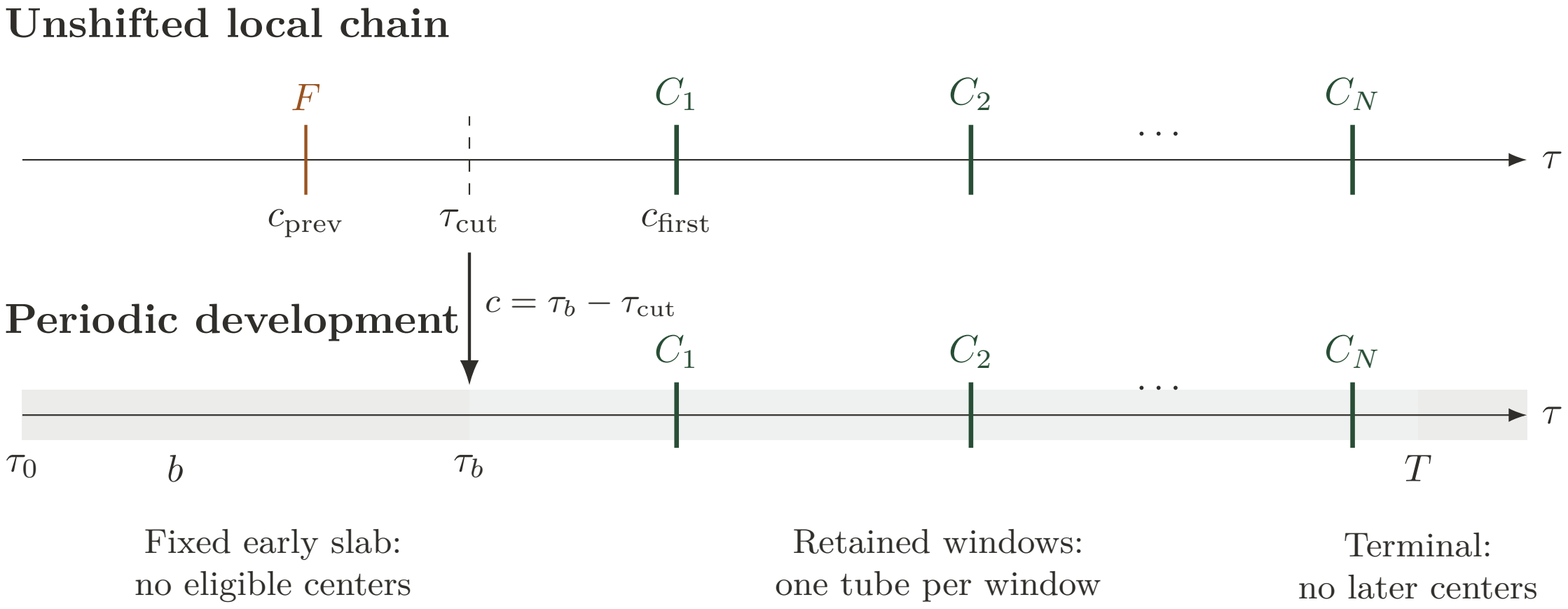

\begin{proof}[Proof of Theorem~\ref{t:fixedct}]
\emph{A center test uniform over all reference parameters.}
Let $w_0=|W|$ for any candidate tube. Its spatial curvature magnitude
$B$ from \eqref{eq:scalars} satisfies $B>7\beta_W/8$ at the center and
$B<\beta_W/4$ on the tails by \eqref{e:coregap} and the tail estimate
following it.

{At a Taub center one orbit direction has zero normal expansion.
To express this condition independently of the marking, let
$\lambda_-\le\lambda_+$ be the eigenvalues of the restriction of
$\mathsf K$ to the orbit plane. Put $A_t=U_1^2+U_3^2$ and
$A_x=U_2^2+U_4^2$, the squared target speed and the squared norm of
the weighted spatial derivative. By \eqref{e:normk},
\[
 \chi\,\mathsf K|_{\rm orb}=
 \begin{pmatrix}1-U_1&-U_3\\-U_3&1+U_1\end{pmatrix},
 \qquad \lambda_\pm=\frac{1\pm\sqrt{A_t}}{\chi}.
\]
At the reference center $A_t=1$, so the two eigenvalues are $0$ and
$2/\chi_W^0=12/(w_0^2+4)\le3$. Since the frame identification preserves
the orbit plane, \eqref{e:cmpcrit} bounds the change in every unit
Rayleigh quotient there by $a_W$. Taking its minimum and maximum
gives $|\lambda_-|<a_W$ and $0<\lambda_+<3+a_W$.}

{Since $a_W\le\varepsilon/2<1/2$ and $B>7\beta_W/8\ge21a_W$ by
Definition~\ref{t:bounce} and \eqref{e:coregap},
\[
 2\,|\det(\mathsf K|_{\rm orb})|
 =2|\lambda_-|\lambda_+<7a_W<B/3 .
\]
Now $\det(\mathsf K|_{\rm orb})=(1-A_t)/\chi^2$ and
$B=2A_x/\chi^2$. Cancelling the common scale yields the necessary
center condition}
{\begin{equation}\label{e:speedtest}
 |U_1^2+U_3^2-1|<\tfrac13(U_2^2+U_4^2).
\end{equation}
The determinant and the scalar curvature are invariant under rotations
of the orbit frame. Thus \eqref{e:speedtest} applies to both counts.}

{Choose an odd $M\ge2N+3$, $w=M+1/2$ and $\kappa=1/4$.
The last $N$ curvature centers belong to the right-hand family, at odd levels
$k_0=M-2(N-1),k_0+2,\ldots,M$, where $k_0\ge5$. Their preceding
frame center is at level $k_0-1$. On every intervening frame orbit and
Kasner endpoint $A_x=0$ and $\sqrt{A_t}$ is a half-integer. Hence
$|A_t-1|\ge3/4$. Choose the state accuracy so that
$|A_t-1|>1/2$ and $A_x<1/4$ near these flat states. This is possible
uniformly since the finite family of reference states and frame
orbits is bounded. Equation~\eqref{e:speedtest} excludes every such
point from being a center.}

\emph{At most one counted tube per curvature window.}
{Let $W$ now denote the reference parameter of one of the selected
windows. With $w_0=|W|$ and $D=w_0^2+4$, \eqref{e:refcur} gives
\[
 B_W(t)=\frac{72w_0^2}
  {(D\cosh(w_0t)-2w_0\sinh(w_0t))^2}.
\]
As $D>2w_0$, the denominator before squaring equals
$\sqrt{D^2-4w_0^2}\cosh(w_0(t-t_*))$. This gives}
{\begin{equation}\label{e:curvmax}
 B_W(t)=\frac{72w_0^2}{D^2-4w_0^2}
         \operatorname{sech}^2(w_0(t-t_*)),\qquad
 t_*=w_0^{-1}\operatorname{arctanh}(2w_0/D).
\end{equation}
In particular $B_W''(t_*)=-2w_0^2B_W(t_*)<0$. On any fixed window
containing $t_*$ in its interior, a small $C^2$ perturbation still
has exactly one maximum. Indeed, the second derivative stays negative
near $t_*$ and the first derivative keeps its strict signs on the two
remaining compact intervals.}

Fix a normal and let $t_m$ be the time of this maximum. Consider
any admissible tube with center $c$ in the window and reference
parameter $\widehat W$. If $c<t_m$ and its right endpoint $t_+$
satisfies $t_+\le t_m$, monotonicity and the tail estimate give
\begin{equation}\label{e:peak-exclusion}
 B(c)\le B(t_+)<\beta_{\widehat W}/4<7\beta_{\widehat W}/8<B(c),
\end{equation}
a contradiction. For $c>t_m$ the same argument applies to the left
endpoint on the decreasing branch. Every tube centered in this
window therefore contains $t_m$, so at most one belongs to a disjoint
family (Figure~\ref{f:onepeak}).

\begin{figure}[htbp]
\centering
\begin{tikzpicture}[color=figink,x=1.25cm,y=.89cm,font=\small,>=Latex]
  \draw[->] (0,0)--(6.65,0) node[right] {$t$};
  \draw[->] (0,0)--(0,2.7) node[above] {$B$};
  \draw[figprimary,thick,domain=.15:6.1,samples=70]
    plot (\x,{2.2*(2/(exp(.85*(\x-3))+exp(-.85*(\x-3))))^2});
  \draw[figgray,densely dashed] (3,-.91)--(3,2.22);
  \node[above] at (3,2.22) {$t_m$};
  \draw[figprimary,thick,|-|] (.6,-.39)--(4.85,-.39);
  \draw[figaccent,thick,dashed,|-|] (1.08,-.83)--(5.65,-.83);
  \foreach \xx/\yy/\t/\col in {2.2/-.39/c_1/figprimary,3.85/-.83/c_2/figaccent}{
    \draw[\col,densely dotted] (\xx,\yy)--(\xx,{2.2*(2/(exp(.85*(\xx-3))+exp(-.85*(\xx-3))))^2});
    \fill[\col] (\xx,{2.2*(2/(exp(.85*(\xx-3))+exp(-.85*(\xx-3))))^2}) circle (1.6pt);
    \node[anchor=east,\col] at (.49,\yy) {$\t$};
  }
\end{tikzpicture}
\caption{{Schematic time intervals of two proposed tubes
centered at $c_1$ and $c_2$. Each tube has lower curvature magnitude
on both tails than at its center. Both intervals must therefore
contain the peak time $t_m$.}}\label{f:onepeak}
\end{figure}
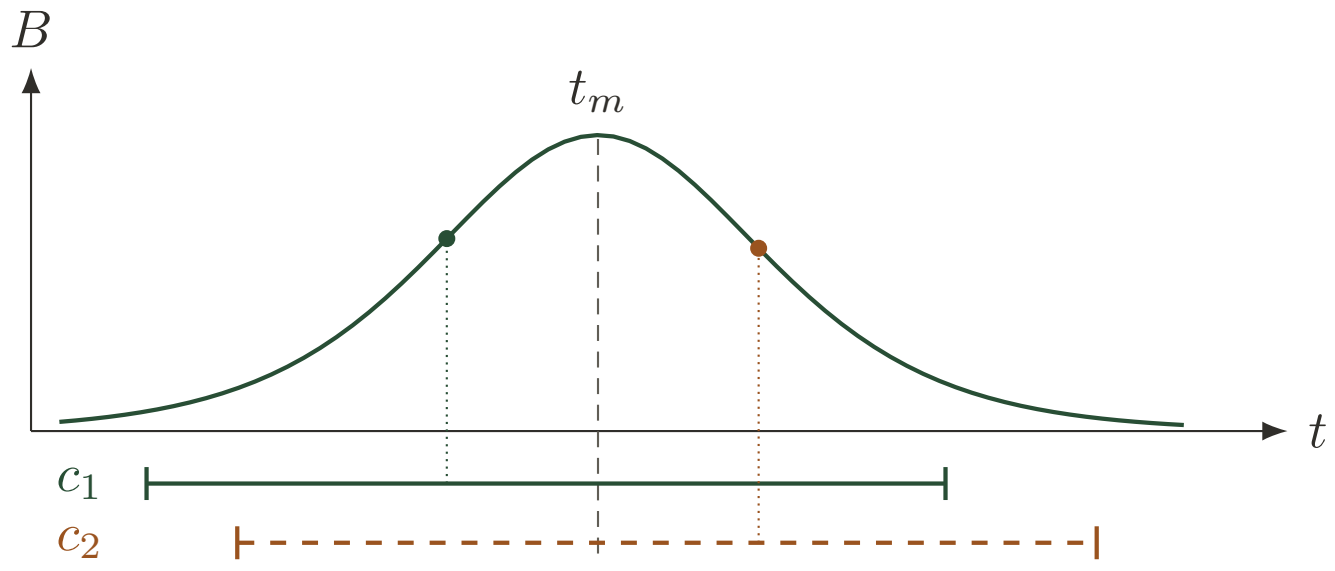

\emph{Cutting the chain in an incoming Kasner interval.}
Let $c_{\rm prev}=c_{k_0-1,+}$ and $c_{\rm first}=c_{k_0,+}$ be
the preceding frame center and the first retained curvature center.
Cut the chain at their midpoint,
\begin{equation}\label{e:cuttime}
 \tau_{\rm cut}=\tfrac12(c_\mathrm{prev}+c_\mathrm{first}).
\end{equation}
By \eqref{e:order}, $\tau_{\rm cut}$ and its distances from both
adjacent centers tend to infinity as $X\to\infty$. Let $V$ be the
incoming Kasner velocity of the first retained window. The second
line of \eqref{e:explicitproduct}
gives, on $|\varpi|\le1/2$ at the cut,
\begin{equation}\label{e:cutlim}
 Z_M(\tau_{\rm cut},X(1+\varpi))\longrightarrow K(V)
 \quad\text{in }C^m(\varpi).
\end{equation}
Indeed, each factor $p_{i,s}$ tends uniformly either to zero or to
infinity, since the distance to each outer center tends to infinity.
Its coefficient derivatives through order $m$ tend to zero by the
bounded positive-order logarithmic derivatives in the proof of
\eqref{e:pexpand}. The two errors in \eqref{e:explicitproduct} tend to
zero through that order. The limiting word is the Kasner word for
this gap in the proof of Proposition~\ref{t:chain}.
In particular $|V|\ne1$.

{Use the same $d,G,J_i$ and angular cutoff $\psi$ as in
Theorem~\ref{t:cover}. Fix a smooth $0\le\zeta\le1$ supported
compactly in $J_2$ and equal to one on $J_3$. Choose $\tau_b>b$
with $(1+3\rho)e^{-\tau_b}<d$. This time and the two cutoffs are
fixed independently of $X$. Choose $a_*,S,R_H$ for the retained
references as before. Take $A>4R_H+1$ containing all their maxima
from \eqref{e:curvmax}. Increase $A$ to obtain the fixed accuracy on
the gaps using \eqref{e:pexpand} and the exponential profile tails.
At the last endpoint the $U$ limit is within $4\alpha e^{-\alpha A}$
of $U^*$, $\alpha=1/2$. Increase $A$ further so that this error
times the fixed $H^m$ multiplication and extension constant for
$\zeta$ is below $\epsilon_*/2$. With $A$ now fixed choose $R_*>A+1$
and $\eta$ satisfying \eqref{e:etabnd}, then take $X$ large.}

In Lemma~\ref{t:scale} use $c=\tau_b-\tau_{\rm cut}$ and local
angle $\vartheta$ centered at zero. Thus $x=X+e^c\vartheta$ and
\[
 \mu_X=\frac{e^c}{X}\le e^{\tau_b}\frac{e^{-\tau_F}}{X}
       =O(X^{-\gamma}),\qquad \gamma=1-a_M/(w+M)>0 .
\]
Here $\tau_{\rm cut}>\tau_F$ for large $X$. The whole fixed interval
$|\vartheta|\le\pi$ therefore lies in the comparison strip. At $\tau_b$
compose the shifted local data and $\lambda$ with $\psi$, as in
Proposition~\ref{t:extend}. This gives smooth periodic constrained
Cauchy data. By \eqref{e:cutlim} and the chain rule, their state tends
in $H^m(\mathbb T^1)$ to $(V,0,0,0)$. In the two spatial components
the only extra factor is the fixed multiplier $\psi'$. Since
$(V,0,0,0)$ solves \eqref{e:syshyp}, the finite-time dependence
estimate in Step~1 of the proof of Theorem~\ref{t:stable} gives
convergence to this state in $C_tH^m$ on $[\tau_0,\tau_b]$. Thus
no eligible center can occur on $[b,\tau_b]$ for large $X$, by
\eqref{e:speedtest} and the strict gap margin. Evolving backwards
supplies the smooth constrained seed at $\tau_0$.

\emph{Comparison on the retained part of the chain.}
{At $\tau_b$ the periodic data agree with the local data on $J_1$.
All normals based in $\overline G$, their enlarged tubes and the
normals based in $\operatorname{supp}\zeta$ at
$T=c+c_{M,+}+A$ have their characteristic intervals at $\tau_b$
inside $J_1$. Equation~\eqref{e:coneflux} therefore transfers the
local solution to these sets. The whole interval from $\tau_{\rm cut}$
to $T-c$ lies in \eqref{e:region}. Proposition~\ref{t:windows} gives
centered convergence through $q+1$ derivatives on each retained
window, uniformly in the angular center. On the initial partial gap
and every subsequent gap, \eqref{e:pexpand} and the endpoint bound
in the proof of Proposition~\ref{t:chain} place the state within the
fixed accuracy of a Kasner endpoint. On intervening frame windows the
limit is a flat frame orbit. These approximations give
the strict bounds $|A_t-1|>1/2$ and $A_x<1/4$ for the seed on the gaps
and frame windows, for the chosen accuracy and sufficiently large $X$.
On each retained curvature window, $C^2$ convergence on the fixed
interval $[-A,A]$ preserves the unique maximum in \eqref{e:curvmax}.}

Use the common marking at $\tau_0$. On $[\tau_0,\tau_b]$ the state is
close in $C_tH^m$ to the constant state, so the transverse derivative
of the angle accumulated there is $o(1)$ by \eqref{e:phitau}.
On the protected normals from $\tau_b$ onward,
$|\partial_\theta Z|\le C\mu_X$ by Proposition~\ref{t:primest},
uniformly in the center. Over a tube centered at $t_j$, the later
transport contributes at most
$C\rho\mu_X(t_j-\tau_b)e^{-t_j}\le C\rho\mu_X e^{-\tau_b}$,
by the angle-integral estimate after \eqref{e:seedangular}.
Together with the early $o(1)$ this tends to zero. Apply
Proposition~\ref{t:compare} to obtain all $N$ selected comparisons
with strict error margins, spectral separation and strictly ordered
intervals. Their left endpoints lie after $\tau_b$ since the first
center diverges in shifted time relative to the cut. This certifies
at least $N$ eligible tubes entirely after the prescribed $b$.

\emph{Perturbations and the terminal exclusion.}
At $T$ the last-window profile converges to $C_{-\alpha}(A)$ in
$C^m$ in the angular coordinate on $\operatorname{supp}\zeta$.
Localize the first-order state by setting
\[
 \widetilde U(T)=U^*+\zeta\bigl(U(T)-U^*\bigr).
\]
Our choice of $A$ gives
$\|\widetilde U(T)-U^*\|_{H^m(\T^1)}<\epsilon_*$ for large $X$.
Step~2 of the proof of Theorem~\ref{t:stable} applies directly to
the first-order system \eqref{e:syshyp}. Since $\zeta=1$ on $J_3$,
the auxiliary and physical states agree there at $T$. Choose $X$ so
large that $e^{-T}<d$, the distance from $\overline G$ to the
complement of $J_3$. By \eqref{e:coneflux} the two solutions agree
on a neighborhood of $\overline G$ for every $\tau\ge T$.
Thus $|U|<1-\kappa/2$ and $K_\perp<0$ there. Step~3 gives the
nonflat Kasner geometry. The cutoff and restriction are bounded in
$H^m$, so the strong convergence and Lipschitz estimates of Step~2
pass to the arc.

Fix such an $X$. Since $m\ge q+2\ge6$, Step~1 of the proof of
Theorem~\ref{t:stable} gives continuous dependence in $C^2$ on the
finite slab. By compactness of $\overline G$ a single open
neighborhood preserves the strict tube
comparisons, the ordering of the intervals, the $C^2$ bounds at the
maxima and the strict upper bound on
$\|\widetilde U(T)-U^*\|_{H^m}$. Shrink it so that
\eqref{e:speedtest} still fails on $[b,\tau_b]$, the frame windows
and the intervening gaps.

Together with $K_\perp<0$ after $T$, these exclusions confine every
admissible center after $b$ to one of the $N$ retained curvature
windows. A disjoint family
uses each maximum at most once. The $N$ selected tubes attain this
bound on every normal in $G$. The neighborhood contains the smooth
constrained seed.
\end{proof}

\begin{proof}[Proof of Corollary~\ref{t:latecnt}]
{Use $b=b_-$ in the construction and take $\tau_b>b_+$.
There are no eligible centers from $b_-$ to $\tau_b$, and every one
of the $N$ certified tubes lies entirely after $\tau_b$. For a starting
time between $b_-$ and $b_+$ the same tubes give the lower bound,
and any disjoint family there is also a family after $b_-$.}
\end{proof}

\begin{remark}[Reflection and the uncovered interval]\label{t:foldlim}
{Another possible extension composes both potentials and their
velocities with a periodic triangular wave smoothed by an even kernel.
Reflection about each vertex preserves those data. Uniqueness of
the smooth evolution gives $P_\theta=Q_\theta=0$ there at every
regular time. Formula~\eqref{eq:scalars} gives $B=0$ identically on
the corresponding normals, excluding any center by
\eqref{e:coregap}.}
\end{remark}
\par\endgroup

\section{A fixed-axis lower bound on the whole circle}\label{sec:walls}

On a large arc the periodic extension preserves the Taub chain. At a
reflection point, however, both spatial derivatives of the orbit
potentials can vanish for all time. The spatial scalar curvature then
vanishes along that normal (Remark~\ref{t:foldlim}). To obtain bounces
on every normal we start with periodic circular-loop data. Two
curvature terms alternate in time, while their principal directions
rotate with \(\theta\). With \(N\) transitions of each sign, the
first Killing generator detects all \(N\) of at least one sign at
every \(\theta\).

\subsection{The circular-loop seed and its reflection law}

Let \(F=F(\tau)\) be the signed radial coordinate of a circular loop in
the hyperbolic target of the Gowdy equations. Introduce the periodic
one-forms
\[
 \omega^2=\cos\theta\,dy+\sin\theta\,dz,\qquad
 \omega^3=-\sin\theta\,dy+\cos\theta\,dz.
\]
The orbit metric and radial equation are
\begin{equation}\label{eq:loopode}
 g_{\rm orb}=e^{-\tau}\big(e^{F}(\omega^2)^2+e^{-F}(\omega^3)^2\big),
 \qquad F''=-2e^{-2\tau}\sinh(2F).
\end{equation}
The first diagonal entry of $e^\tau g_{\rm orb}$ is
$e^F\cos^2\theta+e^{-F}\sin^2\theta>0$. The determinant is one, so the
Gowdy potentials are smooth and periodic even when $F$ crosses zero.
In the target metric $dF^2+\sinh^2F\,d\Theta^2$, the angular coordinate
$\Theta=2\theta$ contributes
$-4e^{-2\tau}\sinh F\cosh F$ to $F''$, giving \eqref{eq:loopode}.
The radial and angular derivatives are orthogonal. Hence the momentum
density vanishes and
$\lambda'=-(F')^2-4e^{-2\tau}\sinh^2 F$.

Chru\'sciel studied this family in Appendix~B of \cite{chrusciel1991},
and Grubi\v{s}i\'c and Moncrief discussed its radial equation
\cite[\S2]{grubisicmoncrief1993}. Rendall identified the circular loops
as locally homogeneous Bianchi~VII$_0$ solutions. In the preprint
version of \cite[\S3]{rendall2012}, his areal time is \(e^{-\tau}\),
his angular frequency is \(2\), and equations (35), (37) and (38) give,
respectively, the constraint, the radial equation and the orbit metric.
The radial equation also has a Painlev\'e~III form
\cite{manojlovic2000}. Indeed, setting \(x=e^{-\tau}\) and \(h=e^F\)
gives \(F''=x^2 F_{xx}+x F_x\) and hence
\[
 h_{xx}=\frac{h_x^2}{h}-\frac{h_x}{x}-h^3+h^{-1}.
\]
Heinzle, Uggla and Lim describe finite chains ending in the stable
Kasner sector \cite[Fig.~7]{heinzle2012}. To identify the active orbit
axis at each transition we retain both exponential terms in
\eqref{eq:loopode}. This also lets us compare each window with the
Bianchi~II profile in Gowdy variables \cite[(27)]{lim2008} and control
the gaps between windows.

Write $p=F'$ and $a_\pm=e^{\pm F-\tau}$. We call $a_\pm$ the two wall
amplitudes. They satisfy $a_+a_-=e^{-2\tau}$ and
\begin{equation}\label{eq:wallflow}
 p'=-a_+^2+a_-^2,\qquad a_+'=(p-1)a_+,\qquad a_-'=(-p-1)a_- .
\end{equation}
Put $E=p^2+a_+^2+a_-^2$. Differentiation cancels the terms
containing $p a_\pm^2$ and gives
\begin{equation}\label{eq:wallenergy}
 E'=-2(a_+^2+a_-^2),\qquad -2E\le E'\le0.
\end{equation}
For $s<t$ this yields $E(t)\le E(s)\le e^{2(t-s)}E(t)$. The state
therefore stays bounded on finite intervals, and the solution extends
in both time directions.

We construct $K$ consecutive windows. For Theorem~\ref{th:circle-lower}
we will take $K=2N$, so that each orbit direction is active on $N$
windows.

\begin{proposition}[Finite circular-loop chain]\label{thm:walls}
Fix an integer $K\ge1$ and prescribe $F(T)=0$, $p(T)=2K-1/2$. For all sufficiently
large $T$ there are consecutive centers $c_1<\cdots<c_K$ after $T$
with $c_1-T\to\infty$ and $c_{j+1}-c_j\to\infty$ as $T\to\infty$.
Let $\sigma_j=(-1)^{j-1}$,
$v_j=2(K-j+1)-1/2$ and $w_j=v_j-1$. In coordinates $t=\tau-c_j$,
\begin{equation}\label{eq:wallprofile}
 (\sigma_j p,a_{\sigma_j},a_{-\sigma_j})
 \longrightarrow
 \big(1-w_j\tanh(w_jt),\ w_j\operatorname{sech}(w_jt),\ 0\big)
\end{equation}
in $C^l$ on every fixed compact interval, for every fixed $l$.
Set $s_{\rm f}=c_K+\sqrt T$. Given $\delta>0$, choose $A$ sufficiently
large and then $T$ sufficiently large. On $[T,s_{\rm f}]$ outside
the $K$ windows $|\tau-c_j|\le A$, the state $(p,a_+,a_-)$ is within
$\delta$ of the corresponding Kasner endpoint. The amplitudes vanish
at each such endpoint. The corresponding endpoint velocity is $v_1$
before the first window and $\sigma_j(2-v_j)$ after window $j$.
\end{proposition}

\begin{proof}
Start a passage at a zero $F(s)=0$ and choose $\sigma=\pm1$ so that
$f=\sigma F$ initially increases. Put $u=f'=\sigma p$,
$a=e^{f-\tau}$ and $d=e^{-f-\tau}$. The two amplitudes agree at $s$,
where $a=d=e^{-s}$, and satisfy $0<d\le a$ while $f\ge0$.

To relate the incoming and outgoing velocities we eliminate the
active term $a^2$. By \eqref{eq:wallenergy} and \eqref{eq:wallflow},
$E'-2u'=-4d^2$. Subtracting $2ad=2e^{-2\tau}$ from $E-2u+1$
leaves the amplitude term $(a-d)^2$, which vanishes whenever $F=0$.
We obtain
\begin{equation}\label{eq:wallpassage}
 \begin{aligned}
 u'&=-(a+d)(a-d),& (a-d)'&=u(a+d)-(a-d),\\
 \mathcal J&=(u-1)^2+(a-d)^2,&
 \mathcal J'&=4d(a-d).
 \end{aligned}
\end{equation}
Indeed $\mathcal J=E-2u+1-2e^{-2\tau}$ and
$\mathcal J'=4(e^{-2\tau}-d^2)$. Since $0\le d(a-d)\le e^{-2\tau}$,
integration from $s$ with $w_s=u(s)-1>0$ gives
\begin{equation}\label{eq:wallradius}
 w_s^2\le\mathcal J(t)\le w_s^2+2(e^{-2s}-e^{-2t})
 \qquad\bigl(f\ge0\ \text{on }[s,t]\bigr).
\end{equation}
This bound is uniform in the length of the passage.

\emph{One reflection.}
Follow the interval $f>0$ starting at $s$ until the first return to
$f=0$, or to infinity if there is no return. On this interval
$u'=-(a+d)(a-d)<0$. While $u\ge1$, the inequality $f'\ge1$
prevents a return. Nor can $u\ge1$ persist indefinitely, since then
$a'=(u-1)a\ge0$ would contradict
$2\int_s^\infty a^2\le E(s)$ from \eqref{eq:wallenergy}. Thus $u$
crosses $1$ exactly once, at a time $c$ when $a$ reaches its maximum.

Write $\widehat u$ for the outgoing velocity. At a finite return
$a-d=0$. If the passage lasts forever, $u$ converges by monotonicity
and the energy bound, while the decreasing, square-integrable
amplitude $a$ tends to zero. Hence $0\le a-d\le a\to0$ in this case too.
In either case $\widehat u<1$ and
$\mathcal J_{\rm out}=(1-\widehat u)^2$. Since $\mathcal J'>0$
in the interior, \eqref{eq:wallradius} implies $1-\widehat u\ge w_s$
and bounds the error in the reflection law by
\begin{equation}\label{eq:reflectionerror}
 0<e:=2-u(s)-\widehat u
 =\frac{\mathcal J_{\rm out}-w_s^2}{1-\widehat u+w_s}
 \le\frac{e^{-2s}}{w_s}.
\end{equation}
If $u(s)>2$, then $\widehat u=2-u(s)-e<0$. An infinite passage
would force $f'=u$ to stay below a negative constant for all large
times. Hence $f$ returns to zero in finite time.

\emph{The number of returns.}
Let $s_j$ be the starting time of passage $j$, with incoming signed
velocity $u_j$ and error $e_j$ from \eqref{eq:reflectionerror}.
Initially $s_1=T$ and $u_1=v_1$. At each return the sign reverses,
so $u_{j+1}=-\widehat u_j=u_j-2+e_j$.
Thus $u_j=v_j+\sum_{i<j}e_i$ for every passage reached.
For $j<K$ we have $u_j\ge v_j\ge7/2$, which forces the next return.
For all $j\le K$, $u_j-1\ge1/2$ and $s_j\ge T$, hence
$0<e_j\le2e^{-2T}$. In particular
$3/2\le u_K\le3/2+2(K-1)e^{-2T}$.
Choose $T$ large enough that $(u_K-1)^2+2e^{-2s_K}<(3/4)^2$.
Then \eqref{eq:wallradius} gives $f'=u>1/4$ on the last
passage. This precludes a further return.

\emph{The centered profiles.}
At $c$ the radius bound gives $w_s\le a(c)-d(c)\le
\sqrt{w_s^2+2e^{-2s}}$, and $d(c)\le e^{-c}$.
Since $a(s)=e^{-s}$ and $a'/a=u-1\le w_s$, we also have
\begin{equation}\label{eq:centerseparation}
 w_s\le a(c)\le e^{-s+w_s(c-s)},\qquad
 c-s\ge\frac{s+\log w_s}{w_s}.
\end{equation}
On passage $j$ we have $w_s\to w_j>0$. Thus $c_j-s_j\to\infty$,
which gives the stated separations since $s_{j+1}>c_j$. At $c_j$
the data $(u,a,d)$ tend to $(1,w_j,0)$. The limiting system has
$d=0$, $(u-1)^2+a^2=w_j^2$ and $u'=(u-1)^2-w_j^2$.
Solving with $u(0)=1$ gives \eqref{eq:wallprofile}. Smooth dependence
in \eqref{eq:wallflow} gives convergence with all derivatives on
each fixed centered interval. The limiting $a$ has a positive minimum
there, so $a>d$ on the entire interval for large $T$. Thus the interval
lies in passage $j$.

\emph{Control between windows.}
The gaps grow with $T$, but monotonicity reduces their estimates to
the two window endpoints. On a passage $d\le a$, $u$ decreases,
and $a$ increases up to $c$ and decreases thereafter. Together with
\eqref{eq:wallradius} this gives
\[
\begin{array}{lll}
 t\le c-A: &u(c-A)\le u(t)\le1+w_s, &a(t)\le a(c-A),\\[2pt]
 t\ge c+A: &1-\sqrt{w_s^2+2e^{-2s}}\le u(t)\le u(c+A), &a(t)\le a(c+A).
\end{array}
\]
At $c\mp A$, \eqref{eq:wallprofile} gives the limits
$w_j\operatorname{sech}(w_jA)$ for $a$ and
$1\pm w_j\tanh(w_jA)$ for $u$. Choose $A$ large enough for the
finitely many $w_j$, then $T$ large enough for the profile estimates
and the convergence $w_s\to w_j$. The bounds cover each gap since
successive passages meet at $F=0$. On the final passage the outgoing
bounds hold for all $t\ge c_K+A$, in particular at $s_{\rm f}$.
\end{proof}

We will perturb the seed on a finite slab and propagate the resulting
estimates up to the singularity. The exit slice $s_{\rm f}$ provides
the small data for this last step.

\begin{lemma}[Terminal data of the seed]\label{lem:terminal}
At the exit of Proposition~\ref{thm:walls}, as $T\to\infty$,
\[
 \sigma_Kp(s_{\rm f})\to\tfrac12,\qquad
 a_\pm(s_{\rm f})\to0,\qquad \sigma_K F(s_{\rm f})\to+\infty .
\]
For large $T$ the velocity has a limit $p_\infty$ with
$1/4<|p_\infty|<3/4$ and
\[
 0<\tfrac12-\sigma_K p_\infty\le 2K e^{-2T}.
\]
\end{lemma}
\begin{proof}
For any fixed gap tolerance, $s_{\rm f}-c_K=\sqrt T$
eventually exceeds the corresponding $A$ in Proposition~\ref{thm:walls}.
The uniform outgoing estimate gives $\sigma_Kp(s_{\rm f})\to1/2$
and $a_\pm(s_{\rm f})\to0$. The proof of that proposition gives
$f'>1/4$ throughout the last passage. Its starting slice $s$
satisfies $f(s)=0$, so $f(s_{\rm f})>(s_{\rm f}-s)/4\to\infty$.
At its infinite endpoint \eqref{eq:reflectionerror} and
$u_K=v_K+\sum_{i<K}e_i$ give
\[
 \sigma_Kp_\infty=2-u_K-e_K=\tfrac12-\sum_{i=1}^K e_i .
\]
The claim follows from $0<e_i\le2e^{-2T}$.
\end{proof}

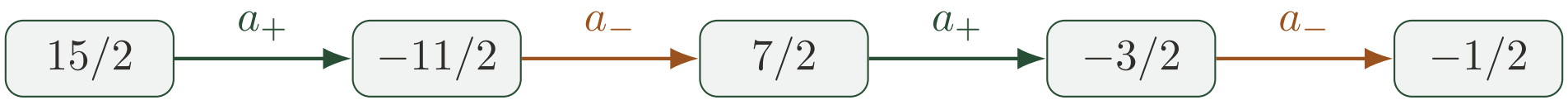
\begin{figure}[htb]
\centering
\begin{tikzpicture}[color=figink,x=0.93cm,y=1cm,>=Latex,every node/.style={font=\small}]
\foreach \x/\v in {0/{15/2},3/{-11/2},6/{7/2},9/{-3/2},12/{-1/2}}{
 \node[draw=figprimary,fill=figprimary!7,rounded corners,minimum width=1.35cm,minimum height=.60cm] (p\x) at (\x,0) {$\v$};}
\foreach \i/\j/\col/\wall in {0/3/figprimary/{a_+},3/6/figaccent/{a_-},6/9/figprimary/{a_+},9/12/figaccent/{a_-}}{
 \draw[\col,thick,->] (p\i)--(p\j) node[midway,above] {$\wall$};}
\end{tikzpicture}
\caption{The four successive reflections for \(K=4\). The labels above the arrows indicate the active curvature term.}\label{fig:chain}
\end{figure}

For \(K=4\), Figure~\ref{fig:chain} shows the limiting velocities in
the original coframe. The last reflection preserves the sign of \(p\).

\subsection{Comparison on a tube of positive width}\label{sec:frames}
Homogeneity makes the tensor components independent of \(\theta\) in
a principal frame. Transporting the Killing marking introduces an
angle that varies with \(\theta\). To use one rotation on a whole
tube, we estimate how far these two frames turn relative to each other
across its width.

\subsubsection{The state in a fixed Killing basis}
For wall $j$ use its label $\sigma=\sigma_j$ and put
$f=\sigma F$, $u=\sigma p$, $a=e^{f-\tau}$ and $d=e^{-f-\tau}$.
For $\sigma=-1$ the oriented exchange
$(\omega^2,\omega^3)\mapsto(\omega^3,-\omega^2)$ shifts their angle
by $\pi/2$. In either case the principal scale factors are
$e^{(f-\tau)/2}$ and $e^{(-f-\tau)/2}$ in that order.
Since the lapse is spatially constant and the temporal brackets are
diagonal, the principal orthonormal frame is Fermi--Walker transported
along each normal. Logarithmic differentiation of the scale factors
gives
\begin{equation}\label{eq:principal}
 \chi=\frac{3+u^2+(a-d)^2}{6},\qquad
 \mathsf K=\operatorname{diag}\left(3-\frac2\chi,\frac{1-u}{\chi},\frac{1+u}{\chi}\right)
\end{equation}
in this frame. Denote its vectors in the next formula by $E_i$.
The spatial brackets are
\begin{equation}\label{eq:bracket}
 H^{-1}[E_1,E_3]=-\frac{2a}{\chi}E_2,\qquad
 H^{-1}[E_1,E_2]= \frac{2d}{\chi}E_3,\qquad [E_2,E_3]=0 .
\end{equation}
Indeed the rotating forms obey $d\omega^2=d\theta\wedge\omega^3$
and $d\omega^3=-d\theta\wedge\omega^2$ for either choice of sign.
Thus the active term $a$ enters the first bracket with the same
sign at every wall.

To express the state $U$ in the Killing basis, remove the area
factor and write $M=e^\tau g_{\rm orb}$. Take $X=\partial_\tau$
or $e^{-\tau}\partial_\theta$ and differentiate $M$ in fixed Killing
coordinates. In the aligned $M$-orthonormal coframe
$\eta^2=e^{P/2}(dy+Q\,dz)$, $\eta^3=e^{-P/2}dz$, the matrix of
this derivative is
\[
  [XM]_{\rm al}=\begin{pmatrix}XP&e^PXQ\\e^PXQ&-XP\end{pmatrix}.
\]
Indeed $X\eta^2=(XP)\eta^2/2+e^P(XQ)\eta^3$ and
$X\eta^3=-(XP)\eta^3/2$. In the signed principal coframe of
\eqref{eq:loopode} the matrices for the two choices of $X$ are
\[
 u\begin{pmatrix}1&0\\0&-1\end{pmatrix},
 \qquad (a-d)\begin{pmatrix}0&1\\1&0\end{pmatrix}.
\]
For the second matrix, differentiating the two rotating forms gives
the off-diagonal entry $e^{-\tau}(e^f-e^{-f})=a-d$.

Let $\alpha$ denote the angle of the first generator relative to
$(\partial_y,\partial_z)$ in the coordinate plane. We use $\alpha=0$
for the original basis and $\alpha=\pi/2$ for
$(\partial_z,-\partial_y)$. Put $\beta=\theta+(1-\sigma)\pi/4-\alpha$.
In the signed principal frame this generator is proportional to
$(e^{f/2}\cos\beta,-e^{-f/2}\sin\beta)$.
If $\gamma$ denotes its angle, a principal matrix $A$ becomes
$R_\gamma^t A R_\gamma$ in the aligned frame, where $R_\gamma$ is the
plane rotation through $\gamma$.
Taking the first row of each matrix gives
\begin{equation}\label{eq:angle-state}
 (U_1,U_3)=u\big(\cos(2\gamma),-\sin(2\gamma)\big),\qquad
 (U_2,U_4)=(a-d)\big(\sin(2\gamma),\cos(2\gamma)\big).
\end{equation}
In particular $|U|^2=u^2+(a-d)^2$.
On $|\cos\beta|\ge d_0>0$, write $\zeta=e^{-f}\tan\beta$.
For $f\ge0$ the two factors are
\begin{equation}\label{eq:angle-bound}
 (\cos(2\gamma),\sin(2\gamma))
  =\frac{(1-\zeta^2,-2\zeta)}{1+\zeta^2}
  =(1,0)+O_{C^l_\theta}(e^{-f}).
\end{equation}
Every angular derivative of $\zeta$ through fixed order $l$ is
$O_{l,d_0}(e^{-f})$, and the displayed rational functions are smooth
on the resulting bounded range.

To pass from a single normal to a full tube, use the local
Bianchi~VII$_0$ symmetry \cite[\S3]{rendall2012}. On the covering
space, write $\mathbf y=(y,z)^t$. The maps
\[
 (\tau,\theta,\mathbf y)\longmapsto
 (\tau,\theta+h,R_h\mathbf y+\mathbf v)
\]
preserve the rotating coframe in \eqref{eq:loopode}. The lapse depends
only on $\tau$, so these maps are isometries preserving the signed
principal frame. In that frame all components of $\mathfrak C_q$ are
spatially constant.

On a window $|\tau-c_j|\le A$ take $\alpha=0$ and choose the normal
where $\beta=0$. The aligned and signed principal frames coincide
on this normal. Moreover $f=\tau+\log a\to+\infty$
uniformly on the window, since the limiting active amplitude in
\eqref{eq:wallprofile} has a positive minimum there.
Equations~\eqref{eq:angle-state} and \eqref{eq:angle-bound} on
$|\beta|<\pi/4$ give $U\to U_{w_j}$ through $q+1$ angular derivatives,
uniformly in time. In particular $Y^b U\to0$ for $1\le b\le q+1$,
where $Y=e^{-\tau}\partial_\theta$.

By \eqref{e:jetdep}, each component of the aligned array is a smooth
function of $(U,YU,\ldots,Y^{q+1}U)$. On the chosen normal the limit
is therefore the Bianchi~II array with parameter $+w_j$ for either
sign of the wall. The reference state $U_{w_j}(t)$ is also spatially
constant. The convergence in the principal frame thus holds throughout
the tube.

For comparison at equal Hubble times, integrate $\chi/2$ from
$\tau=c_j$ as in \eqref{e:sc}. By \eqref{eq:principal} the clocks
converge uniformly at equal areal offsets. Their derivatives are at
least $1/4$, so the inverse clocks converge uniformly on $|r|\le S+L$
provided $A>4(S+L)$.

\subsubsection{Rotation of the Killing axes}
Keep the original principal frame ($\sigma=+1$) at all times. At a
negative wall the signed frame differs by a quarter turn. In the
original principal frame the first generator $\partial_y$ has the
direction
\[
 (e^{F/2}\cos\theta,-e^{-F/2}\sin\theta).
\]
Let \(\gamma_0(\theta)\) be its angle on the marking slice, with a
continuous local choice of argument. Both the principal and the marked
frames are Fermi--Walker transported, so their relative angle along
each normal stays equal to \(\gamma_0(\theta)\). Differentiating the
argument gives
\[
 |\gamma_0'(\theta)|
  =\big(e^{F_0}\cos^2\theta+e^{-F_0}\sin^2\theta\big)^{-1}
  \le e^{|F_0|},\qquad F_0=F(\tau_0).
\]
For $T\ge\tau_0$, \eqref{eq:wallenergy} bounds
$e^{2|F_0|-2\tau_0}$ by $E(\tau_0)\le e^{2(T-\tau_0)}E(T)$.
Since $E(T)=(2K-1/2)^2+2e^{-2T}$, the variation of the angle from the
central normal at $\theta_*$ to any normal in the tube satisfies
\[
 \bigl|\gamma_0(\theta)-\gamma_0(\theta_*)\bigr|
 \le e^{|F_0|}\frac{2\rho e^{-c_j}}{\chi_{w_j}^0}
 \le C_{K,\rho} e^{T-c_j}.
\]
By \eqref{eq:centerseparation} with $s=T$,
$e^{T-c_j}\le e^{T-c_1}\le w_1^{-1/w_1}e^{-T/w_1}$.

For the unmarked comparison, match the signed principal frame on the
central normal and keep that rotation on the whole tube. The preceding
estimate bounds the remaining angular error uniformly in the central
normal. Telescoping the action of a rotation on the $r$ indices of a
tensor, including the derivative indices, bounds the change in Euclidean
norm by $r$ times the angle times the tensor norm. Thus $d^\orb\to0$
uniformly on all $K$ selected tubes.

For the center-fixed comparison the prescribed first generator has
$\alpha=0$. Its angle to the signed principal axis at the center has
tangent $-e^{-f(c_j)}\tan\beta$. We can measure that angle modulo
$\pi$ since the isometry $(y,z)\mapsto(-y,-z)$ preserves the reference
array. On $|\cos\beta|\ge d_0>0$ the additional angular error is
$O(e^{-f(c_j)}/d_0)$. Thus we obtain uniform comparison
on the sectors
\[
 \sigma_j=+1:\quad |\cos\theta|\ge d_0,\qquad
 \sigma_j=-1:\quad |\sin\theta|\ge d_0 .
\]

\begin{figure}[htb]
\centering
\begin{tikzpicture}[color=figink,x=1cm,y=1cm,>=Latex,font=\small]
\draw[figgray] (0,0) circle (1.08);
\foreach \a in {-45,135} {\draw[figprimary,line width=3pt] (\a:1.10) arc (\a:\a+90:1.10);}
\foreach \a in {45,225} {
  \draw[figaccent,thin] (\a:1.06) arc (\a:\a+90:1.06);
  \draw[figaccent,line width=3pt,dash pattern=on 3.5pt off 1.6pt] (\a:1.06) arc (\a:\a+90:1.06);
}
\node[align=center] at (0,0) {$K=2N$};
\node[below,align=center] at (0,-1.2) {$N$ marked tubes\\at every normal};
\begin{scope}[xshift=6cm]
\draw[figgray] (0,0) circle (1.08);
\foreach \a in {0,90,180,270}{\draw[figprimary,line width=3pt] (\a+13:1.08) arc (\a+13:\a+77:1.08);}
\fill[figaccent] (90:1.08) circle (2.8pt);
\fill[figaccent] (0:1.08) circle (2.8pt);
\node[above,font=\footnotesize] at (90:1.11) {$\pi/2$};
\node[right,font=\footnotesize] at (0:1.11) {$0$};
\node[align=center] at (0,0) {$K=N$};
\node[below,align=center] at (0,-1.2) {$N$ unmarked tubes everywhere\\$N$ marked tubes on $G_d$};
\end{scope}
\end{tikzpicture}
\caption[Angular sectors for the two counts]{For \(K=2N\), the solid arcs detect the positive walls and the dashed arcs the negative walls. Both sectors include their endpoints. For \(K=N\), the four thick arcs form \(G_d\). Only positive walls can contribute to the center-fixed count at \(0\), and only negative walls at \(\pi/2\).}\label{fig:sectors}
\end{figure}
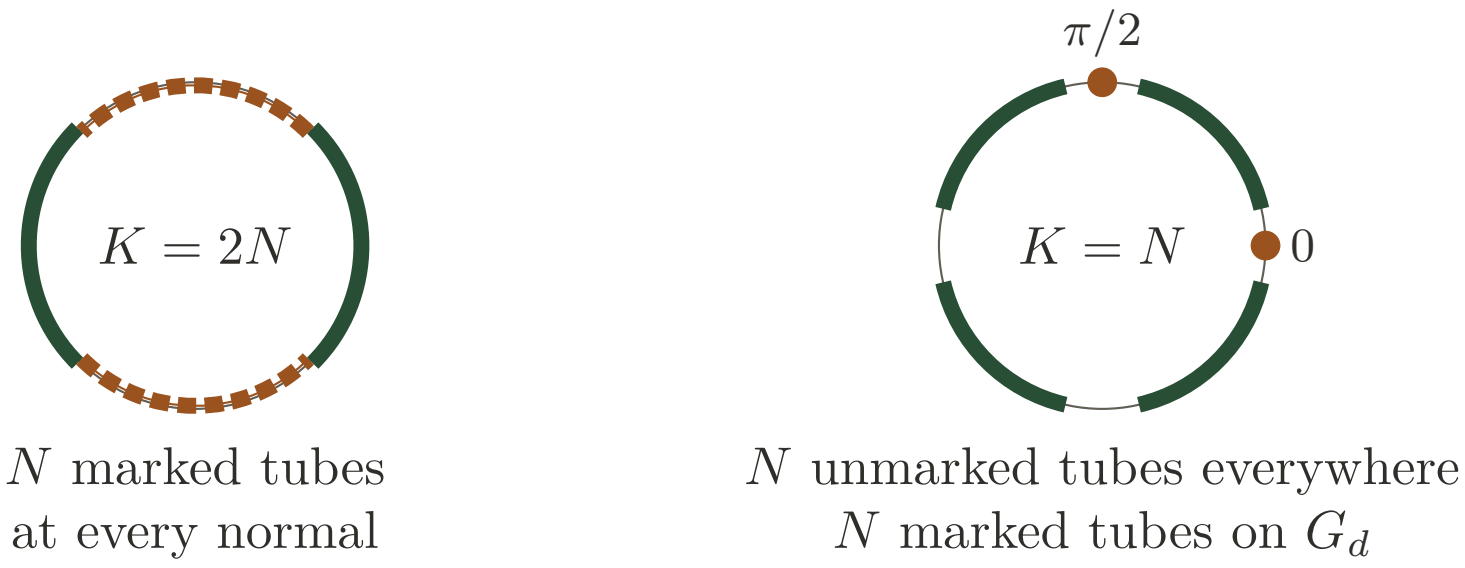

With \(K=2N\) and \(d_0=1/\sqrt2\), the two closed sectors cover the
circle and each carries \(N\) center-fixed comparisons
(Figure~\ref{fig:sectors}). With \(K=N\), every normal has \(N\)
unmarked comparisons. For \(d_0=d\) with \(0<d<1/\sqrt2\), all
\(N\) also pass the center-fixed test on the intersection \(G_d\).

The limiting Kasner velocities are \(1\pm w_j\). By
\eqref{e:spectralgap}, equality of the smallest exponents would
require \(w_j\in\{\sqrt5-1,\sqrt5+1\}\), whereas every \(w_j\)
is a half-integer. Choose \(S\) large enough for the reference
tails to satisfy \eqref{e:tailcrt} and retain this spectral gap.
Then fix \(A>4(S+L)\) and take \(T\) large. Uniform convergence and
\eqref{eq:centerseparation} give strict comparisons on disjoint
time intervals after \(T\), with distinct unordered spectra on
opposite tails.

\subsection{Persistence and the terminal Kasner regime}\label{sec:stability}
After the last window we want to apply the low-velocity estimate
of Section~\ref{s:stabil} near $U^*=(1/2,0,0,0)$. A single Killing
basis poses a difficulty. Where its first generator is perpendicular
to the expanding principal direction of the area-normalized orbit
metric, \eqref{eq:angle-state} gives $U_1=-u$ instead of $u$.
Two fixed bases suffice to keep the limiting signed velocity in
the low-velocity range on a cover of the circle
\cite{ringstrom2004expansions,ringstromvelocity,chaechrusciel2004}.

At the exit $s_{\rm f}$ take $\sigma=\sigma_K$ and use
the same two fixed Killing bases as on the windows. For
$\alpha=0,\pi/2$ put
\[
 I_\alpha=\{|\cos\beta|>2/3\},\qquad
 I'_\alpha=\{|\cos\beta|>1/2\}.
\]
The $I_\alpha$ cover the circle, since one of the two absolute
projections is always at least $1/\sqrt2$. Moreover
$\overline I_\alpha\subset I'_\alpha$ with a fixed positive margin.
By Lemma~\ref{lem:terminal}, $u\to1/2$, $a+d\to0$ and $f\to+\infty$.
Equations~\eqref{eq:angle-state} and~\eqref{eq:angle-bound} give,
on each $I'_\alpha$,
\[
 \|U(s_{\rm f})-U^*\|_{C^m}
 \le C_m\bigl(|u-1/2|+|u|e^{-f}+|a-d|\bigr)\longrightarrow0 .
\]
We first perturb the solution up to $s_{\rm f}$ in the original
Killing basis, then use these two charts for the terminal estimates.
In either chart $U$ satisfies \eqref{e:syshyp}.
Step~1 of the proof of Theorem~\ref{t:stable} gives continuous
dependence in \(C_\tau H^m_\theta\) on this finite slab.
Substituting for time derivatives in the system and using Sobolev
embedding gives uniform control of mixed derivatives through order
\(m-1\). Since \(m-1\ge q+1\), Proposition~\ref{t:compare} controls
the comparison error, including the central clock and the transported
angles. Thus the strict comparisons persist for nearby data. For
\(d^\orb\) we can keep the rotation chosen for the seed.

For the subsequent evolution put \(z=U-U^*\) and
\(z_{\rm damp}=(U_2,U_3,U_4)\). The energy estimate \eqref{e:stabeng} becomes
\[
 \frac{d}{d\tau}\|z\|_{H^m}^2+2\kappa\|z_{\rm damp}\|_{H^m}^2
 \le C_m\|z\|_{H^m}\|z_{\rm damp}\|_{H^m}^2,\qquad \kappa=\tfrac14.
\]
The estimate is uniform in the initial time. Indeed, the transport
matrix \(J(x_1,x_2,x_3,x_4)=(x_2,x_1,x_4,x_3)\) is symmetric. For
smooth data periodicity gives, for \(j\le m\),
\[
 2\int_{\T^1} \partial_\theta^j z\cdot J\partial_\theta^{j+1}z\,d\theta
 =\int_{\T^1}\partial_\theta\bigl(\partial_\theta^j z\cdot
 J\partial_\theta^j z\bigr)\,d\theta=0 .
\]
The resulting estimate extends to \(H^m\) by continuity on finite
slabs. The linear damping rates at \(U^*\) are \(1,1/2,1/2\). Each nonlinear
energy term contains two damped factors, so for small initial
\(\|z\|_{H^m}\) the damping absorbs the right-hand side and the
solution stays small.

Choose a smooth cutoff supported in \(I'_\alpha\) and equal to one
near \(\overline I_\alpha\). Multiply \(U(s_{\rm f})-U^*\) by the
cutoff, extend the product by zero to the circle, and add \(U^*\).
For large \(T\) this auxiliary state lies strictly inside the small
\(H^m\) ball. The energy estimate applies directly to the first-order
system. By \eqref{e:coneflux}, the auxiliary and physical states agree
on \(\overline I_\alpha\) for all \(\tau\ge s_{\rm f}\), since the
total angular displacement of a characteristic is at most
\(\int_{s_{\rm f}}^\infty e^{-\tau}\,d\tau=e^{-s_{\rm f}}\), smaller
than the margin of agreement on the exit slice.

Finite-time dependence up to \(s_{\rm f}\) preserves strict smallness
in both charts on a single relatively open neighborhood of the smooth
seed in \(\mathcal X^m_{\rm vac}\). On each arc, Steps~2--3 of the
proof of Theorem~\ref{t:stable} give a limiting velocity
\(V\in[\kappa/2,1-\kappa/2]\) depending continuously on the data,
exponential convergence in \(H^{m-1}\), and local Kasner asymptotics
for the physical solution.

Let \(\ell\) denote the remaining proper time on a normal. In each chart it is finite
and the Kasner exponents are \((V^2-1,2(1-V),2(1+V))/(V^2+3)\). The curvature formula
\eqref{e:kretsch} gives
\[
 \lim_{\tau\to\infty}\ell^4R_{abcd}R^{abcd}
 =\frac{64(1-V^2)^2}{(V^2+3)^3}>0 .
\]
Moreover, uniform smallness about \(U^*\) gives \(|U|<1\), so
\eqref{eq:scalars} yields \(K_\perp=3(|U|^2-1)/(|U|^2+3)<0\).
The Kretschmann scalar and \(K_\perp\) agree on chart overlaps.
Thus the curvature diverges along every normal as \(\ell\to0\), and
\eqref{e:coregap} excludes all centers at or after \(s_{\rm f}\).

\subsection{Proof of the fixed-axis lower bound}
\begin{proof}[Proof of Theorem~\ref{th:circle-lower}]
Take \(K=2N\) and choose \(T>b\) sufficiently large. The two closed
sectors in Subsection~\ref{sec:frames} are compact, so the uniform
comparison bounds persist on a single data neighborhood. This gives
\(N\) disjoint center-fixed tubes on every normal.

For the upper bound, fix a normal and normalize its Hubble clock by
$s(b)=0$. Every admissible center occurs before $s_{\rm f}$, so the
incoming halves of $n\ge1$ disjoint tubes lie in $[b,s_{\rm f}]$.
Applying \eqref{e:incominglength} gives
\[
 nL<\sum_{j=1}^n(S_j+L)\le s(s_{\rm f})
     =\int_b^{s_{\rm f}}\frac{3+|U|^2}{12}\,d\tau .
\]
Finite-time dependence bounds this integral uniformly in the data
and the normal.
\end{proof}

\section{Exact whole-circle counts and the Killing marking}\label{sec:counts}

With \(K=N\), every normal already has \(N\) disjoint unmarked
tubes. Two facts give the reverse bound. The determinant of the orbit
block of \(\mathsf K\) excludes centers in the gaps, and the single
curvature maximum in each window forces all tubes centered there to
overlap. Both tests are invariant under orbit-plane rotations.

\subsection{A disjoint family uses each window at most once}
\begin{proof}[Proof of Theorem~\ref{th:circle-exact}]
Take $K=N$ and $T=b$. Put $A_t=U_1^2+U_3^2$ and
$A_x=U_2^2+U_4^2$. The necessary center condition
\eqref{e:speedtest} applies to either comparison, since the orbit
determinant $(1-A_t)/\chi^2$ from \eqref{e:normk} and the curvature
$B=2A_x/\chi^2$ from \eqref{eq:scalars} are rotation invariant. Thus every center satisfies
$|A_t-1|<A_x/3$. On the seed \eqref{eq:angle-state} reduces this
condition to
\begin{equation}\label{eq:speedtest}
 |p^2-1|<\tfrac13(a_+-a_-)^2 .
\end{equation}
At every limiting Kasner endpoint \(|p^2-1|\ge3/4\) and \(A_x=0\).
Choose the tolerance in Proposition~\ref{thm:walls} so that
\(|A_t-1|>1/2\) and \(A_x<1/4\) throughout the gaps, including the
intervals adjacent to \(T\) and \(s_{\rm f}\). Take \(A\) large
enough for this tolerance, the comparison tails and the curvature
peaks below, then take \(T\) large. Finite-time dependence preserves
these strict bounds in the variables \((A_t,A_x)\) on a common data
neighborhood. Subsection~\ref{sec:stability} excludes centers after
\(s_{\rm f}\). Every eligible center therefore lies in a selected window.

On the $j$th window the limiting curvature profile is
\eqref{e:curvmax} with $w_0=w_j$. Its unique maximum occurs at
$t_*=w_j^{-1}\operatorname{arctanh}(2w_j/(w_j^2+4))$ and satisfies
$B_W''(t_*)=-2w_j^2B_W(t_*)<0$. Proposition~\ref{thm:walls} and
finite-time dependence give $C^2$ closeness to this profile uniformly
on the circle. The second derivative stays negative near $t_*$, and
the first derivative retains its sign on either side of this
neighborhood. Each normal therefore has a unique maximum in the window.

The argument of \eqref{e:peak-exclusion} uses only the central and
tail bounds on $B$, which hold for unmarked tubes as well. Every
tube centered in this window contains the maximum on its normal.
A disjoint family thus has at most $N$ members. The $N$ selected
tubes attain this bound, and Subsection~\ref{sec:stability} gives
the terminal conclusion.
\end{proof}

\subsection{The first Killing generator and the marked count}

The scalar curvature counts windows without distinguishing the two
orbit axes. To see which windows admit a center-fixed comparison,
we use the spatial Ricci curvature along the first Killing generator.

\begin{proof}[Proof of Corollary~\ref{th:gap}]
Fix $0<d<1/\sqrt2$. Choose the $K=N$ seed of
Theorem~\ref{th:circle-exact} with $T=b$ large enough for the
center-fixed comparisons on $G_d$ in Subsection~\ref{sec:frames}.
Write
$Z=\partial_y/|\partial_y|$ and
$\mathcal R_Z=H^{-2}{}^{(3)}\!\operatorname{Ric}(Z,Z)$.
The center-fixed identification sends the first Killing axis of the
reference to $Z$ at the center of the tube.

To compute this component on a homogeneous slice, write
$[E_i,E_j]=H n_k E_k$ for cyclic $(i,j,k)$ in an oriented
orthonormal frame. The Hubble factor is spatially constant here.
For these brackets the Ricci tensor is diagonal with
$H^{-2}{}^{(3)}\!\operatorname{Ric}_{ii}
=(n_i^2-(n_j-n_k)^2)/2$
\cite[Theorem~4.3]{milnor1976}. In \eqref{eq:bracket} the three
coefficients are $(0,2a_\sigma/\chi,2a_{-\sigma}/\chi)$ on a wall
of sign $\sigma$. The two orbit Ricci eigenvalues are therefore
$\pm2(a_\sigma^2-a_{-\sigma}^2)/\chi^2$. If $Z$ makes
angle $\gamma$ with the first signed principal axis,
\[
 \mathcal R_Z=\frac{2(a_\sigma^2-a_{-\sigma}^2)}{\chi^2}\cos(2\gamma).
\]
For the Bianchi~II reference the inactive coefficient vanishes.
At its center the aligned first Killing axis is the active axis and
$\mathcal R_Z=2w^2/(\chi_W^0)^2=\beta_W$, for either sign of $W$.
For any spatial curvature tensor its Ricci component along a unit
axis is the sum of two sectional components in an adapted frame.
Thus Cauchy--Schwarz and \eqref{eq:tol} give the necessary test
\begin{equation}\label{eq:axis}
 |\mathcal R_Z-\beta_W|<\sqrt2\,a_W,\qquad
 \mathcal R_Z>(1-\sqrt2/24)\beta_W>0 .
\end{equation}

On every closed window of half-width $A$, \eqref{eq:wallprofile}
gives $a_\sigma>a_{-\sigma}$ for sufficiently large $T=b$. Let
$M_f$ be the maximum of $f=\sigma F$ over these windows, taking the
corresponding sign on each. At a negative wall $Z$ lies along the
inactive principal axis at $\theta=0$, and at a positive wall it does
so at $\theta=\pi/2$. In each case write $h$ for the displacement
from that angle. Then $\beta=\pi/2+h$ modulo $\pi$, and the principal
components of $Z$ in Subsection~\ref{sec:frames} give
\[
 \cos(2\gamma)=\frac{e^{2f}\tan^2h-1}{e^{2f}\tan^2h+1}
 \le-\frac35
 \qquad\text{if}\qquad |\tan h|\le\tfrac12e^{-M_f}.
\]
Since $a_\sigma>a_{-\sigma}$, the Ricci formula gives $\mathcal R_Z<0$
on these closed sectors throughout the corresponding windows.
For the fixed seed, compactness bounds it away from zero. The
finite-slab estimates in Subsection~\ref{sec:stability} give continuous
dependence of $Z$ and the spatial curvature on the data. Shrinking
the neighborhood once preserves negativity throughout these sectors,
so \eqref{eq:axis} excludes every marked center there.

Choose open arcs $J_0\ni0$ and $J_{\pi/2}\ni\pi/2$ inside these
sectors, disjoint from $G_d$, with $|\cos\theta|>1/\sqrt2$ on $J_0$
and $|\sin\theta|>1/\sqrt2$ on $J_{\pi/2}$. By
Subsection~\ref{sec:frames}, $J_0$ detects all positive walls and
$J_{\pi/2}$ all negative walls. The proof of Theorem~\ref{th:circle-exact}
allows at most one disjoint tube per window and none in the gaps.
The two center-fixed counts are therefore $\lceil N/2\rceil$ and
$\lfloor N/2\rfloor$, respectively. On $G_d$ all $N$ windows pass the
center-fixed test. Every point belongs to at least one of the two
closed sectors of threshold $1/\sqrt2$, whence
\(\lfloor N/2\rfloor\le B_\CF\le B_\orb=N\) on the whole circle.
Finally, the part of each quadrant belonging to \(G_d\) has length
\(\pi/2-2\arcsin d\). Summing over the four quadrants gives
\(\lvert G_d\rvert=2\pi-8\arcsin d\).
\end{proof}

For \(N=1\) the two counts agree on \(J_0\) and \(G_d\), where both
equal one. On \(J_{\pi/2}\) the unmarked count is still one, but
the Ricci curvature in the first Killing direction is negative
throughout the window, so the center-fixed count is zero. Whether a
different open set of Gowdy data realizes a prescribed positive exact
center-fixed count on the whole circle remains open.

\section*{Use of AI}
I conducted this research through a series of exchanges with ChatGPT
(OpenAI). ChatGPT played a major role in exploring mathematical ideas,
formulating the results, developing the proofs, checking calculations,
preparing the figures, and writing the paper. Most of the manuscript,
including a substantial portion of the mathematical arguments, was
written with its assistance.

I fully understand the hypotheses and conclusions of the theorems in
this paper. I will not submit the paper until I thoroughly understand
every part of it. I take full responsibility for the entire work.

\bibliographystyle{amsplain}
\bibliography{refs}
\end{document}